\documentclass[11pt]{article}
\ifdefined\newcounteralias
  \RemoveFromHook{package/amsthm/after}[firstaid/aliascounter]
\fi
\usepackage{amssymb,amsmath,amsthm,mathtools}
\usepackage{authblk}
\usepackage[margin=1in]{geometry}
\usepackage{array,booktabs}
\usepackage{caption}
\usepackage{placeins}
\usepackage[dvipsnames]{xcolor}
\usepackage{tikz}
\usetikzlibrary{arrows.meta,calc}
\usepackage{qcircuit}
\usepackage{needspace}
\usepackage{thmtools}
\usepackage[colorlinks=true,citecolor=blue,linkcolor=blue,urlcolor=black,
 bookmarksnumbered]{hyperref}
\usepackage[capitalize]{cleveref}
\RemoveFromHook{label}[firstaid/cleveref] 

\allowdisplaybreaks[1]

\newtheorem{theorem}{Theorem}[section]
\newtheorem{proposition}[theorem]{Proposition}
\newtheorem{lemma}[theorem]{Lemma}
\newcommand{\proofloc}[2]{\hyperlink{pf:#1}{\Cref*{#2}}}

\crefname{algorithm}{Algorithm}{Algorithms}
\Crefname{algorithm}{Algorithm}{Algorithms}

\newcommand{\F}{\mathbb{F}_2}
\newcommand{\ket}[1]{\lvert #1\rangle}
\newcommand{\Hav}{H_{\mathrm{av}}}
\newcommand{\Hnat}{H_{\mathrm{nat}}}
\DeclareMathOperator{\rank}{rank}
\DeclareMathOperator{\row}{row}
\DeclareMathOperator{\wt}{wt}
\DeclareMathOperator{\supp}{supp}
\DeclareMathOperator{\aug}{aug}
\newcommand{\Id}{\mathrm{Id}}
\DeclareMathOperator{\diag}{diag}
\DeclareMathOperator{\Tr}{Tr}
\DeclareMathOperator{\Span}{span}
\crefname{appendix}{Appendix}{Appendices}
\Crefname{appendix}{Appendix}{Appendices}

\def\calA{\mathcal{A}}
\def\calB{\mathcal{B}}
\def\calH{\mathcal{H}}

\def\calL{\mathcal{L}}
\def\calR{\mathcal{R}}

\def\EE{\mathbb{E}}

\def\FF{\mathbb{F}}

\newcommand{\frakm}{\mathfrak{m}}
\newcommand{\EL}{\operatorname{EL}}
\newcommand{\SL}{\operatorname{SL}}
\newcommand{\Mat}{\operatorname{Mat}}
\newcommand{\Hom}{\operatorname{Hom}}
\newcommand{\poly}{\operatorname{poly}}

\definecolor{navy}{HTML}{1D3858}
\definecolor{sea}{HTML}{00776D}
\definecolor{och}{HTML}{A94A16}
\definecolor{ice}{HTML}{E8EFF7}
\definecolor{mint}{HTML}{D5F0EA}
\definecolor{peach}{HTML}{F9E5D5}
\DeclareMathOperator{\nnz}{nnz}

\hypersetup{pdftitle={Depth-Optimal Coherent Encoding of Good Quantum LDPC Codes},
 pdfauthor={Lin Zhu, Tongyin Lin, Shenggen Zheng, Xin Wang},
 pdfsubject={Quantum error correction and reversible linear circuits}}

\AddToHook{cmd/thebibliography/after}{%
  \addcontentsline{toc}{section}{\refname}%
  \setlength{\rightskip}{0pt plus 1.5em}}

\title{Depth-Optimal Coherent Encoding of Good Quantum LDPC Codes}

\author[1,2]{Lin Zhu\thanks{Lin Zhu and Tongyin Lin contributed equally to this work.}}
\author[1]{Tongyin Lin\protect\footnotemark[1]}
\author[2]{Shenggen Zheng\thanks{\href{mailto:zhengshenggen@quantumsc.cn}{zhengshenggen@quantumsc.cn}}}
\author[1,3]{Xin Wang\thanks{\href{mailto:felixxinwang@hkust-gz.edu.cn}{felixxinwang@hkust-gz.edu.cn}}}

\affil[1]{Thrust of Artificial Intelligence, Information Hub,\protect\linebreak
  The Hong Kong University of Science and Technology (Guangzhou),\protect\linebreak
  Guangdong 511453, China}
\affil[2]{Quantum Science Center of Guangdong--Hong Kong--Macao Greater Bay Area,\protect\linebreak
  Shenzhen 518045, China}
\affil[3]{QudeLeap Research, Guangzhou 510220, China}
  
\begin{document}

\maketitle
\thispagestyle{empty}
\begin{abstract}
Asymptotically good quantum low-density parity-check (qLDPC) codes offer a promising route toward low-overhead quantum error correction. However, achieving efficient coherent encoding while preserving sparse parity checks, constant rate, and linear distance remains a fundamental challenge. In this work, we explicitly construct a family of qLDPC codes with arbitrarily high constant rates and linear distance that admit exact coherent encoding with $N(\log N)^{1/2+o(1)}$ gates, optimal logarithmic depth, and no additional ancilla qubits. A key ingredient of our construction is a near-linear-size reversible circuit for implementing quadratically dense matrix inverses, obtained by exploiting the algebraic structure of quantum Tanner codes over finite $2$-groups. Our codes also admit single-shot decoding with asymptotically optimal linear sequential time or logarithmic parallel depth, even in the presence of noisy syndromes. Beyond quantum error correction, we show that the same algebraic structure enables exact preparation of Gibbs states of the associated Hamiltonians at arbitrary temperatures with near-linear gate complexity and logarithmic depth. At sufficiently low temperatures, we prove that this depth is optimal even when a sufficiently small constant error in trace distance is allowed.
\end{abstract}

\section{Introduction}
\label{sec:introduction}

Quantum error correction is essential for scalable quantum information processing, yet the physical and computational resources required to protect quantum information remain a major obstacle to scalability. Quantum low-density parity-check (LDPC) codes offer a promising approach to reducing these overheads by combining sparse stabilizer checks with favorable encoding rates and error-correction capabilities. In such codes, each check acts on a bounded number of qubits, and each qubit participates in a bounded number of checks, limiting the resources required for syndrome extraction. Early constructions based on hypergraph products achieved constant encoding rate and distance scaling as the square root of the block length~\cite{TillichZemor2014}. Subsequent advances based on fiber bundles and lifted products substantially improved the distance scaling~\cite{HastingsHaahODonnell2021,PanteleevKalachev2022AlmostLinear}, culminating in the construction of asymptotically good quantum LDPC codes by Panteleev and Kalachev~\cite{PK} and the quantum Tanner codes of Leverrier and Z\'emor~\cite{LZ}. These breakthroughs established that constant encoding rate, linear distance, and sparse stabilizer checks can be achieved simultaneously.

Favorable code parameters alone, however, do not determine the computational resources required to protect and access quantum information. In applications involving the transfer of quantum information into and out of an encoded representation, the overall resource cost depends on the efficiency of encoding, error recovery, and unencoding. Considerable progress has been made in developing efficient recovery algorithms for quantum LDPC codes. Dinur et al.\ constructed asymptotically good quantum LDPC codes with linear-time decoding~\cite{DHLV}, while Leverrier and Z\'emor developed efficient sequential and parallel decoders for quantum Tanner codes~\cite{LZd}. Gu et al.\ further established single-shot decoding guarantees, enabling recovery from a single round of syndrome measurements even in the presence of measurement errors~\cite{Gu}. Despite these advances, the computational complexity of coherently encoding arbitrary quantum information into asymptotically good quantum LDPC codes remains comparatively less understood.

The importance of efficient coherent encoding is particularly apparent in quantum communication between fault-tolerant quantum processors~\cite{Wills2026}. Even when local quantum operations are protected by fault-tolerant codes, communication between processors may require an additional layer of error correction to protect against noise in the transmission channel. Such a setting arises naturally in distributed quantum computation and entanglement distribution~\cite{ShiPatilGuha2025}. The transmitted register may contain an unknown quantum state entangled with other registers participating in a computation. Successful transmission therefore requires preserving its joint state with these external systems throughout the encoding and recovery processes. In this setting, the gate count and circuit depth of the encoder contribute to the computational cost and latency of communication, while additional workspace may consume protected logical qubits at the sender. These considerations motivate the simultaneous reduction of the time, space, and computational resources required for coherent encoding.

The pursuit of good codes with efficient encoding algorithms has a long history in classical coding theory. Following the development of expander codes by Sipser and Spielman~\cite{SS}, Spielman constructed asymptotically good classical codes admitting linear-size and logarithmic-depth encoding circuits~\cite{Spielman}. Recent advances have established analogous results for quantum codes. Wills et al.\ constructed asymptotically good quantum codes admitting linear-size and logarithmic-depth coherent encoding and unencoding~\cite{Wills2026}. Zhang subsequently obtained the same asymptotic circuit bounds for Calderbank--Shor--Steane (CSS) codes approaching the CSS Gilbert--Varshamov bound at a sequence of encoding rates~\cite{Zhang}. These constructions, however, do not guarantee bounded stabilizer check weight and qubit degree. Reconciling efficient coherent encoding with the LDPC property while maintaining constant encoding rate and linear distance remains an important challenge in quantum coding theory, as also highlighted by Wills et al.~\cite{Wills2026}.

The difficulty arises from two closely related features of quantum encoding. The first concerns the relationship between the sparsity of stabilizer checks and the complexity of the associated encoding transformations. Stabilizer elimination provides a systematic procedure for constructing encoding maps for arbitrary stabilizer codes~\cite{CG}, and general circuit synthesis techniques allow the resulting binary linear transformations to be implemented using controlled-NOT (CNOT) gates~\cite{MN,Jiang}. However, solving a sparse system of check constraints can produce inverses with a quadratic number of nonzero entries. Although matrix density alone does not determine circuit complexity, exploiting such dense transformations efficiently requires additional algebraic structure. The second difficulty concerns the reversibility of coherent quantum computation. Classical encoding algorithms may freely overwrite or discard intermediate data, whereas a coherent encoder must ensure that no information about the logical input remains in discarded registers. Moreover, in contrast to the preparation of a prescribed logical state~\cite{BLprep}, coherent encoding must preserve arbitrary superpositions and their correlations with external systems. Implementing the required transformations reversibly under stringent workspace constraints can therefore introduce substantial overhead in both circuit size and depth.

The complexity of accessing encoded quantum information also has implications for quantum many-body physics. The stabilizer checks of a quantum LDPC code naturally define a commuting many-body Hamiltonian whose ground space coincides with the codespace. More generally, the joint eigenspaces associated with different assignments of stabilizer eigenvalues define the syndrome sectors of the Hamiltonian. Extending coherent encoding to support independent control of these eigenvalues provides access to excited sectors and, consequently, a route toward preparing thermal equilibrium states. The circuit complexity of preparing such states is of particular interest at low temperatures, where the error-correcting properties of the underlying code can constrain the depth required to generate the corresponding quantum correlations. This connection extends the study of efficient quantum encoding to the preparation of finite-temperature states of quantum LDPC Hamiltonians.

Motivated by these considerations, we investigate the circuit complexity of exact coherent encoding for asymptotically good quantum LDPC codes in the standard unitary circuit model. For a quantum code encoding $K$ logical qubits into $N$ physical qubits with distance $d$, an exact coherent encoder implements a fixed encoding isometry on an arbitrary $K$-qubit input together with $N-K$ qubits initialized to $\ket{0}$, preserving entanglement with any external reference. We restrict the encoder to one- and two-qubit gates acting on the $N$ qubits of the output code block, without additional ancilla qubits, measurements, or classical feedforward. We assume ideal gates and unrestricted pairwise connectivity to isolate the intrinsic complexity of encoding from the overhead of fault-tolerant gate implementation and hardware-dependent routing. For decoding, we additionally allow errors in the reported syndrome outcomes. The code distance imposes fundamental limits on encoding efficiency. Under conjugation by the encoder, a nontrivial single-qubit logical Pauli operator must acquire support on at least $d$ physical qubits~\cite{KL}, while each two-qubit gate can increase its support by at most one and each circuit layer can at most double it. Consequently, coherent encoding of quantum codes with linear distance requires at least linear gate count and logarithmic circuit depth.

In this work, we construct asymptotically good quantum Tanner codes that approach these fundamental limits while retaining the LDPC property. By exploiting the algebraic structure of a family of finite $2$-groups, we obtain near-linear-size reversible circuits for quadratically dense inverses and implement the resulting encoding transformations entirely within the output code block. For every fixed target encoding rate, our construction achieves exact coherent encoding with near-linear gate count, optimal logarithmic depth, and no additional ancilla qubits. The same code family admits single-shot decoding in linear sequential time or logarithmic parallel depth, even in the presence of noisy syndrome measurements. Furthermore, extending the encoding construction to control individual stabilizer eigenvalues enables exact Gibbs state preparation at arbitrary temperatures with near-linear gate count and logarithmic depth. At sufficiently low temperatures, this preparation depth is asymptotically optimal even when a sufficiently small constant trace-distance error is allowed.

\subsection{Main Results}
\label{subsec:main-results}

For every fixed target encoding rate $R\in(0,1)$, we construct 
an explicit infinite family of binary Calderbank--Shor--Steane 
(CSS) quantum Tanner codes $[[N,K,d]]$, where $N$ denotes the 
number of physical qubits, $K$ the number of logical qubits, 
and $d$ the code distance. The resulting codes achieve an 
encoding rate $K/N\geq R$ and linear distance $d=\Omega(N)$, 
with both check weight and qubit degree bounded independently 
of $N$.

\paragraph{Depth-optimal coherent encoding.}
Our main result, \cref{thm:main}, establishes that every code 
in this family admits an exact coherent encoder consisting of 
at most $N(\log N)^{1/2+o(1)}$ Hadamard and controlled-NOT 
(CNOT) gates arranged in $O(\log N)$ layers, with no additional 
ancilla qubits. The encoder acts on $K$ arbitrary logical 
input qubits and $N-K$ qubits initialized to $\ket{0}$, 
preserving entanglement with any external reference. Its 
inverse implements exact coherent unencoding with identical 
resource bounds. Both the $N-K$ independent stabilizer checks 
and the layered encoding circuit can be generated 
deterministically in $N(\log N)^{O(1)}$ classical bit operations.

The encoding depth matches the fundamental lower bound imposed 
by linear distance, while the gate count lies within a factor 
of $(\log N)^{1/2+o(1)}$ of the linear lower bound. As 
summarized in \cref{tab:cost}, our construction retains the 
optimal logarithmic depth of existing linear-size quantum 
encoders~\cite{Wills2026,Zhang} while achieving 
$o(N\log N)$ gate complexity under the additional requirement 
of sparse stabilizer checks.

\begin{table}[!htb]
    \centering
    \small
    \caption{Comparison of coherent encoding complexity for
    asymptotically good quantum codes. A dash indicates that
    bounded check weight and qubit degree are not guaranteed
    by the corresponding construction.}
    \label{tab:cost}
    \par\smallskip
    \begin{tabular*}{.98\linewidth}
        {@{\extracolsep{\fill}}llll@{}}
        \toprule
        Construction & Gate count & Circuit depth & LDPC \\
        \midrule
        Wills et al.~\cite{Wills2026}
            & $O(N)$ 
            & $O(\log N)$ 
            & --- \\
        Zhang~\cite{Zhang}
            & $O(N)$ 
            & $O(\log N)$ 
            & --- \\
        This work
            & $N(\log N)^{1/2+o(1)}$
            & $O(\log N)$ 
            & Yes \\
        \bottomrule
    \end{tabular*}
\end{table}

\paragraph{Single-shot decoding.}
The same code family admits efficient single-shot decoding 
from a single round of noisy syndrome measurements 
(\cref{thm:decode}). Let $w$ denote the reduced weight of 
the data error, defined as its minimum weight modulo 
stabilizers, and let $t$ denote the number of erroneous 
syndrome bits. There exists a constant $\tau>0$ such that, 
whenever $w+t\leq\tau N$, the decoder produces a correction 
leaving a residual error of reduced weight $O(t)$. In 
particular, exact recovery is guaranteed in the absence 
of syndrome errors within this error budget. Given the 
check incidence lists, the classical decoder admits a 
sequential implementation using $O(N)$ indexed operations 
and a parallel implementation using $O(N\log N)$ 
bounded-fan-in Boolean gates in depth $O(\log N)$.

\paragraph{Gibbs state preparation.}
The algebraic structure underlying coherent encoding further 
enables independent control of the stabilizer check eigenvalues, 
providing coherent access to all syndrome sectors. Let 
$\Hnat$ denote the associated check Hamiltonian, assigning 
an energy penalty of $N/(N-K)$ to each violated check. 
For any inverse temperature $\beta\geq0$, the corresponding 
Gibbs state is
\[
    \rho_{\beta,N}
    =\frac{e^{-\beta\Hnat}}
          {\Tr(e^{-\beta\Hnat})}.
\]
\Cref{thm:gibbs} establishes that $\rho_{\beta,N}$ admits 
exact preparation from a product state with the same 
asymptotic gate count and depth as coherent encoding, namely 
$N(\log N)^{1/2+o(1)}$ gates and $O(\log N)$ depth, using 
$O(N)$ additional qubits and allowing exact one-qubit 
rotations and discarding. At sufficiently low temperatures, 
\cref{prop:low} establishes a matching $\Omega(\log N)$
depth lower bound that persists even when a sufficiently 
small constant trace-distance error is allowed.

\subsection{Organization of the Paper}
\label{subsec:organization}

\Cref{sec:density} establishes a quadratic lower bound on 
the number of nonzero entries in binary encoding matrices 
for asymptotically good CSS quantum LDPC codes and clarifies 
the distinction between matrix density and circuit size.
\Cref{sec:family} derives a criterion for linear distance in 
quantum Tanner codes and applies it to construct an explicit 
asymptotically good family.
In \cref{sec:encoding}, we reduce coherent encoding for this 
family to two structured matrix inversion problems and 
establish bounds on the gate count, depth, and workspace 
of the resulting circuits.
\Cref{sec:decoding} analyzes single-shot recovery from noisy 
syndromes and derives matching lower bounds on the syndrome 
query complexity and bounded-fan-in circuit depth of 
deterministic decoders.
In \cref{sec:thermal}, we use coherent control of the check 
eigenvalues to prepare Gibbs states exactly and prove that 
logarithmic depth is optimal at sufficiently low temperatures.
Finally, \cref{sec:conclusion} discusses finite-length 
tradeoffs and directions for future work on fault tolerance 
and linear-size coherent encoding.

\FloatBarrier
\section{Sparse Checks and Dense Encoding Matrices}\label{sec:density}

\subsection{CSS Codes and the LDPC Condition}\label{subsec:css}

All vector spaces are over $\F$ unless stated otherwise.
For $u\in\F^N$, let $\wt(u)$ be its Hamming weight and write $X(u)=\bigotimes_{j=1}^N X^{u_j}$, with the same convention for $Z(u)$.
A Calderbank--Shor--Steane (CSS) code on $N$ qubits has two binary check matrices $H_X$ and $H_Z$~\cite{CSS,Steane}.
Each row $u$ of $H_X$ specifies a check $X(u)$, and each row $v$ of $H_Z$ specifies a check $Z(v)$.
The condition $H_XH_Z^\top=0$ ensures that all checks commute.
Their common $+1$ eigenspace is the codespace.

For any matrix $A$, let $\nnz(A)$ denote the number of nonzero entries in $A$.
In a check matrix, the weight of a row counts the qubits in one check.
The weight of a column counts the checks of that type that act on one qubit.
A family is qLDPC if both matrices can be chosen with all row and column weights bounded independently of $N$~\cite{LZ}.

Write $C_X$ and $C_Z$ for the row spaces of $H_X$ and $H_Z$, identifying rows with column vectors.
An error $X(e)$ flips the sign of a $Z$ check exactly when their supports overlap on an odd number of qubits.
The syndrome $H_Ze$ records these sign changes, with a one for each violated check.
Multiplying $X(e)$ by a stabilizer $X(c)$ with $c\in C_X$ preserves its action on the codespace.
The reduced weight is thus $|e|_X=\min_{c\in C_X}\wt(e+c)$.

The operators $X(e)$ with $e\in\ker H_Z$ preserve the codespace.
Two such operators have the same logical action exactly when their support vectors differ by an element of $C_X$.
Thus the logical $X$ space and the minimum weight of a nontrivial logical $X$ operator are
\begin{equation}
    \calL_X=\ker H_Z/C_X,\qquad
    d_X=\min_{e\in\ker H_Z\setminus C_X}\wt(e).
\end{equation}
Interchanging $X$ and $Z$ defines $|e|_Z$, $\calL_Z$ and $d_Z$.
Since $C_X\subseteq\ker H_Z$, the quotient has dimension $K=N-\rank H_X-\rank H_Z$, the number of encoded qubits.
The code distance is $d=\min(d_X,d_Z)$.
A family of $[[N,K,d]]$ codes is asymptotically good if both $K/N$ and $d/N$ stay bounded away from zero as $N$ grows~\cite{PK,LZ}.

\Needspace{12\baselineskip}
\subsection{Dense Right Inverses of Sparse Check Matrices}\label{sec:inverse-density}

In the encoding matrix we construct below, a right inverse of the $Z$-check matrix supplies the columns that set the syndrome.
For the rest of this section, choose a maximal independent set of $Z$ checks and denote its matrix by $H_Z$.
This choice preserves the codespace and the LDPC bounds.
Full row rank ensures that $H_Ze=s$ has a solution for every syndrome $s$.
A linear map $s\mapsto Ts$ selects such a solution for every $s$ exactly when $T$ is a right inverse of $H_Z$.

\Needspace{9\baselineskip}
\begin{proposition}\label{prop:dense}
Let a binary CSS code on $N$ qubits encode $K>0$ logical qubits, and let $d_X>1$ be the minimum weight of a nontrivial logical $X$ operator.
Suppose its $Z$-check matrix $H_Z\in\F^{m\times N}$ has full row rank and maximum row weight $w_H\ge1$.
For every $T\in\F^{N\times m}$ with $H_ZT=I_m$, the number $\nnz(T)$ of nonzero entries of $T$ satisfies
\begin{equation}\label{eq:dense}
    \nnz(T)\ge\frac{K(d_X-1)}{w_H}.
\end{equation}
\end{proposition}
\begin{proof}
We adapt the projection argument of Ben-Sasson et al.~\cite{BGKSV} to count logical operators modulo stabilizers.
Set $P=I_N+TH_Z$.
Since $H_ZT=I_m$, we have $H_ZP=H_Z+H_Z=0$ over $\F$.
Also, $Pe=e$ for every $e\in\ker H_Z$.
Thus the columns of $P$ span $\ker H_Z$, and we can select $K$ columns whose classes form a basis of $\calL_X=\ker H_Z/C_X$.

Each selected column has weight at least $d_X$.
The corresponding column of $TH_Z$ differs in just one position and hence has weight at least $d_X-1$.
To bound the total weight from above, observe that row $i$ of $TH_Z$ is the sum of the rows $a$ of $H_Z$ for which $T_{ia}=1$.
Each nonzero entry of $T$ therefore contributes at most $w_H$ ones to the product.
Combining these bounds gives
\begin{equation*}
    K(d_X-1)\le\nnz(TH_Z)\le w_H\nnz(T). \qedhere
\end{equation*}
\end{proof}

For an asymptotically good CSS qLDPC family, $K$ and $d_X$ grow linearly with $N$, and $w_H$ stays bounded.
Since $m\le N$, \cref{eq:dense} gives $\nnz(T)=\Theta(N^2)$ for every right inverse of $H_Z$.

\subsection{Density of the Encoding Matrix}\label{sec:encoding-density}

To build an encoder for the CSS code, choose a right inverse $T$ of $H_Z$.
Let $L$ consist of $K$ columns of $P=I_N+TH_Z$ that represent a basis of $\calL_X$.
Let the columns of a matrix $G_X$ form a basis of $C_X$.
Together, the columns of $G_X$ and $L$ form a basis of $\ker H_Z$.
The identity $H_ZT=I_m$ lets us complete this basis to one of $\F^N$.
We obtain an invertible matrix $E$ with
\begin{equation}\label{eq:css-encoding-blocks}
    E=\begin{pmatrix}G_X&T&L\end{pmatrix},\qquad
    H_ZE=\begin{pmatrix}0&I_m&0\end{pmatrix}.
\end{equation}
A CNOT circuit can implement $U_E\ket{q}=\ket{Eq}$ for any invertible binary matrix $E$~\cite{Jiang}.
For $E$ in \cref{eq:css-encoding-blocks}, this circuit maps $\ket{u,s,x}$ to $\ket{G_Xu+Ts+Lx}$.
The middle register sets the $Z$ syndrome $s$, and the last carries the logical input $x\in\F^K$.

To encode, initialize the first $r_X=\dim C_X$ qubits to $\ket{+}=(\ket{0}+\ket{1})/\sqrt{2}$ and the next $m$ to $\ket{0}$~\cite{Wills2026}.
This gives the CSS basis states~\cite{CSS,Steane}
\begin{equation}\label{eq:css-coset}
    U_E\bigl(\ket{+}^{\otimes r_X}\ket{0}^{\otimes m}\ket{x}\bigr)
    =\frac{1}{\sqrt{|C_X|}}\sum_{c\in C_X}\ket{Lx+c}.
\end{equation}
Every term has zero $Z$ syndrome, and the $X$ checks permute the terms.
Distinct inputs $x$ give disjoint cosets because the columns of $L$ represent a logical basis.
Linearity then gives an encoding of any $K$-qubit state.

The term $Ts$ vanishes in \cref{eq:css-coset} because encoding sets $s=0$.
The logical block $L$ alone contains at least $Kd_X$ ones, since each column represents a nontrivial logical $X$ operator.

\Needspace{12\baselineskip}
The lower bound on the logical columns holds independently of the decomposition in \cref{eq:css-encoding-blocks}.
Let $E$ be any invertible $N\times N$ binary matrix and let $\Omega_L$ index the $K$ logical inputs.
Suppose $U_E$ maps the input subspace with all other qubits fixed to $\ket{+}$ or $\ket{0}$ onto the CSS codespace.
For $j\in\Omega_L$, the bit flip $X(e_j)$ acts nontrivially on this subspace, where $e_j$ is the $j$th unit vector.
Since $E(q+e_j)=Eq+Ee_j$, conjugation by $U_E$ sends $X(e_j)$ to $X(Ee_j)$, as also follows from the CNOT propagation rule~\cite{Wills2026}.
Thus $X(Ee_j)$ is a nontrivial logical $X$ operator and $\wt(Ee_j)\ge d_X$.
Summing over the $K$ logical inputs gives
\begin{equation}\label{eq:encoding-density}
    \nnz(E)\ge\sum_{j\in\Omega_L}\wt(Ee_j)\ge Kd_X.
\end{equation}
In an asymptotically good CSS qLDPC family, the two check matrices contain only $O(N)$ ones in total.
The positive rate gives $\Theta(N)$ logical columns, and linear distance forces $\Theta(N)$ ones in each.
Consequently, every such binary encoding matrix satisfies $\nnz(E)=\Theta(N^2)$.

However, a dense matrix can still have a linear-size circuit because several outputs can share partial sums.
For example, the binary prefix map $y_i=x_1+\cdots+x_i$ has $N(N+1)/2$ ones in its matrix.
Once wire $i$ holds $y_i$, one CNOT from wire $i$ to wire $i+1$ produces $y_{i+1}$.
Repeating this step for $i=1,\ldots,N-1$ computes all $N$ outputs with $N-1$ gates.
For our quantum Tanner codes, \cref{lem:reduce} reduces encoding to solving linear systems along rows and columns.
The inverses in both directions are dense, as we show in \cref{sec:lineweight}.
The challenge is to share the computation across outputs while keeping the circuit depth logarithmic.

\FloatBarrier
\Needspace{10\baselineskip}
\section{An Asymptotically Good Family of Quantum Tanner Codes}\label{sec:family}

A quantum Tanner code is defined on a left-right Cayley complex of a finite group~\cite{LZ,LZd}.
Fixed-length generating lists and suitable local codes give a qLDPC family of constant rate.
We construct such a family in \crefrange{subsec:code-construction}{sec:local}.
We choose the groups so that spectral expansion gives linear distance (\cref{subsec:family-parameters}) and small quotients enable exact coherent encoding in logarithmic depth (\cref{sec:encoding}).

\subsection{Quantum Tanner Codes}\label{subsec:quantum-tanner}

Let $G$ be a finite group of order $g$ with generating list $(s_\alpha)_{\alpha=1}^\Delta$.
We use this list in both directions and allow repetitions, including the identity.
Pair labels by a fixed-point-free involution $\alpha\mapsto\bar\alpha$ with $s_{\bar\alpha}=s_\alpha^{-1}$ and permutation matrix $\sigma$.

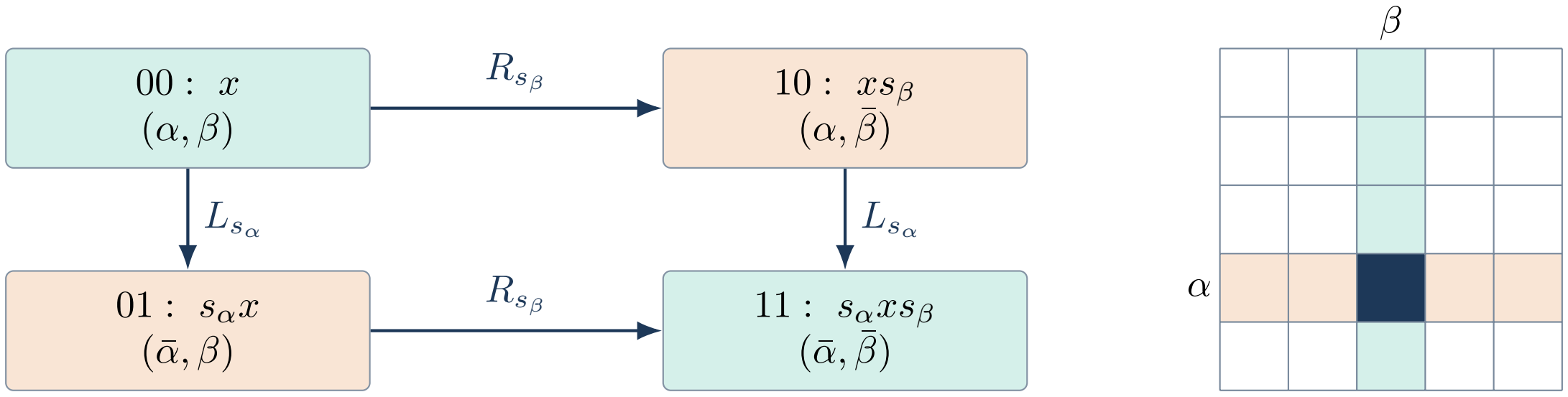
\begin{figure}[!tp]
\centering
\begin{tikzpicture}[
    font=\small,
    >=Latex,
    corner/.style={
        draw=navy!55,
        rounded corners=2pt,
        align=center,
        inner ysep=0pt,
        minimum width=3.35cm,
        minimum height=1.10cm
    }
]
\node[corner,fill=mint] (d) at (0,0)
    {\strut $00:\ x$\\\strut $(\alpha,\beta)$};
\node[corner,fill=peach] (a) at (0,-2.05)
    {\strut $01:\ s_\alpha x$\\\strut $(\bar\alpha,\beta)$};
\node[corner,fill=peach] (b) at (6.05,0)
    {\strut $10:\ xs_\beta$\\\strut $(\alpha,\bar\beta)$};
\node[corner,fill=mint] (c) at (6.05,-2.05)
    {\strut $11:\ s_\alpha x s_\beta$\\\strut $(\bar\alpha,\bar\beta)$};

\foreach \x/\y in {d/a,b/c}
    \draw[->,navy,thick] (\x) -- node[right] {$L_{s_\alpha}$} (\y);
\foreach \x/\y in {d/b,a/c}
    \draw[->,navy,thick] (\x) -- node[above] {$R_{s_\beta}$} (\y);

\begin{scope}[shift={(9.5,-2.60)},scale=.63]
    \fill[peach] (0,1) rectangle (5,2);
    \fill[mint] (2,0) rectangle (3,5);
    \fill[navy] (2,1) rectangle (3,2);
    \draw[navy!60,step=1] (0,0) grid (5,5);
    \node[above,inner sep=2pt] at (2.5,5) {$\beta$};
    \node[left,inner sep=2pt] at (0,1.5) {$\alpha$};
\end{scope}
\end{tikzpicture}
\caption[Four local views of one qubit in a quantum Tanner code]{%
\textbf{Four local views of one qubit in a quantum Tanner code.}
(Left) The green vertices of a face carry $X$ checks and the orange vertices carry $Z$ checks.
In each box, the first line gives the vertex class and group address, and the second gives the local coordinates of the same qubit.
Bars denote labels of inverse generators.
Left multiplication by $s_\alpha$ along the vertical arrows commutes with right multiplication by $s_\beta$ along the horizontal arrows, so both paths reach $s_\alpha x s_\beta$.
(Right) In the $00$ grid at address $x$, the dark cell marks the qubit at the intersection of the orange row $\alpha$ and the green column $\beta$.
The $00$ grid shares this row with the $01$ grid and this column with the $10$ grid.
The $X$ and $Z$ checks overlap on an even number of qubits along each shared line and therefore commute.}
\label{fig:face}
\end{figure}

The four vertex classes $00,01,10,11$ are copies of $G$~\cite{LZd,LRZ}.
Each face $(\alpha,\beta,x)$, with $x\in G$, carries one qubit.
Left and right translations commute, so both paths in \cref{fig:face} end at $s_\alpha x s_\beta$.
Each class partitions the $N=\Delta^2g$ qubits into $g$ grids of $\Delta\times\Delta$ faces, one per vertex.

Choose binary linear codes $C_L,C_R\subseteq\F^\Delta$.
Use tensor product bases of $C_L\otimes C_R$ for $X$ checks at $00,11$ and of $C_L^\perp\otimes C_R^\perp$ for $Z$ checks at $01,10$~\cite[full version, Secs.~3.1--3.2]{GK}.
We call these the \emph{native checks}.
An $X$ grid and a $Z$ grid intersect in disjoint rows or columns, one per shared labelled edge.
Since $(u\otimes v)_{\alpha,\beta}=u_\alpha v_\beta$, shared rows pair $C_R$ with $C_R^\perp$ and shared columns pair $C_L$ with $C_L^\perp$.
Thus all checks commute.

\subsection{Congruence Seeds and Classical Tanner Codes}\label{subsec:code-construction}

We build $G=G_\ell$ from a seed $G_0$ by a fixed number $\ell\ge1$ of extensions.
At each step, the dimension of a classical Tanner code controls the quotient size and its distance controls the spectral gap.

For a symmetric list, inversion conjugates the normalized Cayley walks
\begin{equation}\label{eq:cayley-walks}
    (M_L f)(x)=\EE_\alpha f(s_\alpha x),\qquad
    (M_R f)(x)=\EE_\beta f(xs_\beta),
\end{equation}
where the averages are uniform over labels.
Write $\lambda$ for their common norm on mean-zero functions.
If either walk $M$ has spectral gap $\gamma$, the $t$-step lazy walk $((\Id+M)/2)^t$ has norm at most $(1-\gamma/2)^t$ on this subspace~\cite{HLW2006}.

In the free associative algebra $\calR=\F\langle x,y\rangle$, set $\frakm=(x,y)$.
Let $\Gamma$ consist of the matrices in $\EL_3(\calR)$ congruent to $I$ modulo $\frakm$.
For $s\ge2$, its image $G_0$ modulo $\frakm^s$ is a $2$-group with $\log_2|G_0|\ge 2^s-2$.
Only $s$ varies with the block length.
Since $\Gamma$ has finite index, it inherits property~$(T)$ from $\EL_3(\calR)$~\cite[Thm.~1.1, type~$A_2$]{EJK}.
A fixed symmetric generating list of $\Gamma$ thus gives a uniform gap on all $G_0$~\cite[Prop.~1.12]{Lubotzky2012}.

In \cref{sec:fast-seed} we use Jennings' formula~\cite{Jen,Dim} to bound the period needed in \cref{sec:trial}.
Every square matrix $U=\sum_{h\in G_0}U_h h$ over $\F[G_0]$ with $\sum_h U_h=I$ satisfies $U^p=I$ for a power of two $p=O(\log |G_0|\log\log |G_0|)$.

Fix a sufficiently small $\delta_0>0$.
For each $1\le i\le\ell$, take a fixed power of the lazy walk on $G_{i-1}$ with mean-zero norm $\lambda_0\le\delta_0/2$.
Its step sequences give a list $(s_a)_{a=1}^{\Delta_0}$.
For large enough $\Delta_0$, these labels support a binary linear code $C_0$ of rate $r_c>1/2$ and relative distance at least $\delta_0$.

Join two copies of $G_{i-1}$ by edges $(x,a)$ from $x$ to $xs_a$, using slot $a$ at both ends.
The Tanner code $C_i$ consists of binary edge assignments whose bits at each vertex form a word of $C_0$~\cite{Tanner1981,SS}.
Counting constraints gives rate at least $2r_c-1$, hence $m_i=\dim C_i=\Theta(|G_{i-1}|)$.
Expander mixing~\cite[Lem.~2.5]{HLW2006} gives relative distance at least $\delta_0(\delta_0-\lambda_0)\ge\delta_0^2/2$.
\Cref{app:extension-proof} proves these bounds and the existence of $C_0$.

\subsection{Group Extensions with Small Quotients}\label{sec:extension}

Left translation $(x,a)\mapsto(hx,a)$ preserves $C_i$.
On $C_i^*=\Hom_{\F}(C_i,\F)$, the dual action $(h\phi)(c)=\phi(h^{-1}c)$ sends the evaluation $\phi_{x,a}(c)=c_{x,a}$ to $\phi_{hx,a}$.
We form the semidirect product~\cite[Sec.~2]{ALW}
\begin{equation}\label{eq:group-extension}
    G_i=C_i^*\rtimes G_{i-1},\qquad (\phi,h)(\psi,k)=(\phi+h\psi,hk).
\end{equation}

\begin{lemma}\label{lem:quot}
Let $G_{i-1}$ be a finite $2$-group acting linearly on a binary code $C_i$ of dimension $m_i=\Theta(|G_{i-1}|)$.
Then $G_i=C_i^*\rtimes G_{i-1}$ is a $2$-group with elementary abelian normal subgroup $C_i^*$ and quotient $G_{i-1}$ of order $\Theta(\log |G_i|)$.
\end{lemma}
\begin{proof}
Projection onto $G_{i-1}$ has kernel $C_i^*\cong\F^{m_i}$, so $|G_i|=2^{m_i}|G_{i-1}|$.
\end{proof}

Conjugating $(\phi_{1,a},1)$ by $(0,x)$ gives $(\phi_{x,a},1)$.
Since the coordinate functionals span $C_i^*$, the labels in \cref{lem:gap} generate $G_i$.

\Needspace{9\baselineskip}
\begin{restatable}{lemma}{ExtensionLemma}\label{lem:gap}
Let $G_{i-1}$ be a finite group with a symmetric generating list $(s_a)_{a=1}^{\Delta_0}$ whose normalized walk has mean-zero norm at most $\lambda_0<1$.
Let $C\subseteq\F^{G_{i-1}\times\{1,\ldots,\Delta_0\}}$ be a binary linear code invariant under left translation of the first coordinate, with relative distance at least $\delta_C>0$.
On $C^*\rtimes G_{i-1}$ with the dual action, the uniform walk on the $2\Delta_0$ labels
\begin{equation*}
    (0,s_a),\quad (\phi_{1,a},1),\qquad
    \text{where}\quad \phi_{1,a}(c)=c_{1,a},\quad 1\le a\le\Delta_0,
\end{equation*}
has spectral gap at least $\gamma(\lambda_0,\delta_C,\Delta_0)>0$.
\end{restatable}

For $c\ne0$ in $C$, the character $\phi\mapsto(-1)^{\phi(c)}$ equals $-1$ on a fraction $\wt(c)/(\Delta_0|G_{i-1}|)\ge\delta_C$ of the evaluations~\cite{MW}.
In \proofloc{lem:gap}{app:extension-proof} we combine this bound with the quotient gap using the orbit argument of Alon, Lubotzky and Wigderson~\cite{ALW}.
Applying \cref{lem:gap} with $C=C_i$ and $\delta_C=\delta_0^2/2$ gives a uniform gap at each step.

\subsection{Local Codes for Encoding and Distance}\label{sec:local}

Take $C_L=\row F$ and $C_R=\ker J$ for binary $r\times\Delta$ matrices $F,J$.
The two ends of each line read labels in orders related by $\sigma$.
To separate them, the encoder needs the rank conditions in \cref{eq:stack}.

The distance proof bounds the number of nonzero lines in a grid decomposition~\cite{kalachev2022twosided,GK}.
For $\rho>0$, a pair $C,D\subseteq\F^\Delta$ is \emph{$\rho$-product-expanding} if each $P\in C\otimes\F^\Delta+\F^\Delta\otimes D$ admits a decomposition $P=U+V$ with columns of $U$ in $C$ and rows of $V$ in $D$ such that
\begin{equation}\label{eq:product-expansion}
    \rho\Delta\bigl(\lvert\supp_{\mathrm{col}}(U)\rvert
        +\lvert\supp_{\mathrm{row}}(V)\rvert\bigr)\le \wt(P).
\end{equation}
The supports index the nonzero columns and rows, respectively.

For the dimensions below, independent uniform $F,J$ satisfy both requirements with probability $1-o(1)$.
The proof in \proofloc{lem:choice}{app:random-local} combines a count of row dependencies with product expansion for random codes~\cite[Thm.~1]{kalachev2022twosided} and their duals~\cite[full version, Cor.~11]{GK}.

\Needspace{9\baselineskip}
\begin{restatable}{lemma}{LocalCodesLemma}\label{lem:choice}
Fix $0<R<1$.
Let $\Delta$ be a sufficiently large even integer.
Set $r=\lfloor(1-\sqrt{\max(R,1/4)})\Delta/2\rfloor$ and let $\sigma$ represent any fixed-point-free involution on the $\Delta$ labels.
Then there exist $F,J\in\F^{r\times\Delta}$ such that
\begin{equation}\label{eq:stack}
    \rank\binom{F}{F\sigma}=\rank\binom{J}{J\sigma}=2r.
\end{equation}
For $C_L=\row F$ and $C_R=\ker J$, both $(C_L,C_R)$ and $(C_L^\perp,C_R^\perp)$ are $\rho$-product-expanding, where $\rho>0$ depends only on $R$.
\end{restatable}

\subsection{Rate, Distance, and Sparsity}\label{subsec:family-parameters}

\Needspace{9\baselineskip}
\begin{restatable}{proposition}{DistanceProposition}\label{prop:distance}
Consider an $[[N,K,d]]$ quantum Tanner code on a finite group $G$ with $K>0$ and local codes $C_L,C_R\subseteq\F^\Delta$.
Suppose both $(C_L,C_R)$ and $(C_L^\perp,C_R^\perp)$ are $\rho$-product-expanding for some $\rho>0$.
If both normalized Cayley walks have norm at most $\lambda<\rho^2/(\rho+4)$ on mean-zero functions, then
\begin{equation}\label{eq:dist}
    \frac{d}{N}\ge\frac{\rho}{2\Delta}\,
        \frac{\rho^2-(\rho+4)\lambda}{\rho+2/\Delta}.
\end{equation}
\end{restatable}

\begin{proof}
Take a nontrivial logical $X$ of weight $w$.
On each $Z$ grid its support is orthogonal to $C_L^\perp\otimes C_R^\perp$, so it is a sum of $C_L$-columns and $C_R$-rows.
Place each nonzero line on its edge and call the edge \emph{active}.
Each face lies in two $Z$ grids, so the grid weights sum to $2w$.
Product expansion gives a decomposition with at most $2w/(\rho\Delta)$ active edges.

At both $Z$ corners of the face in \cref{fig:face}, the row and column bits sum to the same support bit.
Thus the four edge bits have even parity.
By product expansion, each active edge carries at least $\rho\Delta$ ones.
Each must share a face with a one on another edge.

We minimize the number of active edges by changing the grid decompositions and adding $X$ stabilizers~\cite[arXiv, Sec.~3]{LZd}.
At a vertex with $t$ active edges, the sum of their line words has weight at least $\rho\Delta t$.
Otherwise \cref{eq:product-expansion} would give a shorter decomposition.
On each face where the two bits at this vertex differ, the bits at the opposite corner must also differ.

The mixing estimate in \cref{lem:incidence} shows that these overlaps require at least $|G|[\rho^2-(\rho+4)\lambda]/(\rho+2/\Delta)$ active edges.
Comparing with $2w/(\rho\Delta)$ gives \cref{eq:dist} for logical $X$.
For logical $Z$, we use the dual pair.
See \proofloc{prop:distance}{sec:dist-proof} for the full proof.
\end{proof}

For fixed $\Delta,\rho,\lambda$, \cref{eq:dist} gives $d=\Omega(N)$.
Our construction uses the same inverse-paired generating list in both directions.
We count repeated generators with multiplicity in both walks and in the $N=\Delta^2|G|$ faces.

\Needspace{8\baselineskip}
\begin{theorem}\label{thm:family}
For every $0<R<1$ and integer $\ell\ge1$, there is a qLDPC family of binary quantum Tanner codes $[[N,K,d]]$ with fixed local codes of length $\Delta$ and parameters
\begin{equation*}
    N=\Delta^2|G_\ell|\to\infty,\qquad K\ge RN,\qquad d=\Omega(N).
\end{equation*}
Each underlying group $G_\ell$ is a finite $2$-group built by $\ell$ extensions $G_i=C_i^*\rtimes G_{i-1}$, where $C_i^*$ is the linear dual of a classical Tanner code and $|G_{i-1}|=\Theta(\log |G_i|)$.
\end{theorem}
\begin{proof}
As $s\to\infty$, $|G_\ell|\ge|G_0|\to\infty$.
\Cref{lem:quot,lem:gap} give the required quotients and a uniform gap.
Fix a positive rational $\rho$ below the constant in \cref{lem:choice}.
Take a fixed power of the lazy walk on $G_\ell$ so that
\begin{equation}\label{eq:margin}
    \lambda\le\frac{a^2}{2(a+4)},\qquad a=\rho/2.
\end{equation}
This ensures $a^2-(a+4)\lambda\ge a^2/2$ for decoding (\cref{sec:parallel}).

Append the inverse list, pair corresponding labels and repeat the paired list.
These operations preserve the symmetric walk.
Choose $\Delta$ large enough for \cref{lem:choice} and the workspace bound in \cref{eq:borrow-fit}.
Since the pairing is fixed, a single finite search suffices to choose $F,J$ as in \cref{lem:choice}.
This fixes $C_L=\row F$ and $C_R=\ker J$ with $1\le r\le\Delta/4$.

Each of the $4|G_\ell|$ grids contributes $r(\Delta-r)$ checks of weight at most $\Delta^2$.
Each qubit lies in four grids, so its degree is at most $4r(\Delta-r)$.
These bounds are constant, and counting checks gives~\cite{LZ,GK}
\begin{equation}\label{eq:qt-rate}
    K/N\ge 1-4r(\Delta-r)/\Delta^2=(1-2r/\Delta)^2\ge R.
\end{equation}
By \cref{eq:margin}, $(\rho+4)\lambda\le 2(a+4)\lambda\le\rho^2/4$.
Thus \cref{prop:distance} gives $d\ge\delta N$ with the fixed constant $\delta=3\rho^3/[8\Delta(\rho+2/\Delta)]>0$.
\end{proof}

The local rank conditions in \cref{eq:stack} let us reduce coherent encoding to linear systems on rows and columns.
In \cref{sec:encoding}, we use the small group quotients to solve these systems recursively in logarithmic depth.

\FloatBarrier
\Needspace{10\baselineskip}
\section{Fast Coherent Encoding}\label{sec:encoding}

In this section, we construct a depth-optimal encoder for the codes in \cref{sec:family} and prove the following theorem.

\Needspace{7\baselineskip}
\begin{theorem}\label{thm:main}
For every fixed $0<R<1$, there is an explicit qLDPC family of binary quantum Tanner codes $[[N,K,d]]$ with $N\to\infty$, $K\ge RN$ and $d=\Omega(N)$.
Each code admits an exact coherent encoder using only Hadamard and CNOT gates on the $N$ block qubits.
With unrestricted connectivity, the encoder satisfies
\begin{equation}\label{eq:main-resources}
    \text{gate count}\le N(\log N)^{1/2+o(1)},\qquad
    \text{depth}=\Theta(\log N).
\end{equation}
\end{theorem}

We separate the endpoints to locate the logical inputs (\cref{subsec:qt-encoding}) and reduce encoding to row and column inversions (\cref{subsec:sparse-encoding}).
We lift a quotient inverse and correct the low- and high-degree terms (\cref{sec:trial}).
\Cref{sec:cost} bounds the inversion cost using polynomial evaluation.
\Cref{sec:borrow} shows how to borrow qubits within the block.
Finally, \cref{sec:generate} gives the deterministic circuit construction and proves \cref{thm:main}.

\subsection{Endpoint Separation and Logical Coordinates}\label{subsec:qt-encoding}

For an invertible binary matrix $E$, define $U_E\ket{x}=\ket{Ex}$.
Conjugation by $U_E$ maps $X$ and $Z$ supports by $E$ and $E^{-\top}=(E^{-1})^\top$, respectively~\cite[Eqs.~(21)--(22)]{Wills2026}.
With $\ket{+}$ on $\Omega_X$ and $\ket{0}$ on $\Omega_Z$, the stabilizer criterion~\cite{CG} for encoding the remaining qubits is
\begin{equation}\label{eq:qt-encoding-condition}
    E^{-1}C_X=\Span\{e_f:f\in\Omega_X\},\qquad
    E^\top C_Z=\Span\{e_f:f\in\Omega_Z\},
\end{equation}
where $e_f$ is the unit vector at face $f$.

On faces $(\alpha,\beta,x)$, a column fixes $\beta$ and a row fixes $\alpha$.
Each label pair $(\alpha,\beta)$ includes all $g=|G|$ addresses.
Let $L_t e_x=e_{tx}$ and $R_t e_x=e_{xt}$ for $t,x\in G$.
From \cref{fig:face}, the two endpoint maps on columns and rows are
\begin{equation}\label{eq:qt-direction-maps}
    \begin{aligned}
        A_0&=F\otimes I_g, & A_1&=(F\sigma\otimes I_g)\diag(L_{s_1},\ldots,L_{s_\Delta}),\\
        B_0&=J\otimes I_g, & B_1&=(J\sigma\otimes I_g)\diag(R_{s_1},\ldots,R_{s_\Delta}).
    \end{aligned}
\end{equation}
For block matrices, write $(S\boxtimes T)_{ij,kl}=S_{ik}T_{jl}$ and let $I_b$ be the identity on $b$ blocks.
The local check spaces are $\row F\otimes\ker J$ for $X$ and $\ker F\otimes\row J$ for $Z$~\cite[full version, Sec.~3.1]{GK}.
At an $X$ vertex of class $hh$, $A_h^\top$ generates the columns and $B_h$ constrains the coefficient rows.
The $Z$ checks use opposite endpoints. Thus the global check spaces are
\begin{equation}\label{eq:spaces}
    C_X=\sum_{h=0}^1(A_h^\top\boxtimes I_\Delta)\ker(I_r\boxtimes B_h),\qquad
    C_Z=\sum_{h=0}^1(I_\Delta\boxtimes B_h^\top)\ker(A_{1-h}\boxtimes I_r).
\end{equation}

The base code has a logical basis supported on rows and columns~\cite[Lemma~1]{LRZ}.
For the lifted code, we separate the endpoints of each line by commuting changes of basis.

\Needspace{9\baselineskip}
\begin{restatable}{lemma}{SeparationLemma}\label{lem:separate}
Let $\calA,\calB\subseteq\Mat_g(\F)$ be mutually commuting unital algebras closed under transpose.
For $h=0,1$, let $A_h\in\calA^{r\times\Delta}$ and $B_h\in\calB^{r\times\Delta}$.
For each $D\in\{A,B\}$, suppose $\binom{D_0}{D_1}$ is invertible on $2r$ block columns partitioned into two sets $P_{D,0},P_{D,1}$ of size $r$.
Then there is an invertible $Q_D$ over the same algebra such that $D_hQ_D$ is invertible on $P_{D,h}$ and zero elsewhere.
For the check spaces in \cref{eq:spaces}, $E^{-1}C_X$ and $E^\top C_Z$ are the coordinate spaces on $\Omega_X$ and $\Omega_Z$, respectively, where
\begin{equation}\label{eq:qt-encoder}
    E=Q_A^{-\top}\boxtimes Q_B,\qquad
    \Omega_X=\bigcup_{h=0}^1 P_{A,h}\times P_{B,h}^c,\qquad
    \Omega_Z=\bigcup_{h=0}^1 P_{A,1-h}^c\times P_{B,h}.
\end{equation}
\end{restatable}

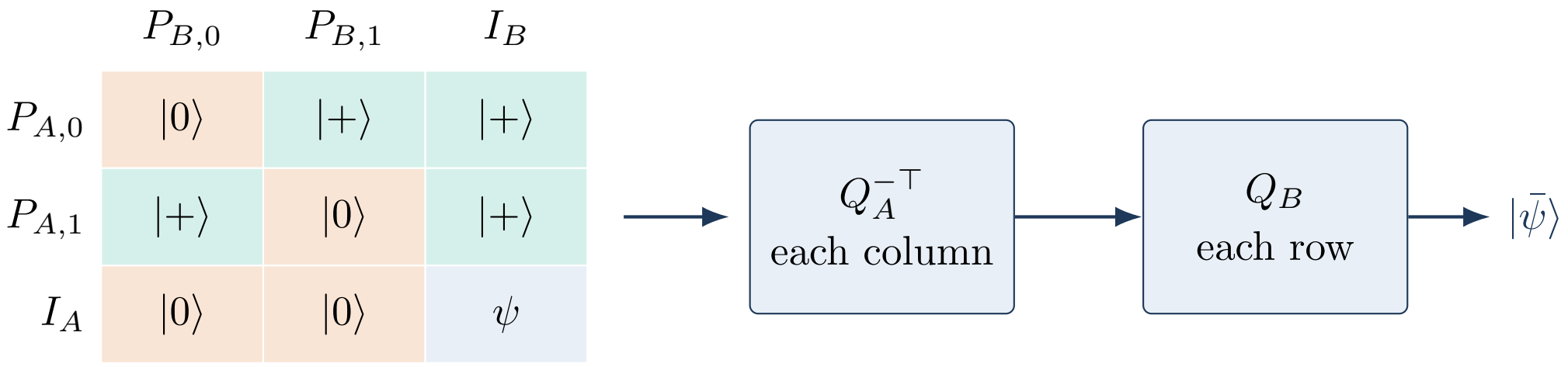
\begin{figure}[!tp]\centering
\begin{tikzpicture}[font=\small,>=Latex]
\foreach \i/\lab in {0/{P_{A,0}},1/{P_{A,1}},2/{I_A}}{
 \node[left,text height=1.55ex,text depth=.45ex] at (0,-.83*\i) {$\lab$};}
\foreach \i/\lab in {0/{P_{B,0}},1/{P_{B,1}},2/{I_B}}{
 \node[anchor=base] at (1.38*\i+.69,.69) {$\lab$};}
\foreach \i/\j/\cl/\val in {0/0/peach/{\ket{0}},1/0/mint/{\ket{+}},2/0/mint/{\ket{+}},0/1/mint/{\ket{+}},1/1/peach/{\ket{0}},2/1/mint/{\ket{+}},0/2/peach/{\ket{0}},1/2/peach/{\ket{0}},2/2/ice/{\psi}}{
 \filldraw[fill=\cl,draw=white] (1.38*\i,-.83*\j-.415) rectangle ++(1.38,.83) node[midway] {$\val$};}
\draw[navy,->,thick] (4.45,-.83)-- (5.35,-.83);
\node[draw=navy,fill=ice,align=center,rounded corners=2pt,minimum height=1.65cm,minimum width=2.25cm] (l) at (6.65,-.83) {$Q_A^{-\top}$\\[2pt] each column};
\node[draw=navy,fill=ice,align=center,rounded corners=2pt,minimum height=1.65cm,minimum width=2.25cm] (r) at (10,-.83) {$Q_B$\\[2pt] each row};
\draw[->,navy,thick] (l)--(r);
\draw[->,navy,thick] (r.east)-- ++(.7,0) node[right] {$\ket{\bar\psi}$};
\end{tikzpicture}
\caption[Coherent encoding within a single code block]{%
\textbf{Coherent encoding within a single code block.}
For the row labels ($D=A$) and column labels ($D=B$), the disjoint pivot sets $P_{D,0}$ and $P_{D,1}$ separate the two endpoint constraints of a line.
The remaining labels form $I_D$.
The blue regions $I_A\times I_B$ across all addresses jointly hold the logical state $\ket{\psi}$.
Hadamards prepare the green sites in $\ket{+}$, while the orange sites remain in $\ket{0}$.
The encoder applies the inverse transpose $Q_A^{-\top}$ to each column and $Q_B$ to each row.
Together these changes of basis map the input stabilizers to the code stabilizers and produce $\ket{\bar\psi}$ with no additional ancilla qubits.}
\label{fig:rectangles}
\end{figure}

In \cref{fig:rectangles}, $(A_hQ_A)^\top$ fills the rows $P_{A,h}$ and $\ker(B_hQ_B)$ excludes the columns $P_{B,h}$.
Each check space has dimension $2r(\Delta-r)g$, the number of native checks of that type.
Let $I_A,I_B$ be the unused labels in each direction.
By \cref{eq:qt-encoding-condition}, $U_E$ encodes the $(\Delta-2r)^2g$ logical qubits on $\Omega_L=I_A\times I_B$ with $\ket{+}$ on $\Omega_X$ and $\ket{0}$ on $\Omega_Z$.
See \proofloc{lem:separate}{sec:endproof} for the proof and \cref{sec:ipivot} for an example.

\subsection{Reduction to Two Line Inverses}\label{subsec:sparse-encoding}

Reorder the labels so that $F=(F_0\ F_1)$ with $F_0$ invertible.
Then $C(u,t)=(F_0^{-1}(u+F_1t),t)$ gives $FC=(I_r\ 0)$.
Augmentation $\aug(\sum_t a_t L_t)=\sum_t a_t$ replaces each translation by $1$.
By \cref{eq:stack}, $\binom{F}{F\sigma}C$ has rank $2r$, so the bottom rows have rank $r$ outside the first $r$ columns.
Order the remaining labels so that $M_*=\aug M$ is invertible in
\begin{equation}\label{eq:qt-block-choice}
    \binom{A_0}{A_1}(C\otimes I_g)=
    \begin{pmatrix}I_{rg}&0&0\\ W_0&M&W_f\end{pmatrix}.
\end{equation}

The normalized pivot $U=(M_*^{-1}\otimes I_g)M$ has identity augmentation.
For a finite $2$-group, $\ker\aug$ is nilpotent~\cite[Sec.~1.5]{Iyengar2004}.
Thus $U-\Id$ is nilpotent, so $U$ and $M$ are invertible over $\F[G]$ (\cref{sec:aug-nil}).
Since $C$ preserves the span of the first $2r$ labels, they also give an invertible minor of the original stack.

On each column, let $u,v$ hold the two sets of $rg$ pivot coordinates and $z$ the $(\Delta-2r)g$ free coordinates.
In \cref{eq:qt-block-choice}, the first endpoint reads $u$ and the second reads $W_0u+Mv+W_fz$.
To cancel the dependence of the second endpoint on $u$ and $z$, we update $v$ by the shear
\begin{equation}\label{eq:qt-QA}
    S(u,v,z)=(u,v+M^{-1}(W_0u+W_fz),z),\qquad Q_A=(C\otimes I_g)S .
\end{equation}
The two endpoints now read separate pivot registers,
\begin{equation}\label{eq:qt-A-separated}
    A_0Q_A=(I_{rg}\ 0\ 0),\qquad A_1Q_A=(0\ M\ 0).
\end{equation}

\begin{lemma}\label{lem:reduce}
Let $S$ be the column shear in \cref{eq:qt-QA} and $S'$ the row shear obtained by replacing $F$ with $J$ and left translations with right translations.
The encoder applies $S^\top$ to each column and $S'$ to each row.
For fixed $\Delta$, this requires only $O(N)$ additional gates in constant depth.
\end{lemma}
\begin{proof}
The translation algebras commute and are closed under transpose, so \cref{lem:separate} gives $Q_A^{-\top}$ on columns and $Q_B$ on rows.
Since $S$ leaves $u,z$ unchanged, applying it twice cancels the update to $v$.
Hence $Q_A^{-\top}=(C^{-\top}\otimes I_g)S^\top$.
On rows, $Q_B=(C'\otimes I_g)S'$, where $C'$ is the label map for $J$.
The initial Hadamards and the fixed label maps $C^{-\top},C'$ have constant-size circuits per address~\cite{PMH} and run in parallel across addresses.
\end{proof}

Address inversion takes $R_t$ to $L_{t^{-1}}$, so the same inversion algorithm applies in both directions.
The shear $S$ adds $U^{-1}V(u,z)$ to $v$, with $V=(M_*^{-1}\otimes I_g)(W_0\ W_f)$.
Each translation term in $V$ takes one CNOT matching.
In either direction, $M^{-1}$ has $\Theta(g^2)$ nonzero entries.
Indeed, each free unit input completes to a nontrivial logical operator of weight $\Omega(g)$, and $W_f$ has bounded row weight (\cref{lem:slice,sec:lineweight}).

\Cref{app:example} illustrates this reduction for the 
$[[16,4,2]]$ and $[[128,32,3]]$ quantum Tanner codes.
In both examples, the pivot matrix $M$ is a permutation 
matrix, and each of the two line transformations can be 
implemented in two CNOT layers.
Together with the initial layer of Hadamard gates, these 
transformations yield a depth-five encoder with no 
additional ancilla qubits.

\subsection{Lifting a Quotient Inverse}\label{sec:trial}

Write $G=A\rtimes H$ with $A\cong\F^m$, $h=|H|=\Theta(m)$ and $g=h2^m$.
For a basis $(e_i)$ of $A$, the elements $y_i=1+[e_i]$ of $\F[A]$ commute, satisfy $y_i^2=0$ and generate a square-free monomial basis~\cite[Sec.~1.4]{Iyengar2004}.
For the augmentation ideal $I$ of $\F[A]$, membership in $I^j$ means that all terms have degree at least $j$, componentwise for vectors.

Writing $(\phi,t)=(0,t)(t^{-1}\phi,1_H)$ makes $\F[G]^r$ a free right $\F[A]$-module of rank $rh$.
Left multiplication by $U$ is linear over $\F[A]$ and reduces modulo $I$ to the quotient matrix $\overline U$ on $H$.
Lift $\overline U^{-1}$ to $B$ by using its binary entries as scalars in $\F[A]$.
For each $\psi\in A$, one copy acts on the addresses $(t\psi,t)$ with $t\in H$.

\begin{lemma}\label{lem:raise}
Let $P\in\Mat_{rh}(\F[A])$ satisfy $UP\equiv\Id\pmod I$.
For a power of two $z$, the trial inverse $P_z=P(UP)^{z-1}$ satisfies
\begin{equation}\label{eq:lifted-trial}
    J_z=\Id+UP_z=(\Id+UP)^z,\qquad J_z I^j\subseteq I^{j+z}\quad(j\ge0).
\end{equation}
\end{lemma}
\begin{proof}
Repeated squaring gives $\Id+(UP)^z=(\Id+UP)^z$ in characteristic two.
Each entry of $\Id+UP$ lies in $I$, so each entry of its $z$th power lies in $I^z$.
\end{proof}

The recursive choice $P=B$ gives $P_z=B(UB)^{z-1}$.
At the first extension, $\overline U^p=\Id$ for a power of two $p$ (\cref{sec:fast-seed}), so $P=U^{p-1}$ gives $P_z=U^{pz-1}$ using only sparse multiplications.

\begin{figure}[!tp]
\centering
\begin{tikzpicture}[
  font=\small,
  stage/.style={draw=navy!60,rounded corners=1pt,fill=ice,
    text width=4.15cm,minimum height=47pt,align=center,inner sep=4pt,outer sep=0pt},
  flow/.style={-{Stealth[length=5.5pt]},draw=black!65,semithick,rounded corners=3pt}
]
\foreach \pos/\id in {-5.2/low,0/trial,5.2/high}{
 \node[stage,minimum height=53pt] (\id) at (\pos,0) {};}
\begin{scope}[every node/.style={font=\small,anchor=base,inner sep=0pt}]
\node at (-5.2,.44) {\textbf{Low degrees} $<a$};
\node at (0,.44) {\textbf{Trial} $a,\ldots,a'-1$};
\node at (5.2,.44) {\textbf{High degrees} $\ge a'$};
\node at (-5.2,-.10) {$u_{\mathrm{lo}}\equiv U^{-1}x\pmod{I^a}$};
\node at (0,-.10) {$v=P_z w$};
\node at (5.2,-.10) {$u_{\mathrm{hi}}=U^{-1}e$};
\node at (-5.2,-.64) {$w=x+Uu_{\mathrm{lo}}\in I^a$};
\node at (0,-.64) {$e=w+Uv\in I^{a'}$};
\node at (5.2,-.64) {$u_{\mathrm{hi}}\in I^{a'}$};
\end{scope}

\node[draw=MidnightBlue!65,rounded corners=1pt,fill=mint,
  minimum width=10.8cm,inner sep=5pt,anchor=north] (output)
  at ([yshift=-34pt]trial.south)
  {Add $u_{\mathrm{lo}}+v+u_{\mathrm{hi}}=U^{-1}x$ to the target and clear the work registers};
\draw[flow] (low.east) -- node[above] {$w$} (trial.west);
\draw[flow] (trial.east) -- node[above] {$e$} (high.west);
\coordinate (low turn) at ([yshift=-17pt]low.south);
\coordinate (high turn) at ([yshift=-17pt]high.south);
\coordinate (low in) at ([xshift=-4.3cm]output.north);
\coordinate (high in) at ([xshift=4.3cm]output.north);
\draw[flow] (low.south) -- (low turn)
  -- (low in |- low turn) -- (low in);
\node[anchor=base,inner sep=0pt] at ([xshift=.45cm,yshift=-13pt]low.south) {$u_{\mathrm{lo}}$};
\draw[flow] (trial.south) -- (output.north);
\node[anchor=base west,inner sep=0pt] at ([xshift=4pt,yshift=-13pt]trial.south) {$v$};
\draw[flow] (high.south) -- (high turn)
  -- (high in |- high turn) -- (high in);
\node[anchor=base,inner sep=0pt] at ([xshift=-.45cm,yshift=-13pt]high.south) {$u_{\mathrm{hi}}$};
\end{tikzpicture}
\caption[Exact inversion by separating low, middle, and high degrees]{%
\textbf{Exact inversion by separating low, middle, and high degrees.}
The horizontal arrows track the residuals of the binary system $Uu=x$ on a row or column.
In the square-free monomial basis, $I^j$ consists of vectors with no terms below degree $j$.
Solving below degree $a$ leaves $w\in I^a$.
One application of the trial inverse gives $v=P_z w$ and a new residual $e=w+Uv\in I^{a'}$, where $a'=a+z$.
This resolves all $z$ middle degrees at once.
Since $U^{-1}$ preserves $I^{a'}$, the final correction cannot change any lower coefficient.
The circuit adds the exact sum $u_{\mathrm{lo}}+v+u_{\mathrm{hi}}=U^{-1}x$ to the target and clears its workspace.}
\label{fig:quotient-inverse}
\end{figure}
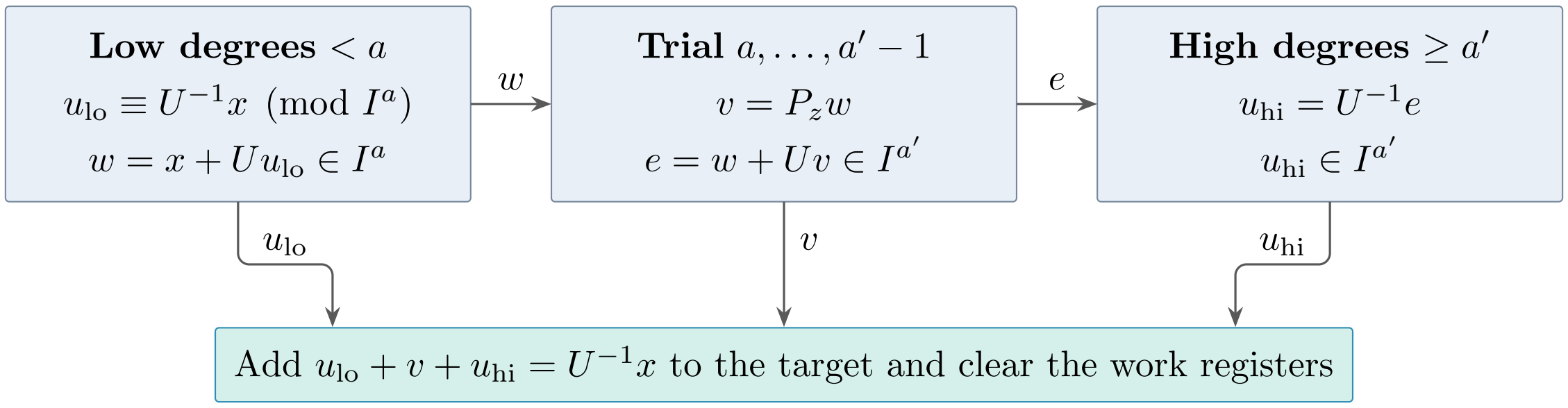

There are $\binom mj$ monomials of degree $j$.
We use the trial for the $z$ degrees nearest $m/2$ and solve exactly on the two tails (\cref{fig:quotient-inverse}).

\begin{lemma}\label{lem:correct}
For a trial in \cref{lem:raise} with $z<m$, set $a=\lceil(m-z)/2\rceil$ and $a'=a+z$.
Choose $u_{\mathrm{lo}}\equiv U^{-1}x\pmod{I^a}$ and put $w=x+Uu_{\mathrm{lo}}$.
Then $e=w+UP_z w\in I^{a'}$ and
\begin{equation}\label{eq:boundary-correction}
    U^{-1}x=u_{\mathrm{lo}}+P_z w+U^{-1}e,\qquad U^{-1}e\in I^{a'}.
\end{equation}
\end{lemma}
\begin{proof}
Since $w\in I^a$, \cref{eq:lifted-trial} gives $e\in I^{a'}$.
The inverse preserves this ideal.
Applying $U$ to the sum gives $Uu_{\mathrm{lo}}+w=x$.
\end{proof}

\subsection{Polynomial Evaluation and the Cost of Inversion}\label{sec:cost}

Each tail requires a change of basis on $2^m$ addresses.
An address $T\subseteq\{1,\ldots,m\}$ represents $\prod_{i\in T}(1+y_i)$.
Thus the coefficient of $y_S=\prod_{i\in S}y_i$ sums all entries with $T\supseteq S$.
The low readout is $E_{m,a-1}^\top$ for the evaluation map below.
Conversely, $y_S$ contributes to $T$ exactly when $T\subseteq S$, or $S^c\subseteq T^c$.
The high expansion is therefore $E_{m,m-a'}$ after complementation, as in the Reed--Muller description of ideal powers~\cite{Berman1967}.

A CNOT adder for $T$ sends $(x,y,0)$ to $(x,y+Tx,0)$ for all $x,y$ and restores its work bits.

\Needspace{8\baselineskip}
\begin{restatable}{lemma}{EvaluationLemma}\label{lem:boundary-evaluation}
For integers $m\ge1$ and $0\le\nu\le m$, let $E_{m,\nu}$ map the coefficients of a multilinear polynomial of degree at most $\nu$ over $\F$ to its values on $\F^m$.
Set $q=2^m$, $L=\lceil\log_2(m+2)\rceil$ and $D=m/2-\nu$.
If $D\ge128\sqrt m\,L$, then $E_{m,\nu}$ and $E_{m,\nu}^\top$ admit CNOT adders with
\begin{equation}\label{eq:eval-resources}
    O(qmL^2/D)\ \text{gates},\qquad O(m)\ \text{depth},\qquad O(q)\ \text{clean work bits}.
\end{equation}
A deterministic algorithm lists either circuit in $q\,\poly(m)$ bit operations.
\end{restatable}

At each split, group the monomials in $10L$ variables by degree.
Their coefficients are polynomials (rows) in the remaining $u$ variables, with a common degree bound $k$ in each group.
Assign rows evenly to the $u$ variables, one field point per variable.
For each monomial with support $S$, pack its coefficients at each point into field symbols.
For each symbol position, interpolate at the $|S|\le k$ points indexed by $S$.
Subtracting the interpolated values removes every term containing a row's assigned variable, so each residual table has half the length.

For a group of $v$ rows that recurses, $k/u\le 1/2-\Omega(D/m)$.
Even with padding, the shared part needs at most $(1/2-\Omega(D/m))v$ full tables.
Together with the $v$ half tables, this gives a geometric decrease in total length.
We implement the additive fast Fourier transform of Lin, Chung and Han~\cite[Sec.~III]{LinChungHan2014} reversibly at $O(L^2)$ gates per entry.
See \proofloc{lem:boundary-evaluation}{sec:boundary-evaluation} for the bounds including padding, batching and transposition.

\Needspace{13\baselineskip}
\begin{lemma}\label{lem:inverse}
Let $G=A\rtimes H$ be a finite $2$-group with $A\cong\F^m$, $h=|H|=\Theta(m)$ and $g=|G|$.
For fixed $r$, let $U=\sum_{t\in G}U_t t\in\Mat_r(\F[G])$ have $O(1)$ nonzero coefficient matrices and $\sum_t U_t=I_r$.
Let $\overline U$ be its projection to $\Mat_r(\F[H])$.
Use the left regular representations of both groups.

Under either condition below, a CNOT circuit with unrestricted connectivity implements $(x,y,0)\mapsto(x,y+U^{-1}x,0)$ for all $x,y\in\F^{rg}$ in depth $O(m)$ with $O(g)$ clean work bits.
\begin{enumerate}\setlength{\itemsep}{0pt}\setlength{\parskip}{0pt}
    \item[(i)] If $\overline U^p=\Id$ for a power of two $p=O(\log m\log\log m)$, the circuit uses $O(gp\sqrt m\log m)$ gates.
    \item[(ii)] If the analogous adder for $\overline U^{-1}$ uses $O(hf(h))$ CNOTs, depth $O(\log h)$ and $O(h)$ clean work bits, the circuit uses $O(g\sqrt m\log m\,(1+f(h)))$ gates.
\end{enumerate}
\end{lemma}
\begin{proof}
Both inverses exist by nilpotence of the augmentation ideal~\cite[Sec.~1.5]{Iyengar2004}.
With $L=\lceil\log_2(m+2)\rceil$, take the least power of two $z\ge512\sqrt m\,L$.
For large $m$, $z<m$.
This balances the trial length $z$ with the $O(mL^2/z)$ cost per address of converting the tails.

\emph{Low and high degrees.}
The low readout and high expansion have gaps $m/2-a+1$ and $a'-m/2$, both at least $z/2$.
By \cref{lem:boundary-evaluation}, all $rh$ components in parallel use $O(rh\,2^m mL^2/z)=O(gz)$ gates, depth $O(m)$ and $O(g)$ work bits.

Write $U^{-1}=\sum_S a_S y_S$ over $\F[A]$.
For low coefficients $v_T$, compute $\sum_{T\subseteq S}a_{S\setminus T}v_T$ by ranked subset convolution~\cite[arXiv, Sec.~2.4]{BHKK}.
For the high tail, use the transpose of the product with coefficients $a_T^\top$ on the complemented indices.
The restricted products and basis changes use $O((rh)^2m^2)$ gates and work bits per index in depth $O(m)$ (\cref{sec:fast-inverse-adder}).
The tails contain at most $2^{m+1}\exp(-z^2/(2m))$ indices (\cref{sec:evol}).
Since $z^2/m=\Omega(\log^2 m)$, both totals are $O(g)$.

\emph{Middle degrees.}
A round $(a,b)\mapsto(b,a+Tb)$ has matrix $D_T$ satisfying the Fibonacci polynomial recurrence $D_T^2=\Id+\diag(T,T)D_T$~\cite[Eq.~(1)]{SeyfarthRanade}.
For a power of two $j$, repeated squaring gives $D_T^{2j}=\Id+\diag(T^j,T^j)D_T^j$.
Hence $j$ rounds on $(w,0)$ put $T^{j-1}w$ in the second register (\cref{sec:power-adder}).

In case~(i), take $T=U$ and $j=pz$.
Each round uses a fixed number of translation matchings, giving $O(gpz)$ gates and depth $O(pz)=O(m)$.
In case~(ii), take $T=UB$ and $j=z$, then apply $B$ once more.
Each round computes $B$ with $2^m$ parallel quotient adders, adds the $U$ image and undoes $B$.
The trial uses $O(gz(1+f(h)))$ gates and depth $O(z\log h)=O(m)$.

Both trials reuse $O(g)$ work bits.
Each residual costs $O(g)$ gates in constant depth.
Add the three terms in \cref{eq:boundary-correction} to the target and reverse their computation.
\end{proof}

\subsection{Workspace Within One Code Block}\label{sec:borrow}

\begin{restatable}{lemma}{WorkspaceLemma}\label{lem:width}
Fix a height $i\ge1$ in the tower of \cref{sec:extension} and let $g_i=|G_i|$.
For sufficiently large $s$, the adder of \cref{lem:inverse} for a normalized $r\times r$ pivot needs at most $c_i r g_i$ clean work bits, where $c_i$ depends only on $i$.
\end{restatable}

At height $i>1$, the parallel quotient calls use at most $2^{m_i}c_{i-1}rg_{i-1}=c_{i-1}rg_i$ work bits.
For any fixed local data, the tails use $o(rg_i)$ bits.
The remaining registers have total width $O(rg_i)$ with an absolute constant (\proofloc{lem:width}{sec:widthproof}).

We borrow qubits by adapting the two-pass method of Du, Cheng and Ma~\cite[Lemma~S17]{DCM}.

\begin{restatable}{lemma}{BorrowingLemma}\label{lem:dirty}
Let $A$ be a CNOT adder for $T\in\F^{p\times p}$ with $W$ clean work bits.
For any binary $V$ with $p$ rows, one can add $TVx$ to $y$ and restore $2p+W$ borrowed qubits in any joint state.
This uses $A$ and $A^{-1}$ twice each, two additions of $Vx$ and two CNOT layers into $y$.
\end{restatable}

\begin{figure}[!tp]\centering
\begingroup\small
$\hspace{1em}\Qcircuit @C=.93em @R=1.06em @!R {
    \lstick{x}&\ctrl{1}&\qw&\qw&\qw&\ctrl{1}&\qw&\qw&\qw&\rstick{x}\qw\\
    \lstick{w}&\gate{+JV}&\gate{A}&\ctrl{1}&\gate{A^{-1}}&\gate{+JV}&\gate{A}&\ctrl{1}&\gate{A^{-1}}&\rstick{w}\qw\\
    \lstick{y}&\qw&\qw&\gate{+P}&\qw&\qw&\qw&\gate{+P}&\qw&\rstick{y+TVx}\qw
}\hspace{3.5em}$
\endgroup
\caption[Two-pass addition with borrowed qubits]{%
\textbf{Two-pass addition with borrowed qubits.}
The circuit adds a linear function of the input $x$ to the target $y$ using a register $w$ in an arbitrary state.
The gates marked $+JV$ add $JVx$ to $w$. Here $V$ is a binary linear map and $J$ embeds its output into the input wires of the CNOT circuit $A$.
Let $P$ select the target wires of $A$ and set $T=PAJ$.
The two $+P$ gates add $PA(w+JVx)$ and $PAw$ to $y$, respectively.
The two copies of $PAw$ cancel modulo two, leaving $PAJVx=TVx$.
The two applications of $A^{-1}$ and the paired $+JV$ operations restore $w$ exactly, even for entangled inputs.}
\label{fig:borrow}
\end{figure}
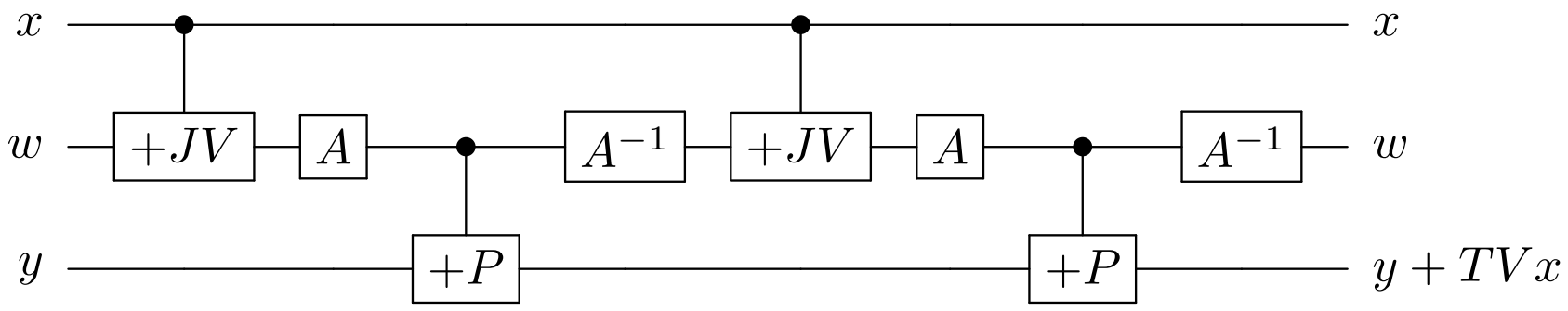

In \cref{fig:borrow}, $J$ injects into the input of $A$ and $P$ selects its target, so $PAJ=T$.
The two passes add $PA(w+JVx)+PAw=TVx$ to $y$ and restore $w$ even on entangled inputs (\proofloc{lem:dirty}{sec:dirtyproof}).

\subsection{Circuit Generation and Total Cost}\label{sec:generate}

\begin{restatable}{lemma}{GenerationLemma}\label{lem:listing}
Fix the height and local data of the family in \cref{sec:family}.
Given the seed truncation level $s$, a deterministic algorithm lists the native checks and encoder layers, including wire indices, in $N(\log N)^{O(1)}$ bit operations.
\end{restatable}

Right translations commute with $U^{-1}$, so its $r$ columns at the group identity determine the entire inverse.
The last kernel has index $h=\Theta(\log g)$.
For the least power of two $d_0\ge2rh$, \cref{lem:index-period} gives $U^{-1}=U^{d_0-1}$.
Thus fewer than $4rh$ sparse applications of $U$ per column suffice.
Only the classical generator uses this period.
Translating the columns to the $h$ coset representatives gives the $r^2hg$ bits needed for the coefficient transforms (\proofloc{lem:listing}{sec:list}).

\Needspace{8\baselineskip}
\MakeLinkTarget*{pf:thm:main}
\begin{proof}[Proof of \cref{thm:main}]
In the construction of \cref{thm:family}, fix any height $\ell\ge1$ before choosing $\Delta$.
Since $r\le\Delta/4$ and $c_\ell$ depends only on $\ell$ (\cref{lem:width}), we can repeat the paired generating list until
\begin{equation}\label{eq:borrow-fit}
    (2+c_\ell)r\le(\Delta-1)\Delta .
\end{equation}
Repetition preserves \cref{eq:margin}.
Choosing $F,J$ by \cref{lem:choice} thus gives a qLDPC family with $d=\Omega(N)$ and the ranks in \cref{eq:stack}.
These ranks give the pivots of \cref{subsec:sparse-encoding}.
By \cref{lem:separate}, the checks are independent and $K/N=(1-2r/\Delta)^2\ge R$.
Hadamards on $\Omega_X$ followed by $U_E$ encode any logical input.

Process the $2\Delta$ lines of \cref{lem:reduce} in sequence.
By \cref{lem:dirty} with $T=U^{-1}$, each shear borrows at most $(2+c_\ell)rg$ of the $(\Delta-1)\Delta g$ qubits outside its line.
Adding $Vx$ takes $O(g)$ gates in constant depth.
Reversing the CNOT order and exchanging controls and targets~\cite{PMH} transposes $S\oplus\Id$ to $S^\top\oplus\Id$, so the column circuit also restores the borrowed qubits.

Let $f_i$ count gates per address for one inverse at height $i$ and set $z_i=\Theta(\sqrt{m_i}\log m_i)$.
Jennings' formula~\cite{Jen,Dim} gives a seed period $p=O(\log m_1\log\log m_1)$ (\cref{sec:fast-seed}).
Projection preserves sparsity and identity augmentation, so \cref{lem:inverse} gives $f_1=O(pz_1)$ and $f_i=O(z_i(1+f_{i-1}))$ for $i>1$.
The number of lines and passes is fixed. Thus for some constant $c$,
\begin{equation}\label{eq:main-product}
    \text{gate count}\le cNp\prod_{i=1}^{\ell}z_i\le N(\log N)^{1/2+o(1)}.
\end{equation}
Indeed, $m_\ell=\Theta(\log N)$ and $m_i=\Theta(\log m_{i+1})$ for $i<\ell$ by \cref{lem:quot}.
Thus $z_\ell=(\log N)^{1/2+o(1)}$ and $p\prod_{i<\ell}z_i=(\log N)^{o(1)}$ (\cref{eq:fast-size}).

Each line has depth $O(m_\ell)=O(\log N)$.
An $X$ on one logical input must reach at least $d$ qubits.
Each layer at most doubles its support, so depth is at least $\lceil\log_2 d\rceil$~\cite[Sec.~1.3]{AGHS}.
Reversing the layers unencodes at the same cost.
\Cref{lem:listing} gives the classical running time.
\end{proof}

\FloatBarrier
\Needspace{10\baselineskip}
\section{Single-Shot Decoding from a Noisy Syndrome}\label{sec:decoding}

\subsection{Decoding with Repeated Labels}\label{sec:parallel}

Here, we consider classical decoding for the quantum Tanner codes constructed above.
We adapt the decoder of Leverrier and Z\'emor~\cite{LZd} and the single-shot analysis of Gu et al.~\cite[Theorems~4.17 and~4.20]{Gu}.
The decoding complexity is as follows.

\Needspace{6\baselineskip}
\begin{theorem}\label{thm:decode}
There is an asymptotically good qLDPC family of binary quantum Tanner codes with deterministic single-shot decoding.
For block length $N$, decoding takes $O(N)$ sequential time or $O(\log N)$ parallel depth.
The parallel decoder uses $O(N\log N)$ bounded-fan-in Boolean gates.
\end{theorem}
\begin{proof}
We use the family and native checks of \cref{thm:main}.
Let $w$ be the minimum weight of the Pauli error modulo stabilizers and $t$ the number of incorrect syndrome bits in one measurement round.
For correctness, assume $w+t\le\tau N$ for a sufficiently small constant $\tau>0$.

For $X$ errors, each class $j\in\{01,10\}$ yields a correction $p_j$ by assembling minimum-weight \emph{patches} matching the reported $Z$ syndromes on its grids.
The local checks are independent, so every report admits a patch.

An edge assignment $u$ consists of $C_L$-columns and $C_R$-rows.
On each face, $\partial u$ sums all four edge bits and $R_{01}u$ sums the two at the $01$ corner.
Starting from $u=0$, the decoder maintains the disagreement and correction
\[
    z=p_{01}+p_{10}+\partial u,\qquad
    \widehat e_X=p_{01}+R_{01}u .
\]
Let $I(z)$ consist of vertices admitting an assignment $f$ supported on their incident edges with $\wt(z+\partial f)<\wt(z)$.
At each selected vertex the decoder adds the first such $f$ to $u$, breaking all ties deterministically.

Let $e$ be a minimum-weight representative of the $X$ error and $t_Z$ the number of faulty $Z$ reports.
Write $z=\partial h+y$ for an edge assignment $h$ and a fixed discrepancy $y$ supported on faulty grids.
Minimize the number $N_{\mathrm e}$ of active edges under the vertex changes in \cref{sec:count}.
Then
\[
    \wt(y)\le\Delta^2 t_Z,\qquad
    |e+\widehat e_X|_X\le\Delta N_{\mathrm e}+\Delta^2 t_Z .
\]
In \cref{sec:recon} we derive these estimates and show that $N_{\mathrm e}=O(w+t_Z)$ throughout decoding.

Uniform repetition preserves the normalized walks, and \cref{lem:incidence} counts parallel edges with their full multiplicity because each face retains both labels.
At a vertex outside $I(z)$, at most half the support of any local change $\partial f$ meets $\supp z$.
Thus \cref{lem:improve} uses $x=\rho/2$ to count improving vertices and $x=\rho$ for the true defect $\partial h$.
Both satisfy $x^2-(x+4)\lambda>0$ by \cref{eq:margin}.
Since $g=N/\Delta^2$, choosing $\tau$ sufficiently small absorbs the $O(N_{\mathrm e}^2/g)$ terms, giving
\begin{equation}\label{eq:two-decoder-bounds}
    N_{\mathrm e}=O\bigl(|I(z)|+\wt(y)\bigr),\qquad
    N_{\mathrm e}=O\bigl(\wt(\partial h)\bigr).
\end{equation}

The sequential decoder queues all vertices and requeues only corners of changed faces.
At most $N$ moves are possible, each triggering $O(1)$ tests at fixed $\Delta$.
With indexed access to the check incidence lists, each test and queue operation takes $O(1)$ time.
The queue therefore empties in $O(N)$ time with $I(z)=\varnothing$, giving $N_{\mathrm e}=O(t_Z)$ by the first estimate.

Each parallel round selects a maximal set of disjoint grids at vertices in $I(z)$ by processing the four classes in order.
Each grid meets at most $3\Delta^2$ others, so $\wt(z)$ decreases by at least $|I(z)|/(1+3\Delta^2)$.
Combining this decrease with the first estimate and $\wt(z)\le\Delta N_{\mathrm e}+\wt(y)$ yields $\wt(z_j)\le(1-\kappa)^j N+c\wt(y)$ after $j$ rounds for constants $0<\kappa<1$ and $c>0$.
The detailed contraction argument appears in \cref{sec:parallelproof}.
Once $(1-\kappa)^jN<1$, integrality and the second estimate give $N_{\mathrm e}=O(\wt(z_j+y))=O(t_Z)$.
Each of the $O(\log N)$ rounds uses $O(N)$ gates in constant depth.

Both schedules leave reduced $X$ weight $O(t_Z)$.
Applying the dual pair at classes $00,11$ gives reduced $Z$ weight $O(t_X)$ for $t_X$ faulty $X$ reports.
Thus the residual Pauli error has weight $O(t_X+t_Z)=O(t)$ modulo stabilizers.
\end{proof}

\subsection{Lower Bounds for Deterministic Decoders}

Leverrier and Z\'emor~\cite{LZd} established upper bounds of $O(N)$ sequential time and $O(\log N)$ parallel time for decoding quantum Tanner codes.
Wills et al.~\cite[Theorem~1]{Wills2026} constructed classical decoding circuits of linear size or logarithmic depth for another family of quantum codes.
We prove new lower bounds on syndrome-bit queries and circuit depth for deterministic decoders of binary CSS codes.

\begin{proposition}\label{prop:decoding-lower}
Let $m\ge1$ be an integer and consider a binary CSS code encoding at least one qubit.
Suppose a deterministic decoder outputs the binary $X$ and $Z$ components of a Pauli correction from the exact syndrome.
If it corrects every Pauli error of weight at most $m$ modulo stabilizers, it must query at least $m+1$ individual syndrome bits in the worst case.
Any Boolean circuit computing the correction with fan-in bounded by $b\ge2$ has depth at least $\lceil\log_b(m+1)\rceil$.
\end{proposition}
\begin{proof}
We may truncate a query tree at its worst-case depth on the promised syndromes, assigning arbitrary outputs to unfinished branches.
For a pure $X$ error $e$, write $D_X(H_Ze)$ for the $X$ component of the correction.
Choose $\ell\in\ker H_Z\setminus C_X$ and $v\in C_X^\perp$ with $v^\top\ell=1$.
Exact recovery implies that
\[
    P(e)=v^\top\bigl(e+D_X(H_Ze)\bigr)
\]
vanishes for $\wt(e)\le m$, but $P(\ell)=1$ since $\ell$ and $0$ have the same syndrome.
By interpolation on a Hamming ball~\cite[Sec.~1]{GKZ}, the multilinear degree of $P$ over $\F$ exceeds $m$.
Hence some correction bit has degree at least $m+1$ in $e$.

Each query reads a parity of $e$, so the query tree has depth at least $m+1$ by the degree bound for parity decision trees~\cite[arXiv, Prop.~3]{MJM}.
In a depth-$D$ circuit of fan-in $b$, each output depends on at most $b^D$ syndrome bits~\cite[arXiv, Eq.~(2)]{BGK} and thus has degree at most $b^D$ in $e$.
It follows that $b^D\ge m+1$.
\end{proof}

Taking $m=\lfloor\tau N\rfloor$ in \cref{prop:decoding-lower} gives matching lower bounds of $\Omega(N)$ individual syndrome-bit queries and $\Omega(\log N)$ bounded-fan-in depth for \cref{thm:decode}.

\FloatBarrier
\section{Gibbs State Preparation}
\label{sec:thermal}

We can use quantum error-correcting codes to prepare Gibbs states
of their check Hamiltonians~\cite{HJV,ShumCapel}.
For CSS codes with independent checks, we show how to adapt the
encoding circuit to prepare these states at any temperature.
For our quantum Tanner codes, exact Gibbs state preparation matches
the near-linear gate count and logarithmic depth of encoding.
At any inverse temperature $\beta\ge0$, our circuit prepares the
Gibbs state of the native check Hamiltonian using
$N(\log N)^{1/2+o(1)}$ gates in depth $O(\log N)$ with $O(N)$
additional qubits.
We prove that this depth is asymptotically optimal at
sufficiently low temperatures (\cref{thm:gibbs}).

\subsection{From Encoding to State Preparation}
\label{subsec:syndrome-sectors}

Let $P_1,\ldots,P_m$ be the $m=N-K>0$ independent checks of a
binary CSS code $[[N,K,d]]$ with bounded check weight and qubit degree.
We list the $m_X$ checks of type $X$ before the $m_Z$ checks of type $Z$.
Since the checks are independent, both check matrices have right
inverses (\cref{sec:inverse-density}).

A Clifford unitary can map the independent checks $P_a$ to distinct
single-qubit $Z$ operators~\cite[Lemma~A.2]{KTL}.
We bound the cost of this change of basis when its inverse must agree
with a given encoder at zero syndrome.
The extended encoder takes a logical state and a syndrome $s=(s_X,s_Z)$.
Each bit $s_a$ specifies the eigenvalue $(-1)^{s_a}$ of $P_a$.
Write $Z_a$ for Pauli $Z$ on syndrome qubit $a$.
We allow one- and two-qubit gates with unrestricted connectivity.
All circuits in the next lemma may use $O(N)$ clean ancillas.

\Needspace{6\baselineskip}
\begin{lemma}\label{lem:signs}
Suppose a Clifford encoder $V_N$ and CNOT adders for right inverses
of $H_X$ and $H_Z$ each have size at most $S$ and depth at most $D$.
Then $V_N$ extends to an $N$-qubit Clifford unitary $U_N$ with
$U_N^\dagger P_a U_N=Z_a$ for every $a$.
The extension uses $O(S+N)$ gates in depth $O(D+1)$.
\end{lemma}
\begin{proof}
We use right inverses to select an error with a prescribed syndrome,
as in color code decoding~\cite[arXiv, Eqs.~(3)--(5)]{Chinni2019}.
For right inverses $T_X,T_Z$ of $H_X,H_Z$, respectively, set
$e_Z=T_Xs_X$ and $e_X=T_Zs_Z$. Define
\begin{equation*}
    U_N(\ket{\psi}\otimes\ket{s})
    =Z(e_Z)X(e_X)V_N\ket{\psi}.
\end{equation*}
Since $H_Xe_Z=s_X$ and $H_Ze_X=s_Z$, the output has syndrome $s$
by the CSS commutation rules of \cref{subsec:css}.
For $s=0$, the map agrees with $V_N$.
Each syndrome gives an isometric image of dimension $2^K$.
These $2^m$ images are mutually orthogonal and span the $N$-qubit
space. Thus $U_N$ is unitary and $U_N^\dagger P_a U_N=Z_a$.

First apply the encoder to the logical input and $m$ fresh zero qubits.
Use the adders to compute $e_X$ and $e_Z$ in separate registers.
Use these registers to apply $X(e_X)$ followed by $Z(e_Z)$.
Reverse the adders to clear both registers.

To clear the syndrome register, use phase kickback
as in stabilizer measurement~\cite[Sec.~4.4]{Gottesman2010}.
Apply a Hadamard to syndrome qubit $a$, use it to control $P_a$,
and apply a second Hadamard.
Since the block has eigenvalue $(-1)^{s_a}$ under $P_a$, these
gates apply $X^{s_a}$ to $\ket{s_a}$ and leave it in $\ket{0}$.
Swaps put the block on the output wires and restore all ancillas
to $\ket{0}$.

Each check has bounded weight and overlaps only $O(1)$ other checks.
We can therefore schedule the controlled checks in constant depth.
The controlled Paulis, syndrome reset, and swaps together add
$O(N)$ Clifford gates and $O(1)$ layers.
\end{proof}

To prepare the Gibbs state, we weight each syndrome sector
according to its energy. Each violated check costs energy $J_0=N/m$.
For inverse temperature $\beta\ge0$, define
\begin{equation}\label{eq:native-hamiltonian}
    \Hnat=\frac{N}{m}\sum_{a=1}^m\frac{\Id-P_a}{2},\qquad
    \Hav=\frac{\Hnat}{N},\qquad
    \rho_{\beta,N}=\frac{e^{-\beta\Hnat}}{\Tr(e^{-\beta\Hnat})}.
\end{equation}
The observable $\Hav$ measures the fraction of violated checks.
By \cref{lem:signs}, $U_N^\dagger\Hnat U_N
=J_0\sum_{a=1}^m(\Id-Z_a)/2$.
In this basis the Hamiltonian acts only on the syndrome register.
The logical qubits are therefore maximally mixed in the Gibbs state.
The Boltzmann weights factor over the syndrome bits, as they do for
hypergraph product codes~\cite[arXiv, Theorem~B.4]{HGL}.
Applying the product formula of Bergamaschi, Chen, and Liu~\cite[arXiv, Eq.~(78)]{BCL}
to the syndrome register with $\beta$ replaced by $\beta J_0$ gives
\begin{equation}\label{eq:gibbs-input}
    \rho_{\beta,N}=U_N\left[
        \frac{I_{2^K}}{2^K}\otimes\omega(p_\beta)^{\otimes m}
    \right]U_N^\dagger,\qquad
    p_\beta=\frac{1}{1+e^{\beta J_0}},
\end{equation}
where $\omega(p)=\diag(1-p,p)$.

State preparation starts from a product state and allows exact
one-qubit rotations and discarding of ancillas.
To prepare $\omega(p)$, rotate the first qubit of $\ket{00}$ about
$Y$ by $2\arcsin\sqrt p$. Apply a CNOT from the first qubit to the
second and discard the second qubit.
We prepare all inputs in parallel, with $p=1/2$ for the logical qubits
and $p=p_\beta$ for the syndrome qubits.
This adds two gate layers and $N$ ancillas (\cref{sec:pairs}).
Only the syndrome rotation angles depend on temperature.

\subsection{A Depth Lower Bound at Low Temperatures}
\label{subsec:thermal-cost}

Eldar~\cite[Theorem~31]{Eldar2021} proved an $\Omega(\log N)$ depth lower
bound for preparing Gibbs states of a family of normalized code Hamiltonians.
The bound holds for $\beta\ge C_1(\log\log N)^2$ and trace distance
at most $C_2/N^2$, where $C_1,C_2>0$ are constants.
For the CSS codes in \cref{thm:main}, we obtain the same depth bound
with both the inverse temperature threshold and the trace-distance
tolerance independent of $N$.
For any state within trace distance $\eta$ of the Gibbs state, the expected
fraction of violated checks of each type is at most $p_\beta+\eta$.
When this sum is sufficiently small, the low-energy depth bound of
Golowich and Kaufman~\cite{GK} applies.

\Needspace{12\baselineskip}
\begin{proposition}\label{prop:low}
Consider a family of binary CSS LDPC codes $[[N,K,d]]$ with $K>0$
and $d=\Omega(N)$. Let $P_1,\ldots,P_m$ be the $m=N-K$ independent
checks, with $m_X=\Theta(N)$ of type $X$ and $m_Z=\Theta(N)$ of type $Z$.
For fixed $\alpha,c>0$, assume that every $X$ or $Z$ error of reduced
weight $w\le\alpha N$ violates at least $cw$ checks.
Here $w$ is the minimum weight modulo stabilizers.
Let $\rho_{\beta,N}$ be the Gibbs state of
$\Hnat=\frac{N}{2m}\sum_{a=1}^m(\Id-P_a)$ at inverse temperature $\beta$.
There exist constants $\beta_0,\eta_0>0$ such that for all $\beta\ge\beta_0$,
any circuit that starts from a product state and outputs a state $\sigma$
within trace distance $\eta_0$ of $\rho_{\beta,N}$ has depth $\Omega(\log N)$.
The circuit may use arbitrary one- and two-qubit gates and any number
of ancillas, which it may discard.
\end{proposition}
\begin{proof}
As in~\cite[arXiv, Lemma~20]{GK}, an $X$ error that violates at most
$\xi m_Z$ checks has reduced weight at most $\xi m_Z/c$ or greater than
$\alpha N$. The same holds with $X$ and $Z$ interchanged.
Since $m_X,m_Z=\Theta(N)$, this gives the clustering property of
Anshu, Breuckmann, and Nirkhe~\cite[Property~1]{ABN}.

For $T\in\{X,Z\}$, let $A_T$ measure the fraction of violated $T$ checks.
Set $A=(A_X+A_Z)/2$. Since $K>0$ and $d=\Omega(N)$, the depth bound of
Golowich and Kaufman~\cite[arXiv, Theorem~25 and Corollary~26]{GK}
gives a constant $\epsilon>0$ such that every state $\sigma$ with
$\Tr(A\sigma)\le\epsilon$ requires depth $\Omega(\log N)$.
Their Lemma~24 applies to circuits of any width $M\ge N$.
The bound extends to mixed product inputs because we can prepare
a purification of any product state in constant depth.

By \cref{eq:gibbs-input}, each check is violated with probability
$p_\beta=(1+e^{\beta N/m})^{-1}$, so $\Tr(A\rho_{\beta,N})=p_\beta$.
Choose $\beta_0,\eta_0>0$ so that
$(1+e^{\beta_0})^{-1}+\eta_0<\epsilon$.
Since $0\le A\le\Id$ and $m\le N$, the trace-distance
bound~\cite[Lemma~9.1.1]{Wilde2019} gives, under the stated conditions,
\begin{equation*}
    \Tr(A\sigma)\le p_\beta+\tfrac12\|\sigma-\rho_{\beta,N}\|_1
    \le (1+e^{\beta_0})^{-1}+\eta_0<\epsilon. \qedhere
\end{equation*}
\end{proof}

\Needspace{13\baselineskip}
\subsection{Circuit Complexity for Quantum Tanner Codes}
\label{subsec:gibbs-circuit}

The general Clifford synthesis of Jiang et al.~\cite[arXiv, Corollary~1.2]{Jiang}
implements $U_N$ in depth $O(\log N)$ with $O(N^2/\log^2 N)$ ancillas.
For our Tanner codes, we achieve this depth with $O(N)$ ancillas
and a near-linear gate count.

\begin{theorem}\label{thm:gibbs}
For the quantum Tanner codes of \cref{thm:main}, we can prepare
the Gibbs state of the native check Hamiltonian exactly for every
$\beta\ge0$. The circuit uses $N(\log N)^{1/2+o(1)}$ gates in
depth $O(\log N)$ with $O(N)$ additional qubits.
There exist constants $\beta_0,\eta_0>0$ such that for all $\beta\ge\beta_0$,
preparing any state within trace distance $\eta_0$ of the Gibbs state
requires depth $\Omega(\log N)$.
\end{theorem}
\begin{proof}
By \cref{lem:separate}, the native checks are independent and
$m_X=m_Z=2r(\Delta-r)g=\Theta(N)$.
Disjoint pivots let us set one endpoint of a line while keeping the
other at zero. A local right inverse in the transverse direction then
selects the desired check (\cref{sec:lift}).
Both right inverses use a constant number of the encoder's line inversions.
By \cref{lem:inverse,eq:main-product}, their adders meet the encoder's
size and depth bounds with $O(N)$ clean ancillas.
\Cref{lem:signs} gives the same bounds for $U_N$.
Preparing the inputs in \cref{eq:gibbs-input} adds $O(N)$ gates
and constant depth.

For the lower bound, \cref{thm:main} gives $K>0$ and $d=\Omega(N)$.
We need small-set boundary and coboundary expansion, as in
earlier Tanner code constructions~\cite[arXiv, Theorem~8.1]{HL22}
and~\cite[arXiv, Theorem~18]{GK}.
For our family, \cref{lem:choice,eq:margin} verify the hypotheses of
\cref{lem:confinement}. Thus each $X$ or $Z$ error of reduced weight
$w\le\alpha N$ violates at least $w/K_\rho$ checks (\cref{sec:lowproof}).
The lower bound follows from \cref{prop:low} with $c=1/K_\rho$.
\end{proof}

\FloatBarrier
\section{Conclusion and Discussion}
\label{sec:conclusion}

We have shown that sparse stabilizer checks and linear distance are
compatible with depth-optimal coherent encoding at arbitrarily high
fixed encoding rates. Our quantum Tanner codes admit exact encoders
of near-linear size and logarithmic depth with no additional ancilla
qubits. A Lean formalisation of the main encoding theorem
is available in the
\href{https://github.com/real-lin-zhu/Depth-Optimal-Coherent-Encoding-of-Good-Quantum-LDPC-Codes}{\textcolor{blue}{GitHub repository}}.
In a communication setting, the sender can therefore encode an
arbitrary register using only the qubits allocated to the transmitted
block. The receiver can compute a correction from a single round of
noisy syndrome measurements in linear sequential time or logarithmic
parallel depth.

The error-correcting properties of these codes also constrain the
complexity of preparing thermal states. For the associated check
Hamiltonians, coherent syndrome control enables exact Gibbs state
preparation at any temperature in logarithmic depth with a linear
number of additional qubits. At sufficiently low fixed positive
temperatures, this depth remains optimal even for a sufficiently
small constant trace-distance error. The lower bound holds even
as the Gibbs weight of the code space vanishes with increasing
block length. Determining how the minimum preparation depth varies
with temperature remains an open problem.

Our encoding bounds assume ideal gates and unrestricted connectivity.
An important direction for future work is to quantify the tradeoffs
between encoding cost, rate, and distance at finite block lengths
under realistic connectivity constraints. A further challenge is
to design fault-tolerant encoders that limit error propagation
while preserving logarithmic depth.

A central theoretical goal is to achieve linear-size coherent
encoding while retaining logarithmic depth and using only the
qubits of the output block. Such a construction would show that
asymptotically good quantum LDPC codes can simultaneously attain
the optimal scaling of both gate count and circuit depth.

\FloatBarrier

\section*{Acknowledgements}
\addcontentsline{toc}{section}{Acknowledgements}
This work was partially supported by the National Natural Science Foundation of China (92576114), the Guangdong Provincial Quantum Science Strategic Initiative (GDZX2403008 and GDZX2503001), and the Guangdong Provincial Key Lab of Integrated Communication, Sensing and Computation for Ubiquitous Internet of Things (2023B1212010007).

\vspace{0.5cm}
\textbf{Statement of AI use.} The authors used Astra-6.2 to develop proof strategies, write verification programs, and prepare the manuscript. The authors take full responsibility for the results.

\bibliographystyle{alpha}
\bibliography{refs}

\clearpage
\appendix

\begin{center}
    \LARGE \textbf{Appendices for “Depth-Optimal Coherent Encoding of Good Quantum LDPC Codes”}
\end{center}

\vspace{1em}
\crefalias{section}{appendix}
\crefalias{subsection}{appendix}

\FloatBarrier
\section{Distance of Quantum Tanner Codes}\label[appendix]{app:distance}

\subsection{Incidence Counts with Repeated Labels}\label{sec:incid}

On a degree-$\Delta$ labelled Cayley complex with $g$ addresses, fix $N_{\mathrm{e}}$ active edges.
Let $\lambda$ bound both normalized walk norms on mean-zero functions.
We count how often these edges meet across a physical face.
At a vertex $v$, let $c_v$ and $r_v$ count active column and row lines, and write $t_v=c_v+r_v$.
For an active edge $e$, let $p_e$ count the faces on which its parallel opposite edge is also active.
For each face incident to $v$, count the active sides opposite its corner at $v$, and sum these counts to obtain $o_v$.
Throughout, the vertex class and the edge label are part of the incidence data.
Write $u_e,w_v$ for nonnegative allowances on an active edge and on a vertex, respectively.
Both allowances vanish for the logical operators in \cref{prop:distance}.
In \cref{sec:count} they account for faulty reports and vertices where a local correction reduces the disagreement.

\begin{lemma}\label{lem:incidence}
Suppose that for some $x>0$ every active edge $e$ and every vertex $v$ satisfy, respectively,
\begin{equation}
    x\Delta\le p_e+\sum_{v\in e}t_v+u_e,\qquad
    x\Delta t_v\le o_v+w_v .
\end{equation}
Then
\begin{equation}\label{eq:charged}
    [x^2-(x+4)\lambda]N_{\mathrm{e}}
    \le (x+2/\Delta)N_{\mathrm{e}}^2/g
          +\frac{x}{\Delta}\sum_e u_e
          +\frac{1}{\Delta^2}\sum_v t_vw_v .
\end{equation}
\end{lemma}
\begin{proof}
Multiply the edge inequality by $x\Delta$ and sum.
Each vertex contributes $x\Delta t_v^2$, bounded by $t_v(o_v+w_v)$.
Indeed, $t_v$ counts exactly the active edges incident to $v$, so the contribution of $t_v$ in the edge sum occurs $t_v$ times.
After substitution the inequality reads
\begin{equation}\label{eq:pre-mix}
    x^2\Delta^2N_{\mathrm{e}}
    \le x\Delta\sum_e p_e+\sum_v t_vo_v
       +x\Delta\sum_e u_e+\sum_vt_vw_v .
\end{equation}
The first two sums count parallel pairs and opposite sides, respectively.
We apply the expander mixing argument~\cite[Lem.~2.5]{HLW2006} to the two labelled walks in \cref{eq:cayley-walks}.
This gives the estimates
\begin{equation}\label{eq:mix}
    \sum_e p_e\le\Delta(N_{\mathrm{e}}/g+\lambda)N_{\mathrm{e}},\qquad
    \sum_v t_vo_v\le 2\Delta N_{\mathrm{e}}^2/g+4\lambda\Delta^2N_{\mathrm{e}} .
\end{equation}
For the first bound, fix a label of parallel edges.
The two sets of occurrences form the sides of a double cover of the walk in the other direction.
For occurrence sets of sizes $u,v\le N_{\mathrm{e}}$, mixing bounds their incidences by $\Delta(uv/g+\lambda\sqrt{uv})\le\Delta(N_{\mathrm{e}}/g+\lambda)(u+v)/2$.
Each pair contributes twice to $\sum_e p_e$.
The label classes partition the active edges, so summing $u+v$ gives $N_{\mathrm{e}}$ and proves the first bound.

For class $ij$, where $i,j\in\{0,1\}$, collect the vertex counts $c_v,r_v,o_v$ into vectors $c_{ij},r_{ij},o_{ij}$ with one entry per address.
With $M_L,M_R$ the normalized walk operators, the opposite-side counts satisfy $o_{ij}=\Delta(M_Lc_{i,1-j}+M_Rr_{1-i,j})$.
In each class the two neighbor vectors have combined mass at most $N_{\mathrm{e}}$.
Since $\sum_v t_v=2N_{\mathrm{e}}$, the constant parts of the walks contribute at most $2\Delta N_{\mathrm{e}}^2/g$.
On the mean-zero part, Cauchy--Schwarz gives the bound $\lambda\Delta(2\sum_v t_v^2)^{1/2}(\sum_v(c_v^2+r_v^2))^{1/2}$.
Since $t_v\le2\Delta$ and $c_v,r_v\le\Delta$, we have $t_v^2\le2\Delta t_v$ and $c_v^2+r_v^2\le\Delta t_v$.
Summing these inequalities bounds the mean-zero contribution by $4\lambda\Delta^2N_{\mathrm{e}}$, which proves the second bound in \cref{eq:mix}.
Substituting both bounds into \cref{eq:pre-mix} and dividing by $\Delta^2$ gives \cref{eq:charged}.
\end{proof}

\subsection{Proof of the Distance Bound}\label{sec:dist-proof}

\MakeLinkTarget*{pf:prop:distance}
\DistanceProposition*
\begin{proof}
Write $g=|G|$ for the number of group addresses.
Take a minimum-weight support vector $e$ representing a nontrivial $X$ logical.
On every $Z$ grid the restriction $P$ of $e$ is orthogonal to $C_L^\perp\otimes C_R^\perp$.
The sum of the $C_L$-column and $C_R$-row spaces is its orthogonal complement.
Indeed, a matrix orthogonal to every such column and row must have all columns in $C_L^\perp$ and all rows in $C_R^\perp$, which characterizes the tensor product.
The product expansion inequality in \cref{eq:product-expansion} therefore lets us decompose $P$ using at most $\wt(P)/(\rho\Delta)$ nonzero lines.
Place each chosen word on the corresponding labelled edge.
Every edge meets just one $Z$ vertex, so no edge is assigned twice.
Each face belongs to one grid in each of the two $Z$ classes, hence the local weights sum to $2\wt(e)$.
This gives an assignment with at most $2\wt(e)/(\rho\Delta)$ active edges.
Both $Z$ corners see $e$ on every face, so the parity of the four assigned side bits is even on each face.

At each vertex, the incident edge words form two matrices, one with columns in $C_L$ and one with rows in $C_R$.
The two matrix spaces intersect in $C_L\otimes C_R$, as follows by extending bases of $C_L$ and $C_R$ to bases of $\F^\Delta$.
Thus, any other decomposition of their sum is obtained by adding the same word of $C_L\otimes C_R$ to both matrices.
This change preserves the parity of each face.
It leaves the represented support at the $Z$ corners fixed when the change is at a $Z$ vertex, and adds an $X$ stabilizer when the change is at an $X$ vertex.
Following the minimization argument of Leverrier and Z\'emor~\cite[arXiv, Sec.~3]{LZd}, choose an assignment with the fewest active edges under these changes.
Write $N_{\mathrm{e}}$ for this minimum.
The represented logical class is unchanged, so $N_{\mathrm{e}}>0$.

Minimality ensures that any corner with $t_v$ active sides has corner sum of weight at least $\rho\Delta t_v$.
Otherwise product expansion would give a decomposition into fewer lines and a permitted change.
A nonzero edge word has weight at least $\rho\Delta$ by testing product expansion on a single nonzero line.
At each face with a nonzero bit on an active edge, the even parity gives a second nonzero side.
Parallel partners contribute at most $p_e$, and each active perpendicular edge at an endpoint accounts for at most one face there.
A nonzero corner sum requires a nonzero opposite side.
The partner counts therefore satisfy $\rho\Delta\le p_e+\sum_{v\in e}t_v$ on each active edge and $\rho\Delta t_v\le o_v$ at every vertex.
Apply \cref{lem:incidence} with $x=\rho$ and $u_e=w_v=0$.
Dividing \cref{eq:charged} by $N_{\mathrm{e}}>0$ gives
$N_{\mathrm{e}}/g\ge[\rho^2-(\rho+4)\lambda]/(\rho+2/\Delta)$.
The initial decomposition gives $\wt(e)/N\ge\rho N_{\mathrm{e}}/(2\Delta g)$, proving \cref{eq:dist} for logical $X$ operators.
The same proof for logical $Z$ operators uses the dual pair of local codes.
\end{proof}

\FloatBarrier
\section{Expanding Groups and Local Codes}\label[appendix]{app:groups}

\subsection{Congruence Seeds and the Nilpotence Bound}\label{sec:fast-seed}

Let $x,y$ be noncommuting indeterminates, let $\calR=\F\langle x,y\rangle$ be their free associative algebra, and let $\frakm$ be the ideal they generate.
For distinct row and column indices $i,j$, let $E_{ij}$ be the $3\times3$ matrix unit.
For $a\in\calR$, write $e_{ij}(a)=I_3+aE_{ij}$ for the corresponding elementary matrix.
Let $\EL_3(\calR)$ be the group generated by these matrices and let $\SL_3(\F)$ be the determinant-one matrix group over $\F$.
Define the finite-index subgroup $\Gamma$ by
\begin{equation}
    \Gamma=\ker\!\left(\EL_3(\calR)
                     \longrightarrow \SL_3(\F)\right)
\end{equation}
given by substituting $x=y=0$.
For distinct $i,j,k$, multiplying $e_{ij}(a)$ and $e_{ij}(b)$ adds their entries, and the commutator of $e_{ij}(a)$ and $e_{jk}(b)$ gives $e_{ik}(ab)$.
Starting with $1,x,y$ these operations generate each word and then every polynomial.
The ring $\calR$ is associative, has an identity and is generated by $x,y$ over $\F$.
The type $A_2$ case of Theorem~1.1 of Ershov, Jaikin-Zapirain and Kassabov gives property $(T)$ for the elementary group $\EL_3(\calR)$ over this ring~\cite{EJK}.
Its subgroup $\Gamma$ has finite index because the evaluation map has finite image, so $\Gamma$ inherits property $(T)$.
Fix a symmetric Schreier generating list for $\Gamma$.

For $s\ge2$ let $G_0$ be the image of $\Gamma$ modulo $\frakm^s$.
The representation of $\Gamma$ on mean-zero functions on $G_0$ has no invariant vector, since its translations act transitively.
Property $(T)$ gives a constant $\kappa>0$ such that at least one generator moves every given unit vector in this space by at least $\kappa$.
If the list has $b$ entries, half the average squared displacement is at least $\kappa^2/(2b)$.
The Dirichlet form of the generating walk is therefore bounded below independently of the truncation level~\cite{Lubotzky2012}.

For an ideal $J$, let $\Mat_3(J)$ be the space of $3\times3$ matrices with entries in $J$.
Each image lies in the $2$-group $1+\Mat_3(\frakm/\frakm^s)$.
For each $a\in\frakm/\frakm^s$ the matrix $e_{12}(a)$ comes from a lift with zero constant term and belongs to $G_0$.
The $2^s-2$ nonempty words of degree below $s$ give independent binary coefficients in $a$.
These matrices are distinct, so $\log |G_0|\ge 2^s-2$.
Let $I_0$ be the augmentation ideal of $\F[G_0]$.
The defining representation induces an algebra map into $\Mat_3(\calR/\frakm^s)$.
It takes $I_0$ into matrices over $\frakm/\frakm^s$ and therefore kills $I_0^s$.
For the dimension subgroups $D_i=\{u\in G_0:u-1\in I_0^i\}$ this implies $D_s=1$, since the representation is faithful on group elements.
For a finite $2$-group the augmentation ideal satisfies $I_0^{|G_0|}=0$ by the central involution argument in \cref{sec:aug-nil}.
Since the quotient is the field $\F$, this nilpotent ideal is the radical.
In characteristic two, Jennings' formula gives the nilpotence index by weighting each dimension $\log|D_i/D_{i+1}|$ by $i$ and adding one to the sum~\cite{Jen,Dim}.
Since $D_s=1$, this index satisfies
\begin{equation}
    1+\sum_{i\ge1} i\log|D_i/D_{i+1}|
    \ \le\ 1+(s-1)\log |G_0|
    \ =\ O\bigl(\log |G_0|\log\log |G_0|\bigr).
\end{equation}
Only indices $i<s$ contribute because $D_s=1$, and the logarithms of the successive indices sum to $\log|G_0|$.
The lower bound $2^s-2\le\log|G_0|$ gives $s=O(\log\log|G_0|)$.
If a projected pivot has identity augmentation, its difference from the identity has entries in $I_0$.
Rounding the displayed bound up to a power of two $p$ therefore makes the $p$th power of the pivot equal to the identity.

\subsection{Classical Tanner Codes and the Spectral Gap}\label{app:extension-proof}

The extension walk must control vectors that vary on the quotient as well as vectors that vary along its kernel.
The quotient gap handles the first case.
For the second we need a lower bound on the fraction of evaluations on which a nontrivial character changes sign.
That fraction is the relative weight of a word of the classical Tanner code.
At step $i$, write $C=C_i$ for the classical Tanner code on the bipartite double cover of the Cayley graph of $G_{i-1}$.
Let $E$ be the set of labelled edges.

\paragraph{Choosing the local code.}
Write $h_2(p)=-p\log p-(1-p)\log(1-p)$ for $0<p<1$.
In \cref{subsec:code-construction} take $\delta_0\in(0,1/2)$ sufficiently small that $h_2(\delta_0)<1/2$.
Fix a constant $\xi$ satisfying $h_2(\delta_0)<\xi<1/2$.
Choose a binary matrix with $\lceil\xi\Delta_0\rceil$ independent uniform rows of length $\Delta_0$.
A fixed nonzero word is orthogonal to one uniform row with probability $1/2$, independently for all sampled rows.
There are at most $2^{\Delta_0 h_2(\delta_0)}$ words of weight less than $\delta_0\Delta_0$.
Thus, the expected number of nonzero words of this weight in the kernel is at most
\begin{equation}
    2^{\Delta_0 h_2(\delta_0)-\lceil\xi\Delta_0\rceil}<1.
\end{equation}
Hence some kernel $C_0$ has relative distance at least $\delta_0$.
Its rate satisfies $r_c\ge 1-\lceil\xi\Delta_0\rceil/\Delta_0>1/2$ for sufficiently large $\Delta_0$, so counting the two sets of local constraints gives rate at least $2r_c-1>0$ for the edge code.

\paragraph{Bounding the relative distance.}
Let $c\in C$ be nonzero and set $p=\wt(c)/|E|$.
Let $S,T\subseteq G_{i-1}$ be the addresses of the left and right vertices, respectively, incident to edges in the support of $c$.
Each vertex in $S$ or $T$ has a local word of weight at least $\delta_0\Delta_0$.
On each side, the local weights sum to $\wt(c)$, so $|S|,|T|\le p|G_{i-1}|/\delta_0$.
Every edge in the support of $c$ joins $S$ to $T$, so the expander mixing lemma~\cite[Lem.~2.5]{HLW2006} gives
\begin{equation}
    p\le\frac{|S||T|}{|G_{i-1}|^2}+\lambda_0\frac{\sqrt{|S||T|}}{|G_{i-1}|}
    \le\frac{p^2}{\delta_0^2}+\lambda_0\frac{p}{\delta_0}.
\end{equation}
Dividing by $p>0$ gives $p\ge\delta_0(\delta_0-\lambda_0)$.

\MakeLinkTarget*{pf:lem:gap}
\ExtensionLemma*
\begin{proof}

Write $A=C^*$ for the kernel and $G=G_i=A\rtimes G_{i-1}$ for the extension.
The characters of $A$ are $\chi_c(\phi)=(-1)^{\phi(c)}$ for $c\in C$.
For each $c\ne0$, the mean of $\chi_c$ over the coordinate functionals satisfies
\begin{equation}
    \frac{1}{|E|}\sum_{(x,a)\in E}\chi_c(\phi_{x,a})
    =1-\frac{2\wt(c)}{|E|}\le 1-2\delta_C,
    \qquad \delta_C\le\frac{d(C)}{|E|}.
\end{equation}
Thus, each nontrivial character space has mean squared displacement at least $4\delta_C$ per unit vector.

To bound the spectral gap, take a unit vector $v$ orthogonal to the $G$-invariants in a unitary representation of $G$.
Let $\varepsilon$ be its largest displacement under the generators $(0,s_a)$ and $(\phi_{1,a},1)$.
Let $u$ be the orthogonal projection of $v$ onto the subspace fixed by $G_{i-1}$.
Each quotient generator fixes $u$, so it moves $v-u$ by exactly the displacement of $v$.
The gap $1-\lambda_0$ therefore gives $(1-\lambda_0)\|v-u\|^2\le\varepsilon^2/2$, since the right side bounds half the mean squared displacement.
Putting $c_0=[2(1-\lambda_0)]^{-1/2}$ gives $\|v-u\|\le c_0\varepsilon$.
Since $G_{i-1}$ fixes $u$, a translated evaluation moves $u$ by the same amount as the original evaluation, at most $(1+2c_0)\varepsilon$.

Set $c_A=(4\delta_C)^{-1/2}$.
Decompose $u$ into its orthogonal $A$-character components.
On every nontrivial component the mean squared displacement is at least $4\delta_C$ times its squared norm, and the trivial component contributes zero.
Summing and using the upper bound $(1+2c_0)^2\varepsilon^2$ on the same mean shows that $u$ lies within $c_A(1+2c_0)\varepsilon$ of its projection onto the $A$-invariants.
Since $A$ is normal, $G_{i-1}$ also fixes this projection.
It is therefore $G$-invariant and equals zero because $v$ was orthogonal to that subspace.
The triangle inequality for $v=(v-u)+u$ gives $\varepsilon\ge[c_0+c_A(1+2c_0)]^{-1}$.
The Dirichlet form on $v$ is half the mean squared displacement over the $2\Delta_0$ labels, hence at least $\varepsilon^2/(4\Delta_0)$.
Both $1-\lambda_0$ and $\delta_C$ are bounded below by positive constants, and the list length $2\Delta_0$ is fixed.
The Dirichlet form thus has a positive lower bound independent of $|G_{i-1}|$.
Conjugation by $G_{i-1}$ extends the displacement bound for evaluations at the identity to all coordinates of the code~\cite{ALW,MW}.
\end{proof}

\subsection{Simultaneous Rank and Product Expansion}\label{app:random-local}

\MakeLinkTarget*{pf:lem:choice}
\LocalCodesLemma*
\begin{proof}

Fix the target rate $0<R<1$ and a sufficiently large even degree $\Delta$.
Use the rate parameter $R_0=\max(R,1/4)$, the local row fraction $\eta=(1-\sqrt{R_0})/2$, and the row count $r=\lfloor\eta\Delta\rfloor$.
Sample $F,J$ independently and uniformly from $\F^{r\times\Delta}$.
Write $\sigma$ for the fixed permutation matrix pairing inverse labels.
The rows of $F$ and $F\sigma$ fail the first rank test in \cref{eq:stack} only if some row vectors $x,y$ of length $r$, at least one nonzero, satisfy $xF+yF\sigma=0$.
For each of the $2^r-1$ pairs with $x=y\ne0$, the two labels in an inverse pair impose the same constraint.
For $x\ne y$ the equations on columns $i,\bar i$ have coefficient vectors $(x,y)$ and $(y,x)$.
These vectors are distinct and nonzero, hence linearly independent over $\F$.
The $2^{2r}-2^r$ such pairs therefore impose two independent constraints per label pair.
The $\Delta/2$ label pairs use independent columns.
Summing the resulting failure probabilities gives the bound
\begin{equation}
    (2^r-1)2^{-\Delta/2}+(2^{2r}-2^r)2^{-\Delta}.
\end{equation}
The same bound holds for $J$.
Under uniform sampling, conditional on both matrices individually having full row rank, $\row F$ and $\ker J$ are independent uniform spaces of dimensions $r$ and $\Delta-r$.
Set $\varepsilon_R=\eta/2>0$.
For all sufficiently large $\Delta$, these dimensions and codimensions lie between $\varepsilon_R\Delta$ and $(1-\varepsilon_R)\Delta$.
For independent uniform subspaces of these dimensions, the random product expansion theorem gives a constant $\rho_R>0$ depending only on $\varepsilon_R$.
With probability $1-o(1)$ the sampled pair satisfies the line bound in \cref{eq:product-expansion} with this constant~\cite{kalachev2022twosided}.
Corollary~11 in the full version of Golowich and Kaufman's paper gives the same conclusion for the pair and its dual simultaneously, with a common constant independent of the degree~\cite{GK}.
Here, we condition only on full row rank of the two sampled matrices.
We must still account for possible dependencies between the rows and their paired images.

If either matrix lacks full row rank, its stack also fails.
The probability of failure of any required property is therefore at most the two stack-failure bounds plus the conditional probability of failure of expansion.
Since $r\le\Delta/4$, the two terms in each stack bound are at most $2^{-\Delta/4}$ and $2^{-\Delta/2}$, respectively.
The sum tends to zero, proving simultaneous existence for every sufficiently large paired degree.
\end{proof}

\paragraph{Distance and recovery margins.}
For the parameters chosen in \cref{sec:family}, put $a=\rho/2$ and let $\lambda$ be the common upper bound on the two walk norms used in \cref{subsec:family-parameters}.
For $x>0$, let $\gamma_x=x^2-(x+4)\lambda$.
Since $\lambda\le a^2/[2(a+4)]$, we have $\gamma_a\ge a^2/2$.
Substitution gives $\gamma_\rho-2\gamma_a=2a^2+4\lambda>0$.
Thus $\gamma_\rho>0$ makes the relative distance bound in \cref{eq:dist} positive.
The stronger inequality $\gamma_{\rho/2}>0$ also allows us to count improving moves in \cref{app:decoder}.

\FloatBarrier
\Needspace{10\baselineskip}
\section{Endpoint Separation and Logical Operators}\label[appendix]{app:end}

\subsection{Proof of the Endpoint Separation Lemma}\label{sec:endproof}

\MakeLinkTarget*{pf:lem:separate}
\SeparationLemma*
\begin{proof}
In each direction $D$, order the labels as $P_{D,0},P_{D,1},I_D$ and write $\binom{D_0}{D_1}=(V\ W)$ with $V$ invertible.
Then
\begin{equation}
    Q_D=\begin{pmatrix}V^{-1}&V^{-1}W\\0&\Id\end{pmatrix},\qquad
    (V\ W)Q_D=(\Id\ 0).
\end{equation}
By Cayley--Hamilton, $V^{-1}$ is a polynomial in $V$, so every block of $Q_D$ belongs to the same algebra.
An invertible change of basis over that algebra within either pivot set preserves separation.
Using $M$ on the second pivot set gives \cref{eq:qt-A-separated} and leaves the free coordinates unchanged.

Since the two algebras commute and are closed under transpose, for compatible factors
\begin{equation}
    (A\boxtimes B)(C\boxtimes D)=AC\boxtimes BD,\qquad
    (A\boxtimes B)^\top=A^\top\boxtimes B^\top.
\end{equation}
Applying these identities to the $h$th summand of $C_X$ in \cref{eq:spaces} gives its image under $E^{-1}$ as
\begin{equation}
    ((A_hQ_A)^\top\boxtimes I_\Delta)\ker(I_r\boxtimes B_hQ_B).
\end{equation}
Indeed the invertible change $I_r\boxtimes Q_B^{-1}$ carries the old kernel onto the new one.
The separated left pivot is invertible on its own labels, even for every fixed right label.

The left map covers every coordinate on $P_{A,h}\times G$, and the right coefficient space consists of the coordinates outside $P_{B,h}$.
Hence the summand is the full coordinate space on $P_{A,h}\times P_{B,h}^c\times G$.
Under $E^\top$, a summand of $C_Z$ similarly uses the left constraint $\ker(A_{1-h}Q_A)$ and the right generator $(B_hQ_B)^\top$.
Its coordinates are $P_{A,1-h}^c\times P_{B,h}\times G$.

An $X$ rectangle with index $h$ cannot intersect the $Z$ rectangle with the same index, since their right labels are complementary.
It also cannot intersect the $Z$ rectangle with index $1-h$, since their left labels are complementary.
Thus, the two fixed sets are disjoint.
Together with the free cell $I_A\times I_B\times G$ they partition the coordinates as in \cref{fig:rectangles}.
The two fixed sets each have $2r(\Delta-r)g$ coordinates, and the free set has $(\Delta-2r)^2g$.
The transformed $X$ and $Z$ supports thus span precisely the coordinates in $\Omega_X$ and $\Omega_Z$, respectively.
These are the two conditions for coherent encoding in \cref{eq:qt-encoding-condition}.
The count of fixed coordinates equals the count of native checks, so those checks are independent.

The only unrestricted inputs are the $(\Delta-2r)^2g$ coordinates in $I_A\times I_B\times G$.
They give exactly that many logical qubits.
\end{proof}

\subsection{Logical Operators on Rows and Columns}\label{sec:logical}

A free input wire is indexed by a physical row label, a physical column label and a group address.
Completing its unit vector along a row gives an $X$ logical, and completing along a column gives the paired $Z$ logical.
Their intersection identifies the logical input and links quantum distance to the weight of a line completion.

For direction $i\in\{A,B\}$, let $E_{i,0},E_{i,1}$ denote its two endpoint maps and let $f_i=\Delta-2r>0$ count the free labels.
Its classical line code $\calL_i=\ker E_{i,0}\cap\ker E_{i,1}$ has length $\Delta g$.
A word of $\calL_B$ on a single row is annihilated by both right endpoint maps $B_0,B_1$.
Each summand of $C_Z$ in \cref{eq:spaces} contains the transpose of one of these maps, so the row word has zero $Z$ syndrome.

Zero syndrome alone does not show that the row word represents a nonzero logical class.
Leverrier, Rozendaal and Z\'emor explain in Section~2 and Lemma~1 of their paper why a row or column logical operator of the base code can become a stabilizer after lifting~\cite{LRZ}.
Fixing one label and varying the other label and the group address gives a physical slice~\cite{Mod}.
We select just the slices whose fixed labels are free after endpoint separation.
Their intersections give an identity pairing of the two logical bases.

\Needspace{6\baselineskip}
\begin{lemma}[Logical basis on slices]\label{lem:slice}
Suppose each endpoint stack is invertible on $2r$ block columns, with unused labels $I_A,I_B$.
The copies of $\calL_B$ on rows in $I_A$ and $\calL_A$ on columns in $I_B$ span the $X$ and $Z$ logical spaces, respectively, as dual direct sums.
Hence $d_X\le d(\calL_B)$ and $d_Z\le d(\calL_A)$.
\end{lemma}

\begin{proof}
The specified minor is invertible, so each word on the free coordinates has a unique completion to a line word.
For a free left label $u\in I_A$, a free right label $v\in I_B$, and an address $x\in G$, write $a_{u,x}$ and $b_{v,x}$ for the line completions of the respective left and right free unit inputs.
Use $u'\in I_A$, $v'\in I_B$, and $x'\in G$ for a second triple.
The $X$ operator indexed by $(u,v,x)$ puts $b_{v,x}$ on row $u$.
The $Z$ operator indexed by $(u',v',x')$ puts $a_{u',x'}$ on column $v'$.
The row and column intersect only at label pair $(u,v')$.
Both labels are free, so the two completed words agree there with their prescribed unit inputs.
At a group address $y\in G$, the row word is one exactly when $v'=v$ and $y=x$, and the column word is one exactly when $u=u'$ and $y=x'$.
Write $\delta_{i,j}$ for the Kronecker delta, equal to one for matching indices and zero otherwise.
Summing the product over $y$ gives
\begin{equation}
    \sum_{y\in G}b_{v,x}(v',y)\,a_{u',x'}(u,y)=
             \delta_{u,u'}\delta_{v,v'}\delta_{x,x'} .
\end{equation}
The pairing matrix is the identity, so neither an $X$-combination nor a $Z$-combination can be a stabilizer unless all its coefficients vanish.
There are $f_Af_Bg=K$ pairs, so they span the logical spaces.
Choosing a minimum-weight nonzero word of $\calL_B$ on one selected row gives a nontrivial $X$ logical of that weight, so $d_X\le d(\calL_B)$.
A column word of $\calL_A$ gives $d_Z\le d(\calL_A)$ by the same pairing.
The systematic changes $Q_A,Q_B$ leave the free input coordinates unchanged, so their free rows are identity rows.
It follows that $Q_A^{-\top}$ and $Q_B^{-\top}$ fix the free unit vectors.
Thus, $Q_A^{-\top}$ and $Q_B^{-\top}$ fix the free unit vectors.
The corresponding $Q_A,Q_B$ complete them to line words.
These representatives are therefore the logical Paulis produced by the encoder.
\end{proof}

\subsection{Density of the Line Inverse and a Finite-Length Distance Bound}\label{sec:lineweight}

Fix a direction $i\in\{A,B\}$.
In the factorization of \cref{eq:qt-block-choice}, $C$ is the systematic change of basis, $M$ is the shifted pivot and $W_f$ is the block acting on the free labels.
For the right direction take the corresponding primed matrices.
Let $T_f=M^{-1}W_f$ be the transfer from the free labels into the pivot.
For a vector $z$ of free-label bits, the completed line word is $(C\otimes I_g)(0,T_fz,z)$.
Let $c$ be the largest column weight of $C$ and $d(\calL_i)$ the distance of that line code.
For every $z\ne0$,
\begin{equation}\label{eq:spread}
    \wt(z)+\wt(T_fz)\ge d(\calL_i)/c .
\end{equation}
To prove the weight bound in \cref{eq:spread}, observe that the completed word agrees with $z$ on the free labels and is therefore nonzero.
Its weight is at least $d(\calL_i)$, while each input bit of $(0,T_fz,z)$ can affect at most $c$ output bits of $C\otimes I_g$.
For a free unit vector $z$, the pairing in \cref{lem:slice} makes the completed word a nontrivial logical on a selected line.
Consequently $d(\calL_i)\ge d=\Omega(g)$ at fixed degree.
Each of the $(\Delta-2r)g$ columns of $T_f$ has weight at least $d(\calL_i)/c-1=\Omega(g)$.
Since one nonzero in $M^{-1}$ contributes at most $\max_j\wt((W_f)_{j,*})=O(1)$ entries to the product $M^{-1}W_f$, we obtain $\nnz(M^{-1})=\Omega(g^2)$.
The matrix has $(rg)^2$ entries, giving the matching upper bound.

The free labels also give the line code dimension $(\Delta-2r)g$ at length $\Delta g$.
Puncturing $d(\calL_i)-1$ coordinates preserves the dimension because no nonzero line word can be supported on those coordinates.
The remaining length must be at least the dimension, so $d\le d(\calL_i)\le2rg+1$.
Dividing by $N=\Delta^2g$ gives
\begin{equation}
    \frac dN\le\frac{2r}{\Delta^2}+\frac1N .
\end{equation}
This explains one finite-length cost of increasing the degree to obtain more space for the encoder.

\FloatBarrier
\section{Reversible Inversion over the Group Algebra}\label[appendix]{app:quotient-inversion}

\subsection{The Augmentation Ideal and Its Powers}\label{sec:aug-nil}

For a finite $2$-group $G$ of order $g$, write $I_G=\ker\aug$ for the augmentation ideal in $\F[G]$.
We show by induction on $g$ that $I_G^g=0$.
For the trivial group $I_G=0$.
For $g>1$, the class equation shows that the center has even order, hence contains an element $z$ of order two.
Let $\langle z\rangle$ be the subgroup it generates.
The map to $\F[G/\langle z\rangle]$ adds the two coefficients on each coset $\{x,zx\}$.
Its kernel is spanned by $x+zx$ and equals $(1+z)\F[G]$.
The image of $I_G$ is the augmentation ideal of the quotient.
Induction on its order $g/2$ gives $I_G^{g/2}\subseteq(1+z)\F[G]$.
Since $1+z$ is central and $(1+z)^2=0$, the product of two copies of that ideal is zero.
This proves $I_G^g=0$.

If the entries of a square matrix $D$ lie in $I_G$, then those of $D^j$ lie in $I_G^j$.
The geometric series for $(\Id+D)^{-1}$ terminates.
A quotient homomorphism preserves augmentation and can only identify group terms in a sparse entry.

\subsection{Reversible Circuits for Matrix Powers}\label{sec:power-adder}

The trial inverse in \cref{sec:trial} requires a power with exponent one less than a power of two.
This choice lets us generate the power in two registers without keeping the intermediate vectors.
Let $A$ be the coefficient matrix of an adder between two equal-width registers with contents $a,b$.
One round adds $Ab$ into $a$ and swaps the register roles, so it maps $(a,b)$ to $(b,a+Ab)$.
Let $D_A$ be the round matrix and set $\widehat{A}=\diag(A,A)$.
They satisfy
\begin{equation}
    D_A=\begin{pmatrix}0&\Id\\ \Id&A\end{pmatrix},\qquad
    D_A^2=\Id+\widehat{A} D_A .
\end{equation}
The two factors commute.
For every power of two $s$, $D_A^{2s}=\Id+\widehat{A}^s D_A^s$.
The lower-left block of $D_A$ is $\Id$.
The doubling identity multiplies that block by $A^s$ when the exponent goes from $s$ to $2s$.
Thus, the lower-left block of $D_A^s$ is $A^{s-1}$.
Let $x$ be the input vector to the power adder.
To add $A^{s-1}x$ into a target, load $x$ into the first clean register, run $s$ rounds, add the second register to the target, then reverse and undo the load.
The work of the underlying adder can be reused in every round.

The swap of the two register roles is a change in the wire list.
Reversal restores the original assignment of roles and all work bits.

\subsection{Exact Corrections at Low and High Degrees}\label{sec:fast-inverse-adder}

Write $G=A\rtimes H$, where $A$ is the elementary abelian kernel of binary dimension $m$, $h=|H|$ is the quotient order, and $g=|G|=h2^m$.
Let $U$ be the normalized pivot, which is the identity modulo the augmentation ideal of $\F[G]$.
Write $A_{\mathrm{alg}}=\F[A]$ for the group algebra of $A$ and $I$ for its augmentation ideal.
For a basis $e_1,\ldots,e_m$ of $A$, let $[e_i]$ be the associated group element in the algebra and set $y_i=1+[e_i]$.
Write $[m]=\{1,\ldots,m\}$ and, for $S\subseteq[m]$, put $y_S=\prod_{i\in S}y_i$.
The $y_S$ form a basis of $A_{\mathrm{alg}}$, with $y_i^2=0$.
For a nonnegative integer $t$, the ideal power $I^t$ is spanned by the $y_S$ with $|S|\ge t$.
The representatives $(0,x)$ for $x\in H$ identify $\F[G]^r$ with a free right $A_{\mathrm{alg}}$-module of rank $rh$.
In each of the $r$ copies, the coefficient of $[\psi]$ in component $x$ is the raw entry at $(x\psi,x)$.
Left multiplication commutes with right scalar multiplication, so the pivot is a matrix over $A_{\mathrm{alg}}$.
Normality of $A$ makes reduction of this matrix modulo $I$ the regular action on $H=G/A$.
Let $\overline{U}$ be the pivot reduced modulo $I$.
In the trial of \cref{eq:lifted-trial}, the matrix $B$ lifts $\overline{U}^{-1}$ by treating each binary entry as a scalar in $\F[A]$.
The matrix $\Id+UB$ has entries in $I$.
For a dyadic round count $z$, its $z$-th power raises the augmentation degree by $z$.

To add the $UB$ image of a vector, compute $B$ into a clean temporary register, add its sparse $U$ image, then reverse $B$.
The quotient adders for distinct values of $\psi$ run in parallel.
Applying the doubling identity of \cref{sec:power-adder} to $D_{UB}$ gives $(UB)^{z-1}$ as the lower-left block of $D_{UB}^z$.
After $z$ rounds apply $B$ to the second register, add the result to the target and reverse the computation.
Let $f(h)$ bound the quotient inverse's gate count per address up to a constant.
The trial adder for $P_z=B(UB)^{z-1}$ then uses $O(gz(1+f(h)))$ gates, $O(z\log h)$ depth and $O(g)$ work reused across the rounds.

At the first extension, choose a power of two $p$ at least the seed augmentation-ideal nilpotence index.
Because $\overline{U}$ has identity augmentation, $\overline{U}^p=\Id$, and therefore $\Id+U^p$ has entries in $I$.
Take $P_z=U^{pz-1}$, with residual $(\Id+U^p)^z$.
The power adder with $A=U$ uses $O(gpz)$ gates, $O(pz)$ depth and $O(g)$ work.

\paragraph{The low quotient.}
Let $x$ be the line input to the inverse adder.
Set the degree cutoffs $a=\lceil(m-z)/2\rceil$ and $a'=a+z$.
Write $\calL=\{S\subseteq[m]:|S|<a\}$ and $\calH=\{S\subseteq[m]:|S|\ge a'\}$ for the low and high coefficient sets.
For $\psi=\sum_{i\in T}e_i$, the raw address $T\subseteq[m]$ represents $[\psi]=\prod_{i\in T}(1+y_i)$.
Thus, the input coefficient at $y_S$ is the parity of the raw entries on $T\supseteq S$.
Extract these coefficients on $\calL$, and apply the fixed matrix $U^{-1}$ modulo $I^a$.
The upper subset transform restricted to $\calL\times\calL$ is its own inverse in characteristic two.
All subset intervals between two selected sets stay in this downset.
Use this restricted transform to obtain a raw representative $u_{\mathrm{lo}}$ supported on addresses in $\calL$.
The residual $w=x+Uu_{\mathrm{lo}}$ then has all its components in $I^a$.

\paragraph{The high ideal.}
For a vector lying in $I^{a'}$, its raw samples at addresses in $\calH$ determine its coefficients on $\calH$, again by the upper subset transform there.
All subsets between two comparable sets of $\calH$ remain in $\calH$, so the restricted transform squares to the identity in characteristic two by counting intermediate subsets.
Apply it to the raw samples of $e=w+UP_z w$ on $\calH$, multiply by $U^{-1}$ on the high ideal, and expand to raw addresses.
This computes the correction $U^{-1}e$ that removes the high-degree residual in \cref{eq:boundary-correction}.
The low readout is the transpose of degree-$(a-1)$ Boolean polynomial evaluation, and expanding high coefficients is Boolean polynomial evaluation of degree at most $m-a'$ after complementing address labels.

\paragraph{Cost of the restricted solves.}
For each $T\subseteq[m]$, let $a_T$ be the $rh\times rh$ coefficient matrix of $U^{-1}$ at $y_T$ and let $v_T$ be the corresponding input vector.
The product coefficient at $y_S$ is $\sum_{T\subseteq S}a_{S\setminus T}v_T$.
The ranked subset convolution of Bj\"orklund et al.\ evaluates these sums by grouping coefficients according to the cardinality of their index sets~\cite{BHKK}.
This lets us combine contributions through subset transforms without enumerating all pairs of subsets.
At each $S$, a lower subset transform sums the coefficients of each rank over subsets of $S$.
Multiplying the resulting rank polynomials gives contributions from pairs $A,B\subseteq S$ grouped by $|A|+|B|$.
For any fixed pair the inverse transform sums over all intermediate sets between $A\cup B$ and $S$.
There are $2^{|S\setminus(A\cup B)|}$ such sets, so in characteristic two only $A\cup B=S$ survives.
Selecting rank $|S|$ now forces $A\cap B=\varnothing$, which yields exactly the desired coefficient.
All intermediate sets lie in the downset, so the calculation never needs the omitted high indices.
The multiplier coefficients are fixed for the given pivot.
They can be obtained in classical preprocessing from the finite group-algebra inverse.
The quantum circuit uses only the restricted multiplications on the variable input.

Complementation maps $\calH$ onto the downset of subsets of $[m]$ of size at most $m-a'=\lfloor(m-z)/2\rfloor$.
This cap is $a$ when $m-z$ is even and $a-1$ when it is odd.
On this downset, form the low product with each multiplier matrix $a_T$ replaced by $a_T^\top$.
For $T\subseteq S$ in $\calH$, we have $S^c\subseteq T^c$ and $T^c\setminus S^c=S\setminus T$.
The block from $S^c$ to $T^c$ in the low product is therefore $a_{S\setminus T}^\top$.
Transposing the low product and complementing both subset indices gives the high product.
To implement this transpose on clean work, embed the new input on the original output wires of a zeroed bank, run the transposed CNOT list, add the original input coordinates to the target and undo the bank.
This is the same clean transpose operation analyzed in \cref{sec:ebatch}.

The two restricted coefficient sets have total size $M_{\mathrm{tail}}=|\calL|+|\calH|$.
Their convolutions and coordinate changes use $O((rh)^2 m^2 M_{\mathrm{tail}})$ gates and work.
Subset transforms take $m$ disjoint-pair layers per rank run in parallel.
The fixed linear combinations at a site take $O(\log(rhm))$ layers with balanced copy and parity trees.
For a uniformly chosen subset of $[m]$, its size is the sum of $m$ independent fair bits.
Each tail is separated from the mean by at least $z/2$.
The exponential moment bound for these bits, derived in \cref{sec:evol}, gives $M_{\mathrm{tail}}\le 2^{m+1}\exp(-z^2/(2m))$.
Set $L=\lceil\log(m+2)\rceil$ and take the least power of two $z\ge512\sqrt m\,L$.
We may start the family sufficiently late that $z<m$ at every extension.
Then, $M_{\mathrm{tail}}\poly(m)=O(2^m)$ for every fixed polynomial.
For the low readout and high expansion the respective degree gaps are $m/2-a+1$ and $a'-m/2$.
Both are at least $z/2$ and at most $z/2+1$.
In both cases $D\ge z/2\ge256\sqrt m\,L$, so the evaluation bound in \cref{lem:boundary-evaluation} applies.
Substituting $q=2^m$ and $1/D\le2/z$ into its gate count gives $O(2^m(m/z)L^2)$ gates per component.
Running all $rh$ components in parallel uses $O(g\sqrt m\, L)=O(gz)$ gates, $O(m)$ depth and $O(g)$ clean work at fixed $r$.
Each step is a linear addition into separate registers.
We implement the three terms of \cref{eq:boundary-correction} by adding $u_{\mathrm{lo}}$, $v=P_z w$ and $u_{\mathrm{hi}}=U^{-1}e$ to the target.
Reversing the computation clears the work registers.

Since $h=\Theta(m)$, both $z\log h$ and $pz$ are $O(m)$ in their respective constructions.
Including the tail corrections, a quotient lift therefore uses $O(gz(1+f(h)))$ gates and the first extension uses $O(gpz)$ gates, both with $O(m)$ depth and $O(g)$ clean work.

\subsection{Gate Bounds Across the Tower}\label{sec:tower-gate-count}

For the seed group of order $h=|G_0|$, the dimension subgroup calculation in \cref{sec:fast-seed} bounds the nilpotence index of the augmentation ideal by $O(\log h\log\log h)$.
Round this bound up to a power of two $p$.
Since every entry of $U-\Id$ belongs to the ideal, $(U-\Id)^p=0$ and hence $U^p=\Id$.
The two-register recurrence of \cref{sec:power-adder} places $U^{p-1}x$ in the second register after $p$ sparse rounds.
Each round costs $O(h)$ gates in constant depth.
Adding that register to the target and reversing the computation yields an inverse adder of size $O(hp)$ and depth $O(p)$.
The first extension uses this period to raise the residual degree, while subsequent extensions use the quotient adders.

For a sufficiently large length $x$, define the iterated logarithms $L_1(x)=\log x$ and $L_{i+1}(x)=\log L_i(x)$.
At fixed tower height $\ell$, write $B_\ell(x)$ for the gate-count bound function
\begin{equation}\label{eq:fast-size}
    B_\ell(x)=x\sqrt{L_1(x)}\left(\prod_{i=2}^{\ell}L_i(x)^{3/2}\right)L_{\ell+1}(x)^2 L_{\ell+2}(x).
\end{equation}
The product is empty for $\ell=1$.

At extension $i$, write $m_i=\dim C_i$ for the kernel dimension and $z_i=\Theta(\sqrt{m_i}\log(m_i+2))$ for the trial width.
The identity $|G_i|=2^{m_i}|G_{i-1}|$ with $m_i=\Theta(|G_{i-1}|)$ gives $m_\ell=\Theta(\log N)$ and $m_i=\Theta(\log m_{i+1})$ for $i<\ell$.
For the first extension, choose a dyadic seed period $p=O(\log m_1\log\log m_1)$ from the seed nilpotence bound.
The gate count per address is $O(pz_1)$, bounded by a constant times $\sqrt{L_\ell(N)}L_{\ell+1}(N)^2L_{\ell+2}(N)$.
At each later extension the $z_i$ power rounds multiply the gate count per address by $O(\sqrt{m_i}\log(m_i+2))$.
The corresponding product of factors is $\prod_{i=1}^{\ell-1}\bigl(\sqrt{L_i(N)}\,L_{i+1}(N)\bigr)$.
Multiplying these factors, using a fixed number of line inverses per block, and adding $O(N)$ gates for sparse maps gives $O_{R,\ell}(B_\ell(N))$.

Here, $N=\Delta^2|G_\ell|$.
Processing $2\Delta$ lines in sequence multiplies the cost by a constant, and each borrowed-register addition uses four traversals of the clean adder.
The same count applies to the fixed number of inverse layers that select the check signs in \cref{sec:thermal}.
At fixed height, each factor following $\sqrt{L_1(N)}$ in \cref{eq:fast-size} has logarithm $O(\log\log\log N)=o(\log\log N)$.
Their product is therefore $(\log N)^{o(1)}$.

In particular, for each fixed $\ell$,
\begin{equation}
    B_\ell(N)=N(\log N)^{1/2+o(1)}=o(N\log N).
\end{equation}

\FloatBarrier
\Needspace{10\baselineskip}
\section{Deterministic Polynomial Evaluation}\label[appendix]{sec:boundary-evaluation}

\MakeLinkTarget*{pf:lem:boundary-evaluation}
\EvaluationLemma*
\begin{proof}
We count table entries throughout the proof.
A matrix of polynomial dimension can be applied separately to a short list of coefficients, but doing so at every point of a full evaluation table could exceed the gate budget.
We therefore separate the work on coefficient lists from the work on full tables.
Direct evaluation covers the finitely many small values of $m$, so we may take $m$ sufficiently large.

\subsection{Interpolation on Groups of Rows}\label{sec:groups}

Set $\delta=D/(16m)$ and $w=10L$.
We first describe the split and then bound the total length of the tables at each level of the recursion.
We call this total the volume at that level.
In a task on $d$ remaining variables with degree cap $k$, separate the first $w$ variables.
A monomial of weight $i$ in these variables has a coefficient polynomial in the remaining $u=d-w$ variables, with degree cap $r'=k-i$.
There are $v=\binom wi$ such rows.
Drop negative caps, interpreting their tables as zero.
An omitted row occupies a zero slot in the parent buffer when recombining.
Send groups with $v<m^3$ to direct evaluation.
For other groups we will have $u\ge m/2$ and $u/2-r'\ge D/2$.

\paragraph{A binary map with the required ranks.}
Assign the rows cyclically to the $u$ variables.
Write $H_S$ for the union of groups assigned to variables in $S\subseteq [u]$, $|S|\le r'$.
Set
\begin{equation}
    s=\lceil\log u\rceil,\quad Q=2^s,\quad
    b_0=\left\lceil\frac{\lceil v/u\rceil}{s}\right\rceil
       =\left\lceil\frac{v}{us}\right\rceil,\quad t=r'sb_0 .
\end{equation}
For large $m$ we have $u\ge2$.
Give each variable a distinct point of $\FF_Q$ in binary order.
Pad its rows to $b_0$ symbols of $s$ bits.
In each symbol position evaluate a separate polynomial of degree $<r'$ at the $u$ points, keeping only the unpadded row bits.
This defines $C:\F^t\to\F^v$.
For $r'=0$ take the zero map with no inputs.

Fix a suffix monomial with support $S$ and $|S|\le r'$.
The rows in $H_S$ belong to at most $|S|\le r'$ evaluation points, regardless of how many rows each point contains.
Given the desired bits on these rows, pad each incomplete symbol by zeros.
For each symbol position interpolate on those $|S|$ distinct points with a polynomial of degree below $|S|$.
When $S$ is empty take the zero polynomial.
The resulting coefficient vectors are preimages of the prescribed row bits, so the restriction of $C$ to $H_S$ has full row rank.
Only these unions of groups enter the construction.

For the input coefficients $f_S$, choose a linear preimage $c_S$ of their restriction to $H_S$.
For example, Gaussian elimination in a fixed pivot order with all free variables zero makes this choice deterministic.
Then, $e_S=f_S+Cc_S$ vanishes on $H_S$.
For $|S|>r'$, the degree cap gives $f_S=0$, so we set $c_S=e_S=0$ without interpolation.
If a row is assigned to variable $j$, every monomial involving that variable has $j\in S$ and hence has zero residual coefficient in the row.
The entire residual polynomial in this row is therefore independent of variable $j$.

To see why this split suffices, let $Y$ be the remaining Boolean variables and $f(Y)=\sum_S f_SY_S$ the vector of row polynomials, with $Y_S=\prod_{j\in S}Y_j$.
Define $c(Y)$ and $e(Y)$ from the corresponding coefficient vectors.
For every assignment $y$ we have
\begin{equation}
    f(y)=C c(y)+e(y).
\end{equation}
The $j$th component of $e$ can be evaluated with its assigned variable deleted, since all coefficients involving that variable vanish.
Recurse on both lists with the same cap $r'$.
The children comprise $t$ tables on $u$ variables and $v$ tables on $u-1$ variables.
Since $r'/u\le1/2-D/(2u)\le1/2-8\delta$,
\begin{equation}
    t\le (r'/u)v+r's\le(1/2-2\delta)v .
\end{equation}
Indeed $r's/v\le L/m^2\le6\delta$ for large $m$.
Thus, the combined child length is at most $(1-2\delta)v2^u$.
The padded field array used during a combine is only temporary.
Its bit length $b_0Qs\le 2v+2us=O(v)$ is never charged as a recursive child.

\subsection{A Reversible Additive FFT}\label{sec:efft}

For each suffix address the shared part of the split requires evaluating all the interpolating polynomials on the same field.
In the basis of Lin, Chung and Han the degree of the $k$th polynomial is $k$, and each recursive split uses a factor that is constant on each child coset~\cite{LinChungHan2014}.
The degree ordering preserves the interpolation condition because the first $r'$ basis elements span all polynomials of degree below $r'$.
Constancy on each coset lets us obtain the coefficients for the two smaller evaluations by a reversible linear transformation.

Construct $\FF_Q$ by testing monic binary polynomials of degree $s$ in order for divisibility by all monic polynomials of degrees $1$ through $\lfloor s/2\rfloor$.
A reducible polynomial of degree $s$ has a factor of degree at most $s/2$, so the first candidate that passes is irreducible.
There are $2^s<2u$ candidates and fewer than $2^{1+s/2}$ divisors to test for each.
Binary polynomial division takes $\poly(s)$ bit operations, and existence of a degree-$s$ irreducible guarantees termination in $\poly(u)$ bit operations.
Use a polynomial basis $\beta_0,\ldots,\beta_{s-1}$.
For $V_j=\langle\beta_0,\ldots,\beta_{j-1}\rangle$ define
\begin{equation}
    p_j(X)=\prod_{a\in V_j}(X-a),\quad
    B_j(X)=p_j(X)/p_j(\beta_j),\qquad
    X_k(X)=\prod_{j:k_j=1}B_j(X)
\end{equation}
where $k_j$ are the bits of $0\le k<Q$.
The denominator is nonzero because $\beta_j\notin V_j$.
The decomposition $V_{j+1}=V_j\cup(\beta_j+V_j)$ gives $p_{j+1}(X)=p_j(X)p_j(X+\beta_j)$.
Starting with $p_0=X$, additivity of $p_j$ rewrites this product as $p_j(X)^2+p_j(\beta_j)p_j(X)$.
Both summands are additive in characteristic two, proving the induction.
Moreover, $\deg B_j=2^j$, so $\deg X_k=k$.
Distinct degrees give linear independence, and counting dimensions shows that the first $r'$ basis elements span the required space.
We use this basis when forming $C$ and solving for its coefficients.

At a node on $a+V_{j+1}$, write the polynomial as $F_0+B_j F_1$ with both parts of degree $<2^j$.
On the two child cosets $B_j$ takes the constants $c=B_j(a)$ and $c+1$.
Hence each coefficient pair $(A,B)$ in the two halves is updated in place by
\begin{equation}
A\gets A+cB,\qquad B\gets B+A.
\end{equation}
The second update uses the new value of $A$, so the output pair is $(A_{\mathrm{old}}+cB_{\mathrm{old}},A_{\mathrm{old}}+(c+1)B_{\mathrm{old}})$.
Descending to dimension zero evaluates at all $Q$ points.
Multiplication by a fixed $c$ is a binary $s$-by-$s$ matrix.
For each cyclic offset modulo $s$, apply the CNOTs at its nonzero entries on that diagonal in one layer.
The two registers are disjoint, so this uses at most $s$ layers plus one for the second update, without ancillas.
All pairs at a level run concurrently.
There are $s$ levels, each using $O(s)$ gates per array bit and depth at most $s+1$.
In particular the depth of the transform is $O(s^2)$ even when fewer than $Q$ evaluation points are needed.
Computing the constants classically by the displayed products uses $\poly(u)$ bit operations.

For each suffix address, copy the $t$ shared values into zero-padded arrays, transform, add the selected output bits to the parent buffer, then reverse the transform and the copy.
Add both copies of each residual at its two omitted-bit values in two layers.
This recovers the row tables by linearity.
Finally use the ordinary $w$-variable subset transform in place to evaluate the peeled variables.
For a parent of volume $V=2^d$, summing over groups uses $\sum_i v2^u=V$.
Running the groups in parallel costs $O(VL^2)$ gates, $O(L^2)$ depth and $O(V)$ temporary bits.
The wire indices specify the address order.
No dense $C$ is applied directly to an entire truth table.

\subsection{Recursion Volume and the Cost of Coefficient Maps}\label{sec:evol}

Before the first split, fix $w_0=3L$ variables in all possible ways, keeping the degree cap $\nu$.
The $2^{w_0}$ resulting tasks have total volume $q$.
Use at most
\begin{equation}
    J=\lceil 4L/\delta\rceil,\qquad B=\lceil1/\delta\rceil
\end{equation}
splits per path and levels per batch interval, respectively.
Call the sliced tasks level zero.
One split sends a task to the next level.
At level $J$ evaluate directly.
For sufficiently large $m$,
\begin{equation}
    w_0+J(w+1)\le 3L+(64mL/D+1)(10L+1)\le D .
\end{equation}
For the last inequality use $D^2\ge128^2mL^2$ and $L=o(D)$.
No path loses more than $D$ variables, even counting all residual omissions.
Caps never increase.
Thus, all tasks, including prospective children and direct leaves, have at least $m/2$ variables and gap at least $D/2$.
This proves the claims needed in the split.

\paragraph{Direct leaves.}
The continuing children of every node have total volume at most $1-2\delta$ times the parent volume.
Induction therefore bounds the continuing volume at level $j$ by $q(1-2\delta)^j$.
At most $w+1$ degree classes at a split each send fewer than $m^3$ rows to direct evaluation.
Their fraction of the parent table is at most $(w+1)m^3/2^w$ because a row has length $2^{d-w}$.
Adding this fraction over the first $J$ levels and sending all remaining tasks to direct evaluation gives the upper bound
\begin{equation}
    q\left[J(w+1)m^3/2^w+e^{-2\delta J}\right]=O(q/m^5).
\end{equation}
Indeed, $2^w\ge m^{10}$, $J=O(\sqrt m)$ and $\delta J\ge4L$.
A direct table of length $V$ uses at most $m$ stages of $O(V)$ CNOTs for the ordinary subset transform after copying its coefficients into zero-padded positions.
All direct tables run in parallel and stay available until the final reversal.
The bound on their total volume gives $O(q)$ gates and work and $O(m)$ depth.

\paragraph{Coefficient computations.}
For a task of dimension $d$ and cap $k$, the fraction of coefficient positions used is bounded by
\begin{equation}
    2^{-d}\sum_{i\le k}\binom di\le \exp(-2(d/2-k)^2/d)
    \le \exp(-D^2/(2m)).
\end{equation}
For the first inequality, if $Y$ counts heads in $d$ fair tosses, then $\EE e^{t(d/2-Y)}=\cosh(t/2)^d\le e^{dt^2/8}$.
Apply Markov's inequality at $t=4(d/2-k)/d$.
It applies also before splitting the initial $w_0$ variables.
Every suffix map $(f_S\mapsto(c_S,e_S))$ has polynomial dimensions in $m$, since $v\le 2^{10L}$, and acts on its own input bits.
Omit the identically zero residual positions when allocating child inputs.
The initial substitutions similarly act separately on a fixed suffix with polynomially many input and output bits.
An absent coefficient is treated as a constant zero, requiring no source wire.
For any such map, fan out inputs into zero registers by binary CNOT trees, compute each parity by a separate tree, add the results to fresh targets and reverse the trees.
This is exact on superpositions.
It uses polynomially many gates and bits per input and $O(L)$ depth.
For empty input lists allocate no coefficient work.
Each parent monomial belongs to a unique pair of peeled and suffix monomials, so different suffix maps have disjoint input wires.
Keeping all coefficient outputs, the gate and space cost is bounded by
\begin{equation}
    O\left((q/\delta)\,\poly(m)\exp[-D^2/(2m)]\right)=O(q),
\end{equation}
because the sum of all task volumes, including leaves, is $O(q/\delta)$ and $D^2/m=\Omega(L^2)$.
Depth is $O((J+1)L)=O(m)$.
Dense binary maps are therefore inexpensive at this stage only.

\subsection{Batching, Uncomputation, and Transposition}\label{sec:ebatch}

Reserve tables at every depth $iB$ and for the direct leaves.
For interval $i$ the root volume $V_i$ is at most $qe^{-2i}$, so all reservations together take $O(q)$ bits.
Work from the deepest interval up.
Each root has size at most $q2^{-w_0}<\delta q/2$, since a single child table never exceeds its parent.
Greedily partition interval roots into batches of volume at most $\delta q$, using $O(1+V_i/(\delta q))$ batches.
Within a batch, keep all internal tables, computing bottom-up from already reserved inputs.
At each level the total width is at most $\delta q$.
An early direct leaf is simply read from its reserved storage.
The internal tables take $O(B\delta q)=O(q)$ bits and concurrent field scratch takes $O(\delta q)$.
Copy the roots to their reserved outputs and undo the batch, preserving the input boundary and direct tables.
No recursive child is recomputed inside an ancestor's combine.

Every batch has at most $B$ sequential combine levels.
The total depth for all batches is
\begin{equation}
    O\left(BL^2\sum_{0\le i<J/B}\left(1+\frac{V_i}{\delta q}\right)\right)
    =O\left((J+B)L^2+\delta^{-2}L^2\right)=O(m).
\end{equation}
Indeed $\delta^{-1}=O(\sqrt m/L)$ and $J=O(\sqrt m)$.
A node is internal to exactly one batch or is its root.
Its combine runs once forward and once in reverse within that batch and at most twice more during final cleanup.
The total cost is $O(qL^2/\delta)$ gates.
Add the root values to the target, ordered by the initial assignments, then reverse the entire schedule.
This restores all work to zero, without nesting the reversals across intervals.

\paragraph{Transpose without leakage.}
Simply transposing a clean adder on all wires could write into the work register.
Instead regard the forward computation on inputs and scratch as an invertible map $F$, and let $P$ select its result wires.
Thus, $T=PF\iota$, where $\iota$ embeds $x$ with zeros.
In a fresh temporary bank initialized to zero, load $P^\top y$, apply $F^\top$ by the reversed, control-swapped layers, add the $\iota$ coordinates to the target, then undo $F^\top$ and the load.
The bank has $O(q)$ bits.
This implements $T^\top$ with the same bounds.

\Cref{tab:evaluation} separates the costs charged to coefficients from those charged to complete tables.
The only term larger than $O(q)$ in the gate column is the batched interpolation, whose cost is $O(qL^2/\delta)=O(q(m/D)L^2)$.
The work column counts simultaneously occupied temporary bits.
The same order of storage suffices for the transposed map because it needs just one additional linear-size register.
\begin{table}[!htb]\centering\small
\caption{Resources for an evaluation adder, including uncomputation.
The input and target registers are excluded from the work column.}
\label{tab:evaluation}\par\smallskip
\begin{tabular*}{.98\linewidth}{@{\extracolsep{\fill}}llll@{}}
\toprule
Part of the evaluation & CNOT gates & Depth & Clean work\\
\midrule
Coefficient maps & $O(q)$ & $O((J+1)L)$ & $O(q)$\\
Direct tables & $O(q)$ & $O(m)$ & $O(q)$\\
Batched interpolation & $O(qL^2/\delta)$ & $O((J+B+\delta^{-2})L^2)$ & $O(q)$\\
Readout & $O(q)$ & $O(1)$ & $O(q)$\\
\bottomrule
\end{tabular*}
\end{table}

For each degree class that uses interpolation, the circuit generator scans the suffix masks once.
Only for $|S|\le r'$ does it restrict $C$ to $H_S$ and solve a binary system of dimension $m^{O(1)}$.
The FFT pairs and subset-transform pairs are indexed by their bit positions.
A node of volume $V$ therefore costs $V m^{O(1)}$ bit operations to describe, apart from its children.
The total volume is at most a constant times $\sum_{j\ge0}q(1-2\delta)^j= q/(2\delta)$.
Since $\delta^{-1}=O(m)$, this gives $q\,\poly(m)$ bit operations, including the reversed list and its transpose.
All thresholds can be compared with integers by clearing denominators and squaring nonnegative quantities.
The assignment of physical wire indices and layers is detailed in \cref{sec:list}.
\end{proof}

\FloatBarrier
\Needspace{10\baselineskip}
\section{Workspace and Deterministic Circuit Generation}\label[appendix]{app:listing}

\subsection{Workspace Bounds Independent of the Final Degree}\label{sec:widthproof}

\MakeLinkTarget*{pf:lem:width}
\WorkspaceLemma*
\begin{proof}
Take $g_i=hq$, $h=|G_{i-1}|$, $q=2^m$ and $p_i=r g_i$.
We account for the workspace of one call, with its input and additive target excluded.

\emph{Sparse operations.} Each addition from a separate bank to another is a sequence of matchings of CNOTs, one matching for each matrix entry and translation term.
There is no fanout workspace.
Increasing the number of terms increases the constant depth at fixed degree.
A permutation of the indexing of a bank can be absorbed into its wire list.

\emph{Full transforms and restricted solves.} The two evaluations, including the transpose in \cref{sec:ebatch}, have an absolute constant $C_E$ times $q$ workspace per component.
Their only parameters are $m$ and the prescribed degree cutoffs.
Thus, their parallel workspace is at most $2C_Erhq$.
Each restricted transform, ranked convolution, copy tree and parity sum uses at most polynomial work per selected tail index.
There are $q\exp(-\Omega(z^2/m))$ such indices and $z^2/m=\Omega(\log^2 m)$.
The total size is therefore bounded by
\begin{equation}
    \poly(r,h,m)\,q\exp(-\Omega(\log^2 m))=o(p_i).
\end{equation}
Here, $h=\Theta(m)$, and $r$ is fixed before taking the limit.
All their intermediate values can therefore fit in another $p_i$ wires for large enough truncation levels.
This absorption is valid for every fixed $r$ with the \emph{same} coefficient one.
The fixed multiplier arrays are part of the classical description.

\emph{Long vectors and recursive calls.} Keep the low representative, its residual, the trial answer, the second residual and the final correction, each of length $p_i$.
Powering needs two banks of that length and a temporary bank for the lifted quotient output.
In each round, the lifted quotient output is added through the sparse pivot and then erased by running its adder backwards.
Thus, one temporary bank suffices for this output across all rounds of the recurrence in \cref{sec:power-adder}.
The first extension uses only sparse power rounds.
At a later extension the lifted quotient adder consists of $q$ disjoint copies on the quotient, so their extra workspace is at most $qc_{i-1}rh=c_{i-1}p_i$.
Successive rounds, the final quotient addition and their reversals all use the same temporary wires.
For the transposed evaluation and the high-degree product, we use the procedure of \cref{sec:ebatch}.
We place the input on the output wires of a fresh bank and undo the transposed CNOT list after readout to clear the bank.
Its size is a constant multiple of the forward width.
We transpose the complete line shear only after the borrowed wires have been restored.

All additional full-vector storage above is a fixed number of banks, independent of $r,\Delta$.
Thus, one can take $c_0=0$ for the absence of a seed call and $c_i=c_{i-1}+C$ for an absolute constant $C$ large enough to cover the banks, transforms and tails.
The finite list of size thresholds can be met simultaneously.
Serializing the sparse additions by term preserves the asymptotic bounds for fixed local data.
\end{proof}

\subsection{Linear Computation with Borrowed Qubits}\label{sec:dirtyproof}

\MakeLinkTarget*{pf:lem:dirty}
\BorrowingLemma*
\begin{proof}
Use the entire borrowed bank as the domain of the invertible binary matrix $A$.
Let $J$ inject into its input register and $P$ read its target register.
Correctness on zero work and a zero target implies $PAJ=T$.
For initial borrowed bits $w$ perform
\begin{equation}
    w\gets w+JVx,\quad w\gets Aw,\quad y\gets y+Pw,\quad
    w\gets A^{-1}w,\quad w\gets w+JVx .
\end{equation}
The bank is restored.
Repeat the middle three operations without either load.
The two additions to $y$ sum to
\begin{equation}
    PA(w+JVx)+PAw=PAJVx=TVx .
\end{equation}
No property of the output of $A$ on dirty work was assumed beyond linearity.
The whole circuit is a basis permutation with no phases, hence it acts as the identity on the borrowed bank even on entangled inputs.
This conversion is made once at the outermost level.
\end{proof}

\subsection{A Period Bound and the Computation of Inverse Coefficients}\label{sec:period}

The classical algorithm in \cref{sec:generate} needs the columns of the inverse at the group identity.
A short period lets us compute these columns by iterating a sparse matrix.
\begin{lemma}[Period from a subgroup index]\label{lem:index-period}
If a finite $2$-group $G$ has an elementary abelian subgroup of index $h$ and $U\in\Mat_r(\F[G])$ satisfies $\aug U=I_r$, then
\begin{equation}
    (U-\Id)^{2rh}=0,\qquad U^T=\Id\quad\text{for every power of two }T\ge2rh.
\end{equation}
\end{lemma}

\begin{proof}
Put $K=U-\Id$ and $g=|G|$.
The entries of $K$ belong to the augmentation ideal $I_G$ because $\aug U=I_r$.
The central involution argument in \cref{sec:aug-nil} gives $I_G^g=0$, hence $K^g=0$.
This proves nilpotence, but the exponent $g$ is too large for a near-linear construction of the inverse columns.
We now replace it by a bound in terms of the index $h$.

Choose representatives $x_1,\ldots,x_h$ of the cosets $x_jE$ and put $B=\F[E]$.
Every group element has a unique expression $x_je$ with $e\in E$, so $\F[G]$ is free of rank $h$ as a right $B$-module.
Left multiplication by $K$ commutes with right scalar multiplication on $\F[G]^r$.
Its matrix $L$ in the resulting basis has size $rh$ over the commutative ring $B$.
This representation is faithful because applying a matrix to the $r$ standard input vectors recovers its columns.

The identity $K^g=0$ gives $L^g=0$.
Applying augmentation to each entry therefore yields a nilpotent $rh\times rh$ matrix over $\F$, whose characteristic polynomial is $x^{rh}$.
Since augmentation commutes with sums and products, it also commutes with taking the determinant of $xI-L$.
It follows that the characteristic polynomial over $B$ has the form
\begin{equation}
    x^{rh}+\sum_{j=0}^{rh-1} c_j x^j,\qquad \aug(c_j)=0.
\end{equation}
For $c=\sum_{e\in E}a_e e\in B$, commutativity and characteristic two give $c^2=\sum_e a_e^2e^2$.
Each $e$ squares to the identity, so $c^2=\aug(c)\,1_B$.
In particular every $c_j$ has square zero.
The Cayley--Hamilton identity expresses $L^{rh}$ as a sum of the commuting matrices $c_jL^j$.
Squaring kills both the cross terms and every coefficient, giving
\begin{equation}
    L^{2rh}=\left(\sum_{j=0}^{rh-1}c_j L^j\right)^2=0.
\end{equation}
Faithfulness gives $K^{2rh}=0$.
For every power of two $T\ge2rh$, repeated squaring now gives $U^T=(\Id+K)^T=\Id+K^T=\Id$.
\end{proof}

For the last extension set $E=C_\ell^*$ and let $d_0$ be the smallest power of two at least $2rh$.
Then, $d_0<4rh$, and the period identity gives $U^{-1}=U^{d_0-1}$.
Since $h=\Theta(\log g)$, computing one column takes $O(\log g)$ sparse matrix applications at fixed $r$.

To identify which columns suffice, let $e_{j,x}$ denote the unit vector in component $j$ at address $x$.
For a left pivot, right translation by $x$ commutes with every entry of $U$ and hence with $U^{-1}$.
It takes $e_{j,1_G}$ to $e_{j,x}$.
Consequently, the $r$ vectors $U^{-1}e_{j,1_G}$ determine every column.
For the module over $\F[E]$ we only need $x$ to run over the $h$ representatives $(0,u)$ with $u\in G_{\ell-1}$.
For each output type and each $y\in G_{\ell-1}$, we order the entries at $(y\psi,y)$ by the binary coordinates of $\psi\in E$.
Each of the resulting $rh$ columns contains $rh$ strings of length $2^m$, so the total length is $r^2hg$ bits.
Applying the $m$ stages of the subset transform to each string yields the coefficients for the two restricted products.
For a right pivot, inverting the addresses first converts the calculation into a left one.
The period $d_0$ enters only this classical calculation.

\subsection{Listing the Circuit in Near-Linear Time}\label{sec:list}

\MakeLinkTarget*{pf:lem:listing}
\GenerationLemma*
\begin{proof}
Let $g=|G_\ell|$, $h=|G_{\ell-1}|$ and $q=2^m=|C_\ell^*|$, so $g=hq$.
The edge code at the last extension has dimension $m=\Theta(h)$.
Taking logarithms gives $m,h=\Theta(\log g)$.
It therefore suffices to spend $h^{O(1)}$ bit operations per address, including the generation and ordering of all gates.
A multiplication table for $G_\ell$ would already contain $g^2$ entries, so we represent each top-level element by its kernel and quotient coordinates.

First we construct the address representation.
There are $2^s-1$ words of degree less than $s$ in the two generators of the truncated algebra.
The distinct elementary matrices $e_{12}(a)$ with zero constant term in $a$ imply $2^s-2\le\log |G_0|$.
Thus, even direct multiplication of two truncated matrices takes $(\log |G_0|)^{O(1)}$ bit operations.
Starting at the identity, multiply each new element by the fixed generators until no new image occurs.
The images generate $G_0$, and equality is decided by comparing their truncated coefficients.
Since $|G_0|\le h$, even pairwise comparisons among these images and construction of the entire seed multiplication table take $h^{O(1)}$ bit operations.

Suppose we have constructed $G_{i-1}$.
The parity-check matrix of the edge code $C_i$ has $O(|G_{i-1}|)$ rows and columns.
Elimination in a fixed pivot order gives a basis of $C_i$.
Reading the basis words at an edge gives the coordinates of its evaluation functional in the dual basis.
Each translation permutes the edges and preserves the constraints, so expressing the translated basis in the original basis gives its action on $C_i$.
The inverse transpose is the induced action on $C_i^*$.
Constructing these matrices for all elements of $G_{i-1}$ takes $|G_{i-1}|^{O(1)}$ bit operations.
For $i<\ell$ we may enumerate the resulting pairs $(\phi,x)$ and tabulate their products, since $|G_i|\le h$.
The height is fixed, so the total cost up to this point is $h^{O(1)}$.

At the last extension we enumerate the $g$ pairs once.
The product $(\phi,x)(\psi,y)=(\phi+x\psi,xy)$ requires a binary matrix-vector multiplication of dimension $m$, an addition and a product in the quotient.
Each product takes $h^{O(1)}$ bit operations.
Each address carries $\Delta^2$ faces.
For each face we compute its four corner addresses by left and right translations, permute the paired labels, and read the nonzero entries of the fixed local check bases.
This lists all native check incidences in $g\,h^{O(1)}$ bit operations.

We next compute the constants used in the inverse circuits.
The period argument above reduces the calculation to $r$ columns, each obtained by fewer than $4rh$ applications of a sum of a fixed number of translations.
Each application scans $O(g)$ entries and performs $h^{O(1)}$ bit operations per entry.
Translating the columns and converting their $r^2hg$ bits to polynomial coordinates takes $m$ subset-transform stages, with a polynomial cost in $h$ per bit per stage.
Thus, computing the constants costs $g\,h^{O(1)}$ bit operations.
In particular, the algorithm needs no inverse coefficients as advice.

We now bound the cost of generating one evaluation circuit on $m$ variables.
For a node with $d$ remaining variables, charge the construction of its local gates to its $V=2^d$ table entries, excluding the gates at its children.
A split of $w=10L$ variables gives at most $w+1$ degree classes and at most $2^w=m^{O(1)}$ rows in any class.
For each class that uses interpolation, let $r'=k-i$ be its suffix degree cap.
The generator scans the $2^{d-w}$ suffix masks in order.
It skips masks with $|S|>r'$ before forming any linear system and assigns no coefficient wires to them.
For $|S|\le r'$, the rows in $H_S$ use at most $r'$ distinct evaluation points, so the restriction of $C$ to $H_S$ is surjective by interpolation.
Elimination with a fixed pivot order and free variables set to zero gives a linear map from $f_S$ to $c_S$.
The residual map gives $e_S=f_S+Cc_S$.
Both matrices have $m^{O(1)}$ entries.
The cost of computing them and listing their copy and parity trees is $m^{O(1)}$ per mask.

The field has fewer than $2m$ elements.
Testing candidate defining polynomials by trial division and evaluating the subspace polynomials by their defining products both take $m^{O(1)}$ bit operations.
The pairs in each butterfly and the two positions of each duplicated residual are specified by their binary indices.
A direct leaf uses at most $d$ stages of pairs of indices differing in one bit.
It follows that the local list of a node costs $V m^{O(1)}$ bit operations, including its inverse list.
The initial substitution on $3L$ variables has $2^{3L}=m^{O(1)}$ assignments and costs $qm^{O(1)}$ in total.

Let $V_j$ denote the total volume of the continuing nodes after $j$ splits in this tree.
A class of $v$ rows on $u$ variables produces $t$ full tables and $v$ half tables, with $t\le(1/2-2\delta)v$.
Thus, $V_0=q$ and $V_{j+1}\le(1-2\delta)V_j$.
Direct leaves created in a split occupy at most the parent volume and are charged once.
Summing the local costs over the tree gives
\begin{equation}\label{eq:listing-eval}
    m^{O(1)}\left(q+2\sum_{j\ge0}V_j\right)
    \le m^{O(1)}q(1+\delta^{-1})=qm^{O(1)}.
\end{equation}
Here, $\delta=D/(16m)$ and the degree gap is at least $128\sqrt m\,L$, so $\delta^{-1}=O(m)$.
To list a transpose, reverse the CNOT layers and interchange controls and targets on the temporary register, including the input and output copies specified by the transpose construction.
This multiplies the list length by at most a constant.

There are $rh$ components at the top level.
Summing the recursion volumes as in \cref{eq:listing-eval} bounds the cost of listing each component by $qm^{O(1)}$ bit operations.
Both directions on all components therefore cost $rhq\,m^{O(1)}=g\,h^{O(1)}$.
For the restricted products, each stage of a subset transform joins a mask to its one-bit neighbor.
At each transformed mask there are only $O(m)$ ranks and $rh$ components.
Enumerating the pairs of ranks and components at that mask therefore costs $h^{O(1)}$.
Summing over at most $q$ masks and $O(m)$ stages gives $q\,m h^{O(1)}=g\,h^{O(1)}$ bit operations because $m=\Theta(h)$ and $qh=g$.
In particular, no step needs to enumerate all pairs of masks.

It remains to bound the cost of expanding recursive calls in the trial inverse.
At the first extension there are $pz=m^{O(1)}$ rounds, each of which enumerates a fixed number of permutations of the group.
Together with the evaluation and restricted product lists this gives a listing cost polynomial in the local group order.
For the induction step suppose the previous height has listing cost polynomial in its group order $h$.
A lifted inverse consists of $q$ disjoint copies of that quotient list.
At the extension $G=A\rtimes H$, index the copies by $\psi\in A$.
In copy $\psi$, map each quotient input and target at $x\in H$ to the physical address $(x\psi,x)$ and allocate separate work wires.
The action matrices computed above give $x\psi$ in $h^{O(1)}$ bit operations per address.
A trial round requires a bounded number of such lifts, their reversals and a fixed list of translations at the current height.
Since $z=O(\sqrt m\log m)$ and $m=\Theta(h)$, the cost of all rounds is
\begin{equation}\label{eq:listing-trial}
    O(z)\bigl(q\,h^{O(1)}+g\,h^{O(1)}\bigr)=g\,h^{O(1)}.
\end{equation}
This bound is itself polynomial in $g$, closing the induction.
The exponent may depend on the fixed height.

Finally, we convert these local lists into gates on physical wires.
A bottom-up traversal computes the layer counts and storage requirements for a node from the schedules of its children.
A top-down traversal then assigns starting layers and offsets within each reserved array.
For each interval, a running sum of root lengths starts a new batch whenever the next root would exceed the allowance $\delta q$.
Within one batch, prefix sums give disjoint ranges to the tables at each level.
Successive batches reuse the same ranges.
The two passes on an occupied register use the same assignment of temporary indices to the first available wires on the other lines.
Reversing a list changes the order of its layers, and transposing a shear additionally interchanges the two wire indices of each CNOT.

These operations can be carried out by sorting records on their node, layer and address indices.
There are $g(\log g)^{O(1)}$ records, each of $O(\log g)$ bits.
A merge sort on $M$ such records uses $O(M\log M\log g)$ bit operations.
For a given stage, sorting the requests and their sources by index allows every lookup to be performed by a sequential merge.
The number of stages is polynomial in $m$ and $h$ because the tree depth, the number of batches, the number of power rounds and the number of circuit layers are all polynomial in these parameters at fixed height.
Thus, the assignment of wires and the final sort by layer cost $g(\log g)^{O(1)}$ bit operations.
There are only $2\Delta$ lines, and each of the local basis changes has fixed size per address.
Since $N=\Delta^2g$ with fixed $\Delta$, the complete check and gate lists are produced in $N(\log N)^{O(1)}$ bit operations.
\end{proof}

\FloatBarrier
\section{Single-Shot Decoding and Small-Error Expansion}\label[appendix]{app:decoder}

\subsection{Counting Improving Moves}\label{sec:count}

The two estimates in \cref{eq:two-decoder-bounds} bound the same number of active edges using different information.
The sequential stopping rule tests for improving moves, whereas the parallel schedule controls the weight of the disagreement.
We derive both estimates from the incidence inequality in \cref{eq:charged} by choosing different allowances for unmatched bits.
Let $\lambda$ bound the normalized walk norms on mean-zero functions.
For an expansion parameter $a>0$, define the mixing margin $\gamma_a$ and counting constants $A_a,B_a,C_a$ by
\begin{equation}
    \gamma_a=a^2-(a+4)\lambda,\qquad A_a=a+2/\Delta,\qquad
    B_a=2a^2+4a,\qquad C_a=4a+8 .
\end{equation}
Recovery counts half the candidate support and uses $a=\rho/2$.
The confinement argument counts the full support and uses $a=\rho$.

Consider $X$ errors, for which the measured $Z$-vertices have classes $01,10$.
For $Z$ errors, exchange vertex types and use the dual local pair.
Write $g=|G|$ and $N=\Delta^2g$.
An edge assignment $h$ places a constituent-code word on each labelled edge.
Let $N_{\mathrm{e}}(h)$ count the edges carrying a nonzero word.
For a vertex class $j\in\{00,01,10,11\}$, let $R_j$ read the two side values at the class-$j$ corner of each face and add them to form the face word $R_jh$.
Let $\partial h$ be the face word obtained by summing all four side values on each face.
Because opposite corners together use all four sides, it satisfies
\begin{equation}
    \partial h=R_{01}h+R_{10}h=R_{00}h+R_{11}h .
\end{equation}
At a single vertex one may add a word of $C_L\otimes C_R$ to both the column and the row parts of its grid.
Each incident face then receives two equal bits so $\partial h$ is unchanged.
For an update at a vertex of class $01$ or $10$, the readout $R_{01}$ sees either both equal bits or neither, so it does not change.
At a vertex of class $00$ or $11$ it sees exactly one of the two bits on each incident face, giving a native $X$ stabilizer.
We call these vertex updates gauge changes of the edge representation.

Choose $h$ with the smallest number $N_{\mathrm{e}}=N_{\mathrm{e}}(h)$ of active edges modulo these changes.
At a vertex $v$, let $U_v$ collect the incident column words in $C_L$ and $V_v$ the incident row words in $C_R$.
The number of active edges at $v$ is then $t_v=\lvert\supp_{\mathrm{col}}(U_v)\rvert+\lvert\supp_{\mathrm{row}}(V_v)\rvert$.
Two decompositions of a given sum differ by the same matrix in their column and row parts.
That matrix has columns in $C_L$ and rows in $C_R$, so it belongs to $C_L\otimes C_R$.
Adding it to both parts is exactly a permitted vertex change.
If the vertex sum had weight below $\rho\Delta t_v$, the product expansion inequality in \cref{eq:product-expansion} would give a decomposition with fewer than $t_v$ active edges.
The preceding change would then lower the total active-edge count, contradicting minimality.
Each nonzero edge word has weight at least $\rho\Delta$ by the one-line test for product expansion.

Call $\partial h$ the true face defect, the word marking the faces with odd side parity.
Syndrome faults contribute a fixed discrepancy word $y$.
The decoder sees their sum $z=\partial h+y$, the visible disagreement.
At vertex $v$, a move $f$ assigns constituent-code words to its incident edges and zero to all other edges.
The induced change $\partial f$ is supported on its grid.
Let $I(z)$ consist of the vertices admitting a move with $\wt(z+\partial f)<\wt(z)$.

The next lemma bounds the number of active edges using these observable opportunities for improvement.
Its second inequality uses the true defect and will control the output of the parallel decoder.
\begin{lemma}[Counting improving vertices]\label{lem:improve}
Assume both local pairs are $\rho$-product-expanding.
For $h$ minimizing the active-edge count under vertex changes, $z=\partial h+y$ and $a=\rho/2$,
\begin{align}
    \gamma_a N_{\mathrm{e}}
    &\le A_a N_{\mathrm{e}}^2/g+B_a\Delta |I(z)|+C_a\wt(y)/\Delta,\label{eq:improve}\\
    \gamma_\rho N_{\mathrm{e}}
    &\le A_\rho N_{\mathrm{e}}^2/g+C_\rho\wt(\partial h)/\Delta.\label{eq:defect}
\end{align}
\end{lemma}
\begin{proof}
Use $p_e$ for the number of faces of an active edge $e$ with active parallel opposite edge, and $o_v$ for active opposite sides on incident faces, counted with multiplicity, as in \cref{app:distance}.
Write $\supp y$ for the faces where the discrepancy $y$ is nonzero.
Let $b_e$ count its faces incident to edge $e$ and $q_v$ count its faces incident to vertex $v$.
For any move, the change in weight is $\wt(\partial f)-2|\supp(\partial f)\cap\supp z|$.
At a vertex outside $I(z)$ this number is nonnegative, so at most half of the nonzero bits of $\partial f$ meet the visible disagreement.

For an active edge with neither endpoint in $I(z)$, change just its edge word.
At least $a\Delta$ bits lie outside the visible defect.
Apart from the $b_e$ exceptional faces, their true four-side parity is even, so each meets an active parallel or perpendicular side.
At a vertex outside $I(z)$, change all its incident active words.
At least $a\Delta t_v$ nonzero bits of the vertex sum lie outside the visible defect.
Except on the $q_v$ exceptional faces at least one opposite side is active.
Write $\mathbf 1_{\calA}$ for the indicator of condition $\calA$.
Allowing slack on the remaining edges and vertices gives
\begin{align}
    a\Delta&\le p_e+\sum_{v\in e}t_v+b_e+
                  a\Delta\,\mathbf 1_{e\text{ meets }I(z)},\\
    a\Delta t_v&\le o_v+q_v+a\Delta t_v\,\mathbf 1_{v\in I(z)} .
\end{align}
In the incidence count, take $x=a$.
The allowances $u_e,w_v$ account for faulty faces and for possible improvements at vertices.
We evaluate these two contributions separately in the edge and vertex sums of \cref{eq:charged}.
The noise terms are at most $(4a+8)\wt(y)/\Delta$, since $\sum_e b_e\le4\wt(y)$, $\sum_vq_v=4\wt(y)$ and $t_v\le2\Delta$.
At most $2\Delta|I(z)|$ active edges meet improving vertices, and $\sum_{v\in I(z)}t_v^2\le4\Delta^2|I(z)|$.
Their terms total at most $(2a^2+4a)\Delta |I(z)|$.
Together the two contributions give the terms proportional to $\wt(y)$ and $|I(z)|$ in \cref{eq:improve}.

To bound the true defect, count all nonzero edge and corner bits, so the local lower bounds have $x=\rho$.
Every face outside $\supp(\partial h)$ has even parity, and only faces in that support need allowances.
The edge and vertex sums now contribute at most $C_\rho\wt(\partial h)/\Delta$.
This proves the defect bound in \cref{eq:defect} without a term involving $I(z)$.
\end{proof}

\subsection{Reconstructing the Correction and Bounding the Residual}\label{sec:recon}

To choose a single error budget valid throughout the updates, we bound the total number of edges that the decoder can activate in one Pauli component.
Let $w$ denote its reduced weight and $t$ the number of faulty reports of the opposite type.
Take $a=\rho/2$ and $L=4/(\rho\Delta)+4\Delta$.
Assume
\begin{equation}
    Lw+2\Delta^3 t\ \le\ \frac{\gamma_a g}{2 A_a}.
    \label{eq:budget}
\end{equation}

The sequential residual coefficient will be $K_a=\Delta^2(1+2C_a/\gamma_a)$.

Choose a representative $e$ of reduced weight $w$.
At each measured vertex $v$ in classes $01,10$, the decoder uses a fixed table to choose a least-weight patch $p_v$ with the reported syndrome.
Such a patch exists because the local tensor-basis checks are independent.
Assemble the patches of each class into face words $p_{01}$ and $p_{10}$.
Their sum $z_0=p_{01}+p_{10}$ is the initial disagreement seen by the decoder.

To bound the effect of false reports, compare each patch with the restriction $e|_v$ of the true error to that vertex.
In the proof, assign an auxiliary word $b_v=e|_v+p_v$ at a vertex with a corrupted report and set $b_v=0$ elsewhere.
There are at most $t$ such vertices, each with $\Delta^2$ faces, so $\sum_v\wt(b_v)\le\Delta^2t$.
For $j=01,10$, let $b_j$ be the face word obtained by assembling the $b_v$ over the disjoint grids of class $j$.
At every uncorrupted vertex the true restriction $e|_v$ is a feasible patch.
Summing over the two partitions of the faces gives $\wt(p_{01})+\wt(p_{10})\le2w+\Delta^2t$.

The local matrices $e|_v+p_v+b_v$ vanish on corrupted vertices and elsewhere lie in the column-plus-row code.
On a correctly reported grid the minimum-weight patch is no heavier than the true restriction, so the sum of the two has weight at most twice that of the restriction.
Each site appears in two measured grids.
This bounds the total weight of the local matrices by $4w$.
Decomposing these matrices gives a hidden edge assignment $h_0$ with active-edge count $N_{\mathrm{e},0}=N_{\mathrm{e}}(h_0)\le4w/(\rho\Delta)$, since each edge has exactly one endpoint in the two check classes.
Write $y=b_{01}+b_{10}$ for the discrepancy due to syndrome faults.
Adding the two expressions for $R_jh_0$ cancels the two copies of the unknown error $e$ and relates $h_0$ to the observed disagreement
\begin{equation}
    R_jh_0=e+p_j+b_j\quad(j=01,10),\qquad
    z_0=p_{01}+p_{10}=\partial h_0+y,\quad y=b_{01}+b_{10}.
\end{equation}

Initialize the accumulated update to $u=0$ and the visible disagreement to $z=z_0$.
At a candidate vertex, test the finite list of moves.
If $f$ is a selected improving move, update $u\gets u+f$ and $z\gets z+\partial f$.
Fix the orders of vertices, table entries and moves to make this choice deterministic.
When no improvement is available, return $\widehat{e}=p_{01}+R_{01}u$.

To analyze any stage, write $\widehat{e}=p_{01}+R_{01}u$ for the correction at that stage.
Choose a representative $h$ of $h_0+u$ with the smallest number $N_{\mathrm{e}}=N_{\mathrm{e}}(h)$ of active edges among all gauge changes.
Then
\begin{equation}\label{eq:readout}
    e+\widehat{e} \equiv b_{01}+R_{01}h \pmod {C_X},\qquad
    |e+\widehat{e}|_X\le \wt(b_{01})+\Delta N_{\mathrm{e}} .
\end{equation}
It follows by adding $R_{01}h_0=e+p_{01}+b_{01}$ and observing that gauge changes contribute only stabilizers.
The decoder uses only $p_{01},p_{10},u,z$.
Every step decreases the integer $\wt(z)$ and adds at most $2\Delta$ active edges.
This gives
\begin{equation}
    N_{\mathrm{e}}\le N_{\mathrm{e},0}+2\Delta \wt(z_0)\le Lw+2\Delta^3 t,\qquad z=\partial h+y .
\end{equation}
At termination $I(z)=\varnothing$.
The bound $A_a N_{\mathrm{e}}/g\le\gamma_a/2$ from the error budget lets us absorb the quadratic term $A_a N_{\mathrm{e}}^2/g$ into the positive linear term.
This leaves $N_{\mathrm{e}}\le 2C_a\wt(y)/(\gamma_a\Delta)$.
The residual readout uses at most $\wt(b_{01})+\Delta N_{\mathrm{e}}$ sites modulo stabilizers.
With $\wt(b_{01}),\wt(y)\le\Delta^2t$, this weight is at most $\Delta^2(1+2C_a/\gamma_a)t=K_a t$.
When $t=0$, the returned correction differs from the data error by a stabilizer.

A queue initially contains all vertices.
A successful update changes only the incident face grid, so only the corners of those faces need to be requeued.
At fixed degree each local test and refresh costs a constant.
The number of successful updates is at most $\wt(z_0)\le N$, which gives linear sequential work including initialization and output.

\subsection{Parallel Updates and Contraction of the Disagreement}\label{sec:parallelproof}

For the parallel decoder, freeze the current improving candidates and use the four vertex classes to select a maximal set with disjoint face grids.
Reject a vertex if a previously selected vertex shares a face with it.
Within each class the grids are disjoint.
Let $d_{\mathrm{ov}}=1+3\Delta^2$ bound the number of grids conflicting with any one grid, counting itself.
At least $|I(z)|/d_{\mathrm{ov}}$ moves are selected and their weight reductions add.
The selected supports are disjoint, so the total number of successful moves still cannot exceed $\wt(z_0)$.
Each move touches at most $2\Delta$ edges, which keeps $N_{\mathrm{e}}\le Lw+2\Delta^3t$ in every round.
Let $z_j$ and $u_j$ denote the visible word and the accumulated update after $j$ parallel rounds.
Set $c_0=1+2C_a/\gamma_a$ for the noise multiplier.
The error budget in \cref{eq:budget} bounds $Lw+2\Delta^3t$ by $\gamma_a g/(2A_a)$.
Since $N_{\mathrm{e}}\le Lw+2\Delta^3t$, it follows that $A_aN_{\mathrm{e}}/g\le\gamma_a/2$.
The quadratic term in \cref{eq:improve} is therefore at most half the linear term.
Subtracting it leaves
$(\gamma_a/2)N_{\mathrm{e}}\le B_a\Delta |I(z)|+C_a\wt(y)/\Delta$.
Using $\wt(z)\le\Delta N_{\mathrm{e}}+\wt(y)$ then gives
$|I(z)|\ge \gamma_a(\wt(z)-c_0\wt(y))/(2B_a\Delta^2)$.
Let $\kappa=\gamma_a/(2B_a\Delta^2 d_{\mathrm{ov}})$ be the contraction coefficient.
Each round reduces the mismatch by at least $|I(z)|/d_{\mathrm{ov}}$, giving
\begin{equation}
    \wt(z_{j+1})\le(1-\kappa)\wt(z_j)+\kappa c_0 \wt(y).
\end{equation}
Choose the first $j$ with $(1-\kappa)^j N<1/2$ and return $\widehat{e}=p_{01}+R_{01}u_j$ after these $O(\log N)$ rounds.
Iteration gives $\wt(z_j)<1/2+c_0\wt(y)$.
For $y=0$ the mismatch vanishes.
In general $\wt(\partial h)\le(c_0+2)\wt(y)$, using integrality when $y=0$.
Since $\rho=2a$, $\gamma_\rho-2\gamma_a=2a^2+4\lambda$ and $A_\rho\le2A_a$.
The error budget in \cref{eq:budget} therefore also ensures $N_{\mathrm{e}}/g\le\gamma_\rho/(2A_\rho)$.
The quadratic term in the defect estimate of \cref{eq:defect} is then at most $\gamma_\rho N_{\mathrm{e}}/2$.
Subtracting it gives $N_{\mathrm{e}}\le2C_\rho\wt(\partial h)/(\gamma_\rho\Delta)$.
The reduced residual weighs at most $\wt(b_{01})+\Delta N_{\mathrm{e}}$, which gives the bound
\begin{equation}
    \Delta^2\big[1+2 C_\rho(c_0+2)/\gamma_\rho\big]t .
\end{equation}
Each round uses only bounded local data at fixed degree.
Scanning all vertices takes $O(N)$ classical gates per round, giving $O(N\log N)$ gates in total.
The sequential work and parallel depth refer to the respective implementations.

On one block let $w$ denote the reduced weight of the full Pauli and $t$ the total number of faulty bits of either type.
For a joint budget on the two CSS components, define the admissible fraction $\tau$ by
\begin{equation}
    \tau=\frac{\gamma_a}{2A_a\Delta^2\max\{L,2\Delta^3\}}.
\end{equation}
The bound $w+t\le\tau N$ then ensures the component budgets.
A minimum-weight Pauli representative has each component supported on at most $w$ sites, and at most $t$ syndrome faults affect either component.
For either component, the left side of the budget is at most $\max\{L,2\Delta^3\}(w+t)$.
When $w+t\le\tau N$, this is at most $\gamma_a g/(2A_a)$ since $N=\Delta^2g$.
The reduced Pauli weight of the residual is at most the sum of the two reduced component weights.
Summing the two bounds gives reduced Pauli residual weight at most $Ct$, with $C$ chosen to cover both the sequential and parallel decoders.

\Needspace{12\baselineskip}
\subsection{Confinement of Small Reduced Errors}\label{sec:confine}

The low-temperature argument in \cref{subsec:thermal-cost} requires a lower bound on the number of violated checks.
We obtain it by relating a small error to the set of checks it violates.
\begin{lemma}[Confinement of small errors]\label{lem:confinement}
Assume both local pairs are $\rho$-product-expanding and $\gamma_\rho=\rho^2-(\rho+4)\lambda>0$.
For
\begin{equation}
    \alpha=\frac{\rho\gamma_\rho}{4\Delta A_\rho},\qquad
    K_\rho=\Delta^2(1+2C_\rho/\gamma_\rho),
\end{equation}
every $X$ error with $|e|_X\le\alpha N$ satisfies $|e|_X\le K_\rho\wt(H_Ze)$, and dually for $Z$ errors.
\end{lemma}
\begin{proof}
Choose $e$ of minimum weight $w$ in its stabilizer coset.
For each $Z$-vertex $v$, write $e|_v$ for the error on its grid.
Set its patch $p_v$ to $e|_v$ if its syndrome is nonzero and to zero otherwise.
A grid with nonzero syndrome contains at least one violated check and has $\Delta^2$ faces.
Consequently, the total patch weight $P=\sum_v\wt(p_v)$ is at most $\Delta^2\wt(H_Ze)$.
Write $p_{01},p_{10}$ for the assembled face words of the two measured classes.
The local matrices $e|_v+p_v$ have total weight at most $2w$.
By product expansion they give an edge assignment with at most $2w/(\rho\Delta)$ active edges.

Choose a representative $h$ of the edge assignment minimizing the active-edge count $N_{\mathrm{e}}$.
The assumption $w\le\alpha N$ gives $N_{\mathrm{e}}\le\gamma_\rho g/(2A_\rho)$.
Moreover, $\wt(\partial h)=\wt(p_{01}+p_{10})\le P$.
The upper bound on $N_{\mathrm{e}}$ controls the quadratic term in \cref{eq:defect}, since $A_\rho N_{\mathrm{e}}^2/g\le\gamma_\rho N_{\mathrm{e}}/2$.
Subtracting this from the left side leaves $(\gamma_\rho/2)N_{\mathrm{e}}\le C_\rho P/\Delta$.
Thus, $N_{\mathrm{e}}\le2C_\rho P/(\gamma_\rho\Delta)$.
Reconstruction from class $01$ represents the error, modulo stabilizers, by the patches and at most $N_{\mathrm{e}}$ edge words.
Thus, $w\le P+\Delta N_{\mathrm{e}}\le(1+2C_\rho/\gamma_\rho)P\le K_\rho\wt(H_Ze)$.
The dual construction uses the $X$-vertex patches for $Z$ errors and bounds their reduced weight by $K_\rho\wt(H_Xe)$.
\end{proof}

\FloatBarrier
\section{Syndrome Lifts and Gibbs States}\label[appendix]{app:thermal}

\subsection{Explicit Syndrome Lifts and Coherent Readout}\label{sec:lift}

For endpoint $h\in\{0,1\}$, write $E_{A,h}=A_h$ and $E_{B,h}=B_h$ for the left and right endpoint maps.
To implement the change of basis in \cref{lem:signs}, we construct a Pauli operator whose support depends linearly on the requested syndrome and then clear the flags coherently.

\paragraph{Lifting a prescribed syndrome.}
The lift for endpoint $h$ must prescribe its local output and vanish at the other endpoint.
We use the separated pivots on each line to impose these two conditions independently.
For direction $i\in\{A,B\}$, let $\Pi_{i,h}$ permute physical line coordinates into endpoint $h$'s local view.
Write $H_A=F$ and $H_B=J$ for the local endpoint matrices.
The endpoint equations then read $E_{i,h}=(H_i\otimes I_g)\Pi_{i,h}$.
Let $K_i$ have as its columns the chosen basis of $\ker H_i$.
The matrix of those columns in physical coordinates is $N_{i,h}=\Pi_{i,h}^{-1}(K_i\otimes I_g)$.
Write $H_{X,h}$ and $H_{Z,h}$ for the native check blocks with right endpoint $h$.
Their rows are indexed by two local basis labels and a vertex address.
In these coordinates,
\begin{equation}
    H_{X,h}=A_h\boxtimes N_{B,h}^{\top},\qquad
    H_{Z,h}=N_{A,1-h}^{\top}\boxtimes B_h .
\end{equation}
To flip a chosen check, we must select both its endpoint and its
local tensor label.
For the endpoint, let $D_{i,h}$ be the nonzero
pivot block of $E_{i,h}Q_i$.
Let $\iota_{i,h}$ embed a pivot vector into the line by placing it on the labels $P_{i,h}$ and filling the other coordinates with zeros.
For the local label, choose a right inverse $K_i^\sharp$ of $K_i^\top$, so $K_i^\top K_i^\sharp=\Id$.
Denote the lift that selects the endpoint by $L_{i,h}$, and the lift that selects a local basis label by $V_{i,h}$.
Their matrices are
\begin{equation}
    L_{i,h}=Q_i\iota_{i,h}D_{i,h}^{-1},\qquad
    V_{i,h}=\Pi_{i,h}^{-1}(K_i^\sharp\otimes I_g).
\end{equation}
For endpoint indices $j,h\in\{0,1\}$, write $\delta_{jh}$ for the Kronecker delta, equal to one if the indices match and zero otherwise.
The two endpoint pivots have disjoint supports, so $E_{i,j}L_{i,h}=\delta_{jh}\Id$.
This selects one end of the line.
At that end $N_{i,h}^\top V_{i,h}=\Id$, because the endpoint permutation cancels and $K_i^\top K_i^\sharp=\Id$.
This selects the basis label within the local check space.
Together these identities let us control individual check signs.
Let $u=(u_0,u_1)$ and $v=(v_0,v_1)$ be the prescribed $X$- and $Z$-check syndromes, split by right endpoint.
Let $e_Z,e_X$ be the physical support vectors for the two Pauli components that write those syndromes.
Set
\begin{equation}
    e_Z=\sum_{h=0}^1 (L_{A,h}\boxtimes V_{B,h})u_h,\qquad
    e_X=\sum_{h=0}^1 (V_{A,1-h}\boxtimes L_{B,h})v_h .
\end{equation}
The left and right factors commute, so each check block composes with the lift factor by factor.
The endpoint factor is zero unless its index matches $h$, and the matching endpoint and basis factors both give the identity.
Thus, $H_Xe_Z=u$ and $H_Ze_X=v$.
Write $s=(u,v)$ for the full requested syndrome.
The Pauli $P(s)=Z(e_Z)X(e_X)$ writes those check signs.

The endpoint lift uses the identity pivot at $h=0$ and the shifted pivot at $h=1$, followed by embedding and $Q_i$.
The shifted pivot and the shear in $Q_i$ are implemented by the same inverse adders as in the encoder.
The other maps are fixed local matrices and permutations.
The number of inverse layers and labels per block is fixed.
Using the bound $B_\ell(N)$ from \cref{eq:fast-size} for these layers gives $O(B_\ell(N))$ gates, depth $O(\log N)$ and $O(N)$ clean work qubits.

To use these lifts coherently, encode the logical input on the prepared data block.
From the syndrome inputs, compute the support vectors $e_Z$ and $e_X$ into clean registers.
Apply the controlled Pauli factors and uncompute both vectors.
For each native check $P_a$, let $s_a$ be its requested bit and use its syndrome input qubit as flag $a$.
A Hadamard, a controlled $P_a$ from the flag, and another Hadamard add the actual syndrome bit to that flag.
The controlled check has bounded weight.
Color the graph joining overlapping checks to schedule all readouts in constant depth.
Since each attained sign is $(-1)^{s_a}$, using the input flag for the readout resets it to zero.
Swaps place the attained block on the designated physical output wires and the cleared flags on the work wires.
This isometry on arbitrary logical and syndrome inputs realizes the stated unitary because the input and output have the same dimension.

The choice of tensor bases here uses the rows of $F$ and $J$ and the columns of $K_A,K_B$ in their respective slots.
A different fixed basis at a vertex is accommodated by an invertible local transformation of the sign bits.

\subsection{Thermal Input States and Circuit Resources}\label{sec:pairs}

Write $Z_\beta=\Tr(e^{-\beta\Hnat})$.
Each of the $2^{N-K}$ lists of check eigenvalues has the same multiplicity $2^K$, so
\begin{equation}
    Z_\beta=2^K(1+e^{-\beta J_0})^{N-K},\qquad J_0=\frac{N}{N-K}.
\end{equation}
Since the signs are independent, each check contributes its own normalization factor $1+e^{-\beta J_0}$, as in the calculation by Hong, Guo and Lucas in Appendix~B of their paper~\cite{HGL}.
The factor $2^K$ normalizes the maximally mixed logical state.
Combining these normalizations gives the product of the logical state and the one-qubit sign states in \cref{eq:gibbs-input}.

For each input bit, prepare a pair in $\sqrt{1-p}\ket{00}+\sqrt{p}\ket{11}$ by a rotation through $2\arcsin\sqrt p$ about $Y$ followed by a CNOT.
Discard the second qubit.
The first has state $\omega(p)$.
Choose $p=1/2$ for logical inputs and $p=p_\beta=(1+e^{\beta J_0})^{-1}$ for sign inputs.
This takes $N$ parallel pairs and two layers.
The change from sign coordinates to physical qubits uses a fixed number of line inverses and local readouts.
The sign circuit of \cref{lem:signs} thus adds $O(B_\ell(N))$ gates, depth $O(\log N)$ and $O(N)$ temporary qubits.
Exactness here assumes access to the indicated real rotations.
Synthesis in a discrete gate set would require an accuracy parameter.

\subsection{The Low-Energy Depth Bound}\label{sec:lowproof}

Let $w=|e|_X$ be the reduced weight of an $X$ error.
Our walk satisfies $\gamma_\rho>0$ and both local pairs have expansion constant $\rho$.
Under these conditions, \cref{lem:confinement} gives $w\le K_\rho\wt(H_Ze)$ whenever $w\le\alpha N$.
Dividing by $K_\rho m_Z$ gives the normalized form
\begin{equation}
    \frac{\wt(H_Ze)}{m_Z}\ge\frac{N}{K_\rho m_Z}\frac{w}{N}.
\end{equation}

The dual bound holds for $Z$ errors.
Both $m_Z/N$ and $m_X/N$ are positive constants.
In Definition~16, Golowich and Kaufman take the two classical spaces of a CSS code to be the kernels of the check matrices~\cite{GK}.
Their orthogonal spaces are exactly the row spaces used for the reduced weights here.
These inequalities give small-set boundary and coboundary expansion.
The observable $\Hav$ in \cref{eq:native-hamiltonian} gives equal total weight to each check type and agrees with their normalized code Hamiltonian.

Suppose the fraction of violated checks of a given type is at most $\epsilon'$.
If $w\le\alpha N$, the preceding inequality gives $w\le K_\rho m_Z\epsilon'$ for the $X$ component, and the dual bound gives $w\le K_\rho m_X\epsilon'$ for the $Z$ component.
Otherwise the corresponding reduced weight exceeds $\alpha N$.
For either component, the reduced weight is therefore at most $c_1\epsilon' N$ or at least $c_2N$, where $c_1=K_\rho\max(m_X,m_Z)/N$ and $c_2=\alpha$.
In Lemma~20 of their full paper, Golowich and Kaufman relate this separation of the two weight ranges to clustering~\cite{GK}.

For CSS families of positive logical dimension and linear distance, Golowich and Kaufman turn this separation into a depth lower bound.
Their Theorem~25, Lemma~24 and Corollary~26 give a constant $\epsilon>0$ such that every state $\sigma$ with $\Tr(\Hav\sigma)\le\epsilon$ requires depth $\Omega(\log N)$ for preparation from a product state~\cite{GK}.
The threshold is uniform because the separation constants and the lower bound on $d/N$ are fixed.
The circuit may use and discard any number of ancillas.
A mixed product input can also be purified by preparing disjoint pairs in constant depth.

If $D_{\mathrm{tr}}(\sigma,\rho_{\beta,N})=\tfrac12\|\sigma-\rho_{\beta,N}\|_1\le\eta$, it suffices that
\begin{equation}\label{eq:thermal-threshold}
    p_\beta+\eta<\epsilon .
\end{equation}

As $J_0=N/(N-K)\ge1$, take $\beta_0,\eta_0>0$ with $(1+e^{\beta_0})^{-1}+\eta_0<\epsilon$.
They work for all $\beta\ge\beta_0$ and $0\le\eta\le\eta_0$.
For any $\beta\ge\beta_0$ the Gibbs expectation plus the allowed trace error is then below $\epsilon$, so the low-energy lower bound applies uniformly in $N$.

\FloatBarrier
\section{A Finite-Size Encoding Example}\label[appendix]{app:example}

We use the quantum Tanner codes of \cref{subsec:quantum-tanner} and the encoding method of \cref{sec:encoding} for the smallest instance that admits endpoint separation.
We first choose the labelled group and local codes, then write the checks in the four corner views.
The endpoint equations determine which wires carry the logical input.
Solving these equations gives the two line transformations, from which we read off the gate layers.
With a single group address all translations are trivial.
We carry a second example through the same calculation so that the difference between left and right translations is visible.

\subsection{Choosing the Smallest Admissible Instance}\label{sec:ismall}

The finite construction requires inverse-paired labels and at least one check row, so $r\ge1$.
The rank tests in \cref{eq:stack} require $2r$ independent columns.
Leaving a free label in each direction therefore requires $\Delta>2r$.
Since the pairing makes $\Delta$ even, its minimum is four, attained at $r=1$.
Each pair of labels carries one qubit per address, hence $N=\Delta^2g\ge16$.

Take the one-element group $G=\{1_G\}$ and give each of the four labels the value $1_G$.
To find a local row, choose the pairs $(1,3)$ and $(2,4)$.
The row and its paired image must be independent.
Putting a one on both labels of the first pair and on just the first label of the second pair gives
\begin{equation}
    r=1,\qquad F=J=(1\ 1\ 1\ 0),\qquad \sigma=(1\ 3)(2\ 4).
\end{equation}
The paired row is $F\sigma=(1\ 0\ 1\ 1)$.
The submatrix on labels $2,4$ of either stack is $I_2$, so the two rank tests hold.
The lower bound $N=16$ is attained under these finite algebraic conditions.
This example has no group extensions.
The minimum applies only to the finite endpoint construction, since we have not imposed the expansion and size conditions used to prove \cref{thm:main}.

To exhibit a nontrivial address calculation without changing the four labels, take the dihedral group of order eight,
\begin{equation}
    G=\langle a,b\mid a^4=b^2=1,\ bab=a^{-1}\rangle,\qquad
    (s_1,s_2,s_3,s_4)=(a,b,a^{-1},b).
\end{equation}
The first and third labels are inverses and the two copies of $b$ occupy distinct paired slots.
Every smaller group of order a power of two is abelian, so eight is the smallest order at which the left and right actions can differ.
In the calculations below, setting $a=b=1_G$ recovers the 16-qubit instance.

\subsection{Tanner Checks and Code Parameters}\label{sec:ichecks}

For $g=|G|$, order the $16g$ faces first by $\alpha$, then by $\beta$, then by address.
For the dihedral group number $a^i b^j$ by $i+4j$ with $0\le i<4$ and $0\le j<2$.
The local choices in \cref{sec:local} give $C_L=\row F$ and $C_R=\ker J$.
Since $J=F$, the latter consists of the words satisfying $x_1+x_2+x_3=0$ with $x_4$ unrestricted.
A basis is given by the rows of
\begin{equation}
    D=\begin{pmatrix}1&1&0&0\\0&1&1&0\\0&0&0&1\end{pmatrix},
    \qquad \row D=\ker F .
\end{equation}
At an $X$ vertex the tensor basis is $F\otimes D$, and at a $Z$ vertex it is $D\otimes J$.
For example, at $00$ the first $X$ check has support $\{1,2,3\}\times\{1,2\}$ at a single address.
To place the same basis at the other corners, let $\Pi_{ij}$ order the faces by the address and labels seen in class $ij$.
Reading the same physical face $(\alpha,\beta,x)$ at the four corners shown in \cref{fig:face} gives
\begin{equation}\label{eq:example-views}
    \begin{aligned}
    00&:\ (x,\alpha,\beta),&
    01&:\ (s_\alpha x,\bar{\alpha},\beta),\\
    10&:\ (xs_\beta,\alpha,\bar{\beta}),&
    11&:\ (s_\alpha x s_\beta,\bar{\alpha},\bar{\beta}).
    \end{aligned}
\end{equation}
Applying the appropriate tensor basis in each local order gives
\begin{equation}
    H_X=\begin{pmatrix}(I_g\otimes F\otimes D)\Pi_{00}\\
                        (I_g\otimes F\otimes D)\Pi_{11}\end{pmatrix},
    \qquad
    H_Z=\begin{pmatrix}(I_g\otimes D\otimes J)\Pi_{01}\\
                        (I_g\otimes D\otimes J)\Pi_{10}\end{pmatrix}.
\end{equation}
Two adjacent check grids share a row or column for each common labelled edge.
On each such line the inner products vanish because $FD^\top=JD^\top=0$.
Adding the contributions over their common edges gives $H_XH_Z^\top=0$ even when all addresses coincide.
Each class contributes three checks per address, so each check matrix has $6g$ rows.
We will verify their independence by identifying the input coordinates fixed by the two spaces.

\subsection{Endpoint Separation and Logical Coordinates}\label{sec:ipivot}

We now solve for the endpoint labels as in \cref{subsec:qt-encoding}.
Write $T_s=L_s$ on a left line and $T_s=R_s$ on a right line.
For an input $(x_1,x_2,x_3,x_4)$, each $x_i$ is a column of $g$ bits.
The unshifted endpoint sums the labels in the support of $F$, namely $1,2,3$.
The paired row has support $1,3,4$, and its three entries are translated by $a,a^{-1},b$.
Substituting these three translations into the endpoint maps of \cref{eq:qt-direction-maps} gives
\begin{equation}
    x_1+x_2+x_3,\qquad T_a x_1+T_{a^{-1}}x_3+T_bx_4 .
\end{equation}
Label $2$ occurs only in the first reading, and label $4$ only in the second.
The corresponding pivot blocks are $I_g$ and $T_b$, both invertible.
Thus, $P_{A,0}=P_{B,0}=\{2\}$, $P_{A,1}=P_{B,1}=\{4\}$ and $I_A=I_B=\{1,3\}$.

\begin{figure}[!tp]\centering
\begingroup\small
\begin{tabular}{@{}c@{\hspace{1.20cm}}c@{\hspace{.9cm}}c@{}}
\textbf{Input grid} & \textbf{First matching} & \textbf{Second matching}\\[5pt]
$\vcenter{\hbox{\begin{tikzpicture}[font=\small]
\foreach \i in {1,...,4}{
 \node[anchor=base] at (.77*\i,.18) {$\i$};
 \node[left] at (.34,.385-.77*\i) {$\i$};}
\foreach \i/\j/\cl/\lab in {1/1/ice/{\psi_{11}},2/1/peach/{0},3/1/ice/{\psi_{13}},4/1/peach/{0},1/2/mint/{+},2/2/peach/{0},3/2/mint/{+},4/2/mint/{+},1/3/ice/{\psi_{31}},2/3/peach/{0},3/3/ice/{\psi_{33}},4/3/peach/{0},1/4/mint/{+},2/4/mint/{+},3/4/mint/{+},4/4/peach/{0}}{
 \filldraw[draw=white,fill=\cl] (.77*\i-.385,-.77*\j) rectangle ++(.77,.77) node[midway] {$\lab$};}
\end{tikzpicture}}}$&
\raisebox{-.415cm}{$\vcenter{\hbox{$\Qcircuit @C=1.0em @R=.283em @!R {
    \lstick{1}&\ctrl{1}&\qw\\
    \lstick{2}&\targ&\qw\\
    \lstick{3}&\ctrl{1}&\qw\\
    \lstick{4}&\gate{+T_b^{-1}T_{a^{-1}}}&\qw
}$}}$}&
\raisebox{-.415cm}{$\vcenter{\hbox{$\Qcircuit @C=1.0em @R=.283em @!R {
    \lstick{3}&\ctrl{1}&\qw\\
    \lstick{2}&\targ&\qw\\
    \lstick{1}&\ctrl{1}&\qw\\
    \lstick{4}&\gate{+T_b^{-1}T_a\hphantom{{}^{-1}}}&\qw
}$}}$}
\end{tabular}
\endgroup
\caption[Two CNOT layers implement the row transformation]{%
\textbf{Two CNOT layers implement the row transformation.}
\emph{Left.} The blue sites $\psi_{ij}$ at all addresses jointly hold the logical input.
The green and orange sites are prepared in $\ket{+}$ and $\ket{0}$, respectively.
\emph{Middle and right.} On every row, the first layer applies $1\to2$ and $3\to4$, and the second applies $3\to2$ and $1\to4$, with arrows from control to target.
A box $+T$ adds the control bits modulo two after permuting their addresses by $T$, where $T_s$ sends $x$ to $xs$.
Each box represents one CNOT for the 16-qubit code and eight parallel CNOTs for the 128-qubit code, where $a,b$ generate the dihedral group of order eight.
The reordered wire labels require no SWAP gates.}
\label{fig:finite}
\end{figure}
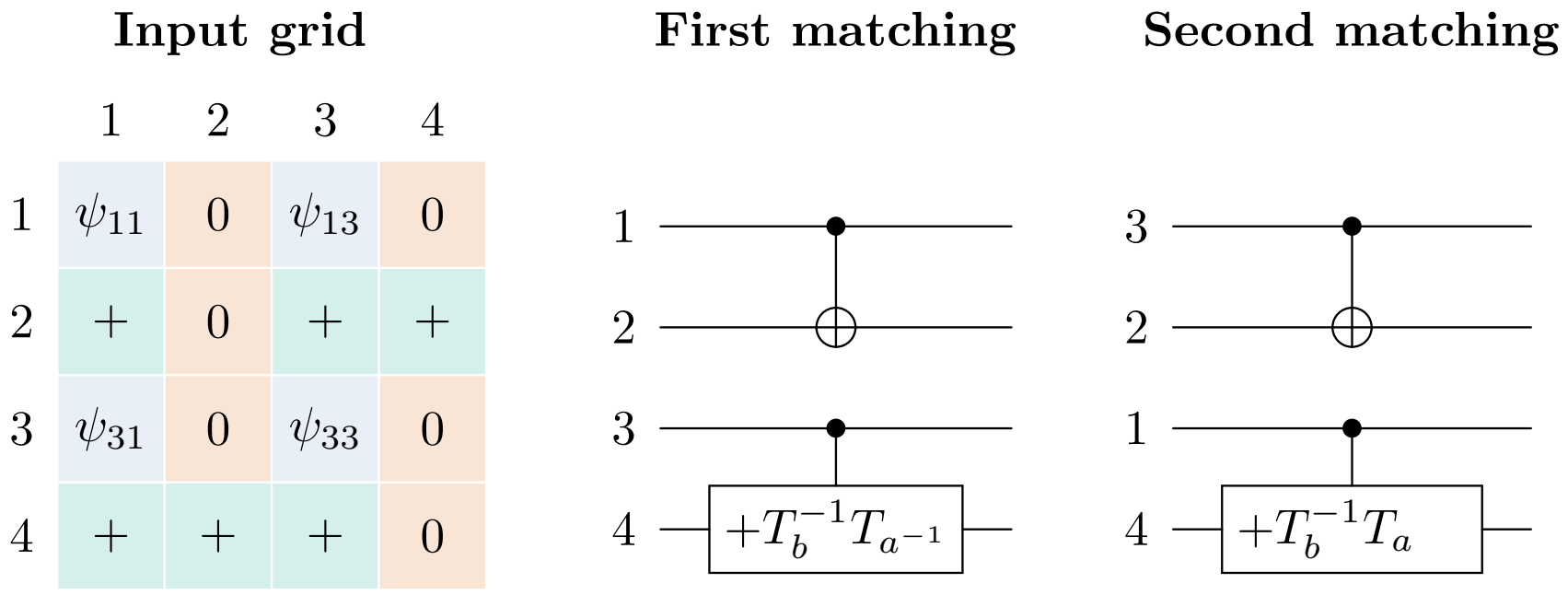

The endpoint rule of \cref{lem:separate} assigns a plus state wherever the left label is a pivot and the right label lies outside the pivot set for the same endpoint.
Here this fixes row $2$ outside column $2$ and row $4$ outside column $4$ in the plus state.
It fixes column $2$ outside row $4$ and column $4$ outside row $2$ in the zero state.
The remaining positions are $(1,1),(1,3),(3,1),(3,3)$ at each address.
These four free cells in \cref{fig:finite} carry a joint logical state.
The notation $\psi_{ij}$ marks the corresponding registers and permits entanglement among all of them.
For the singleton, numbering the wires by $4(\alpha-1)+\beta-1$ puts the four logical inputs on wires $0,2,8,10$.

\subsection{The Encoding Matrix and the Two Line Inverses}\label{sec:iline}

To make the first endpoint read $x_2$ alone, replace the second entry by $x_2+x_1+x_3$.
The shifted reading does not involve that entry.
To make it read $T_bx_4$ alone, the addition to label $4$ must solve $T_b u=T_ax_1+T_{a^{-1}}x_3$.
Thus the pivot $M$ in the line shear of \cref{eq:qt-QA} is the single permutation $T_b$.
Since $b^2=1_G$, its inverse is $T_b$ itself.
Thus, the line transformation is
\begin{equation}\label{eq:example-line}
    Q(x_1,x_2,x_3,x_4)=
    \bigl(x_1,\ x_2+x_1+x_3,\ x_3,\
    x_4+T_b^{-1}(T_a x_1+T_{a^{-1}}x_3)\bigr).
\end{equation}
Substitution gives $x_2$ and $T_bx_4$ at the two endpoints because every other contribution occurs twice.
This verifies separation on all addresses.
The pullbacks of the two check spaces have dimension $6g$ each, equal to the number of checks of each type.
Consequently the checks are independent and $K=16g-6g-6g=4g$.

In the singleton example both inverses are identities.
The four additions on a line send labels $1$ and $3$ to each of $2$ and $4$.
For the dihedral example, take $x_1$ to be the unit vector at $1_G$ and $x_3=0$.
The shifted term first moves the unit to $a$.
The inverse takes it to $ba$ on the left and $ab$ on the right.
Applying the pivot again returns it to $a$ in both cases.
There is no residual to correct, so these small inverses require neither a recursive call nor a degree-tail solve.

The two additions leave their sources unchanged, hence $Q^2=\Id$.
Using left translations in \cref{eq:example-line} gives $Q_A$, and using right translations gives $Q_B$.
Since $Q_A$ is an involution, $Q_A^{-\top}=Q_A^\top$.
The encoding matrix in \cref{eq:qt-encoder} therefore reduces to $E=Q_A^\top\boxtimes Q_B$.

\subsection{The Encoding Circuit, Verification, and Resource Counts}\label{sec:ires}

Initialize all nonlogical sites to zero.
For $g=1$, the first layer consists of Hadamards on wires $4,6,7,12,13,14$, the six plus cells in \cref{fig:finite}.
For general $g$ the same rule acts at every address.

The line map in \cref{eq:example-line} requires four additions.
The two matchings in \cref{fig:finite} schedule them in two layers of disjoint gates.
For $Q_B$ the first uses $1\to2$ and $3\to4$, and the second uses $3\to2$ and $1\to4$.
For $Q_A^\top$, reverse each arrow and invert its address permutation.
Within a line the two matchings commute because no target is a source.
The column and row maps commute because left and right translations commute.
\Cref{tab:layers} lists the column layers first.
On column $1$ of the singleton, for example, layer 2 applies $4\to0$ and $12\to8$ in zero-based wire indices.
\begin{table}[!htb]\centering\small
\caption{The five layers of the 16-qubit encoder.
An arrow uses one-based labels on the specified line.
Each CNOT row of the table is applied on all four parallel lines.}
\label{tab:layers}\par\smallskip
\begin{tabular*}{.94\linewidth}{@{\extracolsep{\fill}}cllc@{}}
\toprule
Layer & Sites & Operation & Gates\\
\midrule
1 & Plus sites & $H$ on each site & 6\\
2 & Each column & $2\to1,\ 4\to3$ & 8\\
3 & Each column & $2\to3,\ 4\to1$ & 8\\
4 & Each row & $1\to2,\ 3\to4$ & 8\\
5 & Each row & $3\to2,\ 1\to4$ & 8\\
\bottomrule
\end{tabular*}
\end{table}

Each address permutation gives $g$ disjoint CNOTs per label pair.
Two pairs on each of four lines give $8g$ CNOTs per layer, hence $32g$ CNOTs in total after the $6g$ initial Hadamards.
Neither example requires work qubits.

Pulling back the $X$ checks by $E^{-1}$ and the $Z$ checks by $E^\top$ gives exactly the stabilizers of the six plus and six zero sites at each address.
To check the logical action, follow an $X$ at $(1,1,1_G)$ along its row.
The two additions give the output support
\begin{equation}
    (1,1,1_G),\quad(1,2,1_G),\quad(1,4,ab).
\end{equation}
The $Z$ partner occupies $(1,1,1_G),(2,1,1_G),(4,1,ba)$ and meets this row word only at the input site.
In general the row and column meet at a free label pair, where their prescribed unit vectors overlap exactly when the input triples coincide.
The pairing matrix is therefore $I_{4g}$, as predicted by \cref{lem:slice}.

For the singleton, adding the $X$ representatives at free columns $1$ and $3$ on the same row cancels both pivot contributions.
The resulting weight-two word is logical because it pairs with the $Z$ representative at the first free site.
The analogous sum on two free rows gives a weight-two $Z$ logical.
Every single-site error of either type has a nonzero syndrome, since the columns of $D$ are nonzero and the two endpoint rows together cover every label.
Thus, the distance is two.

For the dihedral group the single-site syndromes within each component are also pairwise distinct.
An $X$ error at $(\alpha,\beta,x)$ gives a nonzero $01$ view exactly when $\beta\ne4$ and a nonzero $10$ view exactly when $\beta\ne2$.
Each nonzero view identifies $\alpha$ because the columns of $D$ are distinct, and the pairing permutation is known.
If just one view is nonzero it also identifies $\beta$, and the translated address determines $x$.
If both are nonzero, the $01$ address fixes $x$ and the $10$ address $xs_\beta$ distinguishes $\beta=1$ from $\beta=3$ because $a\ne a^{-1}$.
For a $Z$ error the $00,11$ views identify $\beta$ first.
If both are nonzero, $00$ supplies $x$ and $s_\alpha x s_\beta$ distinguishes $\alpha=1$ from $\alpha=3$.
A zero column or two equal columns would be necessary for a kernel word of weight one or two.
Neither occurs, and the displayed weight-three logical pair attains the distance.
\Cref{tab:finite} combines these distance checks with the gate counts obtained from the five layers.

\begin{table}[!htb]\centering\small
\caption{Code parameters and gate counts for the two address groups.}
\label{tab:finite}\par\smallskip
\begin{tabular}{@{}lrrrrr@{}}
\toprule
Code & Rank of each check matrix & Hadamards & CNOTs & Depth & Work qubits\\
\midrule
$[[16,4,2]]$ & 6 & 6 & 32 & 5 & 0\\
$[[128,32,3]]$ & 48 & 48 & 256 & 5 & 0\\
\bottomrule
\end{tabular}
\end{table}

For a computational check of both examples, we constructed the check matrices from the four corner views in \cref{eq:example-views}.
We generated the row gates from \cref{eq:example-line} with right translations and the column gates from the transpose of the corresponding map with left translations.
We verified commutation, ranks, stabilizer pullbacks and logical pairings, and checked both distances by enumerating all smaller supports.
\end{document}